\documentclass[11pt]{article}

\usepackage[margin=1in]{geometry}
\usepackage{amsmath,amssymb,amsthm,mathtools,bm}
\usepackage[round,authoryear]{natbib}
\usepackage{booktabs,threeparttable,multirow,longtable}
\usepackage{algorithm,algorithmic}
\usepackage{enumitem,microtype,xcolor}
\usepackage[title]{appendix}
\usepackage{graphicx}
\usepackage{float}
\usepackage{bbm}
\usepackage[colorlinks=true,allcolors=blue]{hyperref}

\usepackage[title]{appendix}
\usepackage{graphicx}
\usepackage{float}
\usepackage{enumitem}
\DeclareMathOperator{\supp}{supp}
\usepackage{bbm}
\newcommand{\ind}{\mathbbm{1}}
\DeclareMathOperator*{\argmin}{arg\,min}
\newtheorem{theorem}{Theorem}
\newtheorem{lemma}{Lemma}

\newtheorem{corollary}{Corollary}
\theoremstyle{definition}
\newtheorem{assumption}{Assumption}
\theoremstyle{remark}
\newtheorem{remark}{Remark}

\newcommand{\E}{\mathbb E}
\newcommand{\Pp}{\mathbb P}
\newcommand{\Var}{\operatorname{Var}}

\newcommand{\bX}{\bm X}

\newcommand{\bbeta}{\bm\beta}

\newcommand{\cD}{\mathcal D}
\newcommand{\cK}{\mathcal K}

\newcommand{\op}{\mathrm{op}}

\newcommand{\T}{\mathsf T}

\title{Batch-stable Estimation and Inference for High-Dimensional
Quantile Regression with Streaming Data}

\author{%
  Tingzi Weng\textsuperscript{1},
  Xu Guo\textsuperscript{1}, and
  Haochen Rao\textsuperscript{2}\thanks{%
    Corresponding author: Haochen Rao
    (\texttt{haochenrao@fjnu.edu.cn}).%
  }\\[2mm]
  {\small\textsuperscript{1}School of Statistics,
  Beijing Normal University, Beijing, China}\\
  {\small\textsuperscript{2}School of Mathematics and Statistics,
  Fujian Normal University, Fuzhou, China}%
}
\date{}

\begin{document}
\maketitle
This paper studies online estimation and inference for
high-dimensional quantile regression with streaming data.
We develop a renewable estimation and inference procedure based on the
convolution-smoothed check loss, requiring only the current
data batch and summary statistics from historical data.
Under suitable regularity conditions, we establish
nonasymptotic \(\ell_1\)- and \(\ell_2\)-error bounds that hold uniformly across updates without requiring \(B=o(\log N_B)\). The resulting convergence rates match those of the offline estimator with the full sample.
We further construct a one-step debiased estimator using a CLIME-type approximate inverse Hessian and establish its coordinatewise asymptotic normality and the consistency of the renewable sandwich variance estimator.
Simulation studies demonstrate stable estimation performance across updates and improved confidence interval coverage, particularly when the data arrive in many small batches.
An application to CSI~300 index returns illustrates the practical usefulness of the proposed method.


\section{Introduction}
\label{sec:introduction}

Streaming data, collected sequentially in batches, are common in applications such as financial transactions, digital platforms, sensor networks, and health-monitoring systems. As such data batches accumulate, repeated access to the full history becomes infeasible due to constraints on memory, computational resources or latency. Therefore, statistical estimation and inference methods are developed using the incoming data and information retained from previous updates. A central issue is whether such updates can maintain statistical accuracy as the number of batches increases. This issue is particularly relevant in high-dimensional settings with many small batches, where approximation errors can accumulate across these batches.

Several approaches have been developed to address the challenges of streaming data. Firstly, aggregated estimating equations and their cumulative extensions \citep{lin2011aggregated,schifano2016online} combine the information from successive batches. From an optimization perspective,
stochastic approximation and stochastic gradient descent (SGD) methods \citep{robbins1951stochastic,toulis2017asymptotics,
han2024debiasedsgd} provide another approach through sequential parameter updates. When data arrive in batches, methods based on renewable surrogates have been commonly investigated, which retain summary statistics from historical data and combine them with the current batch. This line of approaches has been developed for estimation, variable selection, and debiased inference in generalized linear models
\citep{luo2020renewable,ma2023online,luo2023streamingglm}.

Quantile regression (QR) \citep{koenker1978regression}
estimates the conditional quantiles without specifying a full parametric distribution for the response. It is particularly useful when covariate effects vary across quantiles, and when the error distribution is asymmetric or heavy-tailed.
For high-dimensional models, early work has developed \(\ell_1\)- and nonconvex-penalized QR for ultrahigh-dimensional settings
\citep{belloni2011l1,wang2012ultrahighqr}.
The indifferentiable check loss, however,
complicates gradient-based optimization
\citep{tan2022HDquantreg,he2023conquer}.
To obtain a smooth objective, \citet{fernandes2021smoothing}
proposed convolution smoothing for the check loss and constructed a differentiable and convex loss version. Building on this approach, \citet{tan2022HDquantreg}
developed convolution-smoothed QR with concave regularization and established refined convergence rates and oracle properties for sparse high-dimensional models. Beyond point estimation, uncertainty quantification has
motivated post-selection, multiplier-bootstrap, debiasing,
and score-based procedures for high-dimensional and
large-scale QR
\citep{belloni2019postselectionqr,he2023conquer,
yan2023debiasedsqr,chen2024highdimqrtest}.
When observations are stored across multiple machines, estimation and inference account for communication constraints. Research in this setting includes distributed
inference for quantile regression processes, debiased estimation for high-dimensional sparse QR, and communication-efficient distributed estimation
\citep{volgushev2019distributedqr,zhao2020debiaseddistributedqr,
yang2026distributedqr}.
A complementary line of work considers how related datasets
can improve estimation in a target population, leading to
transfer learning methods for high-dimensional QR
\citep{qiao2024transferqr,zhang2025transferqr}.

For data arriving sequentially, QR procedures must be updated
without revisiting historical observations.
\citet{chen2019memoryqr} studied statistical inference for QR
under memory constraints.
\citet{wang2022renewableqr} developed a renewable QR estimator
using the current batch and historical summary statistics,
and \citet{jiang2022renewable} further considered renewable
estimation and variable selection.
To facilitate online updating with the nonsmooth check loss,
\citet{sun2023onlinesqr} proposed online renewable smooth QR
and established estimation consistency and asymptotic normality.
To allow for heterogeneity across incoming datasets,
\citet{chen2024heterogeneousqr} developed renewable QR for
heterogeneous streaming data.
In high dimensions, regularization introduces bias that must
be corrected for inference.
\citet{peng2024onlinedebiasedqr} developed a two-stage online
debiased Lasso procedure, while \citet{xie2025streamingqr}
established online estimation and debiased inference for
smoothed QR.


Among existing methods for renewable high-dimensional QR,
\citet{xie2025streamingqr} is most closely related to the present work.
Their renewable estimator combines the current smoothed loss with a quadratic historical approximation based on accumulated Hessian information. A key issue, however, is that the constants in their estimation error bounds grow
with the update index, leading to the requirement
\(B=o(\log N_B)\), where \(B\) is the number of batches and
\(N_B\) is the cumulative sample size.
This motivates the development of a renewable estimator
that achieves the corresponding offline convergence rates
without imposing the restriction \(B=o(\log N_B)\). 

This paper constructs a renewable surrogate loss that retains
both the linear and quadratic terms in second-order Taylor
expansions of the historical smoothed losses, while keeping
the current batch loss in its original form.
The historical linear and quadratic terms can be recovered
from recursively maintained summary statistics, without
revisiting the raw data.
A related gradient-enhanced surrogate construction for
high-dimensional generalized linear models was studied by
\citet{gao2026gradient}.
Here we develop renewable estimation and debiased inference
for high-dimensional smoothed QR. Theoretically we establish nonasymptotic \(\ell_1\)- and \(\ell_2\)-error
bounds that hold uniformly across updates, with constants
independent of the update index.
The resulting rates match the corresponding offline rates
for high-dimensional smoothed QR \citep{tan2022HDquantreg},
without requiring the restriction \(B=o(\log N_B)\).
We further construct a CLIME-type approximate inverse Hessian \citep{cai2011clime} and a one-step debiased estimator.
The resulting debiased estimator is 
asymptotically normal at each coordinate, and the renewable sandwich variance
estimator is consistent, yielding asymptotically valid coordinatewise confidence intervals.
Simulation studies show that the proposed estimator
closely tracks its offline counterpart in estimation and remains substantially more stable as the data are divided into more batches.
The results also show that the debiased estimator yields coverage probabilities reasonably close to
the nominal level.
An application to CSI~300 index returns illustrates
the practical usefulness of the proposed method for
high-dimensional streaming data.

The remainder of the paper is organized as follows.
Section~\ref{sec:model} introduces the QR model and its
convolution-smoothed formulation.
Section~\ref{sec:method} develops the renewable estimator
and online debiasing procedure, together with the
corresponding implementation algorithm.
Section~\ref{sec:theory} establishes update-uniform
estimation rates, coordinatewise asymptotic normality,
and consistency of the renewable variance estimator.
Section~\ref{sec:numer} presents the simulation studies,
while Section~\ref{sec:application} presents an empirical
application.
Section~\ref{dis} concludes.
Technical proofs and additional numerical results are
provided in the Appendix.

\paragraph{Notation.}
For a positive integer \(r\), write
\([r]=\{1,\ldots,r\}\).
Vectors and matrices are denoted by bold letters;
\((\cdot)^{\T}\) denotes transpose.
For a vector
\(\boldsymbol v=(v_1,\ldots,v_r)^{\T}\), define
\(\|\boldsymbol v\|_q
=(\sum_{j=1}^r|v_j|^q)^{1/q}\)
for \(1\leq q<\infty\),
\(\|\boldsymbol v\|_\infty=\max_{j\in[r]}|v_j|\),
and
\(\|\boldsymbol v\|_0
=|\operatorname{supp}(\boldsymbol v)|\),
where
\(\operatorname{supp}(\boldsymbol v)
=\{j\in[r]:v_j\neq0\}\).
For a matrix
\(\boldsymbol A=(A_{jk})\in\mathbb R^{r\times r'}\), let
\(\|\boldsymbol A\|_{\max}=\max_{j,k}|A_{jk}|\),
\(\|\boldsymbol A\|_{L_1}=\max_k\sum_j|A_{jk}|\),
and
\(\|\boldsymbol A\|_{\infty}=\max_j\sum_k|A_{jk}|\);
\(\|\boldsymbol A\|_{\op}\) denotes its operator norm.
For a symmetric matrix \(\boldsymbol A\),
\(\lambda_{\min}(\boldsymbol A)\) and
\(\lambda_{\max}(\boldsymbol A)\) denote its smallest
and largest eigenvalues.
For nonnegative sequences \(a_n\) and \(b_n\),
\(a_n\lesssim b_n\) means \(a_n\leq Cb_n\),
\(a_n\gtrsim b_n\) means \(b_n\lesssim a_n\),
and \(a_n\asymp b_n\) means both relations hold,
where \(C>0\) is independent of the update index,
dimension, and sample size and may change from line
to line.
We also write \(a\vee b=\max(a,b)\) and
\(a\wedge b=\min(a,b)\).
The notation \(O_{\Pp}(\cdot)\) and \(o_{\Pp}(\cdot)\)
has its usual meaning;
\(\to_{\Pp}\) and \(\Longrightarrow\) denote convergence
in probability and in distribution, respectively.
Finally, \(z_u\) denotes the \(u\)-quantile of the
standard normal distribution.

\section{Model and convolution smoothing}
\label{sec:model}

We first introduce the basic setting and model.
At the \(b\)-th update, the incoming batch is
\(\cD_b=\{(Y_{bi},\bX_{bi})\in\mathbb R\times\mathbb R^p:
1\leq i\leq n_b\}\), and
\(N_b=\sum_{s=1}^b n_s\) denotes the cumulative sample size.
The batches are mutually independent, and observations within each
batch are independently and identically distributed. Throughout this paper,
let \(X_{bi,1}\equiv1\) be the intercept.

Fix a quantile level \(0<\tau<1\). We consider the linear quantile
regression model
\begin{equation}
Y_{bi}=\bX_{bi}^{\T}\bbeta^*+\varepsilon_{bi},
\qquad
\Pp(\varepsilon_{bi}\leq0\mid\bX_{bi})=\tau,
\label{eq:unified-quantile-model}
\end{equation}
where \(\bbeta^*\in\mathbb R^p\) is sparse. 
Under \eqref{eq:unified-quantile-model},
\(\bX_{bi}^{\T}\bbeta^*\) is the conditional \(\tau\)th quantile
of \(Y_{bi}\) given \(\bX_{bi}\).
Quantile regression estimates this conditional quantile function
by minimizing a sum of asymmetrically weighted absolute deviations
\citep{Koenker2001}.
For batch \(b\), the corresponding empirical loss is
\begin{equation}
\widehat Q_b(\bbeta)
=
\frac{1}{n_b}
\sum_{i=1}^{n_b}
\rho_\tau\left(
Y_{bi}-\bX_{bi}^{\T}\bbeta
\right),
\label{eq:unified-quantile-loss}
\end{equation}
where \(\rho_\tau(u)=u\{\tau-\ind(u<0)\}\) is the check loss.

The non-smoothness of the check loss poses challenges for both
computation and theoretical analysis
\citep{tan2022HDquantreg,he2023conquer}.
We therefore adopt the convolution smoothing approach of
\citet{fernandes2021smoothing}.
Specifically, let \(K:\mathbb R\to[0,\infty)\) be a symmetric
kernel density, and write
\(
\cK(t)=\int_{-\infty}^{t}K(u)\,du
\)
for its cumulative distribution function.
For a bandwidth \(h>0\), define \(K_h(u)=h^{-1}K(u/h)\).
The convolution-smoothed check loss is then given by
\[
\ell_{\tau,h}(v)
=
\int_{-\infty}^{+\infty}
\rho_\tau(u)K_h(u-v)\,du.
\]

For batch \(b\), let \(h_b>0\) denote the bandwidth and define
the smoothed empirical loss
\begin{equation}
\widehat L_{b,h_b}(\bbeta)
=
\frac{1}{n_b}
\sum_{i=1}^{n_b}
\ell_{\tau,h_b}
\left(
Y_{bi}-\bX_{bi}^{\T}\bbeta
\right).
\label{eq:batch-loss}
\end{equation}
Its score and Hessian are
\begin{align}
\widehat S_{b,h_b}(\bbeta)
&=
\frac{1}{n_b}
\sum_{i=1}^{n_b}
\bX_{bi}
\left[
\cK\left(
\frac{\bX_{bi}^{\T}\bbeta-Y_{bi}}{h_b}
\right)
-\tau
\right],
\label{eq:batch-score}\\
\widehat H_{b,h_b}(\bbeta)
&=
\frac{1}{n_b}
\sum_{i=1}^{n_b}
\bX_{bi}\bX_{bi}^{\T}
K_{h_b}
\left(
\bX_{bi}^{\T}\bbeta-Y_{bi}
\right).
\label{eq:batch-hessian}
\end{align}

\section{Renewable estimation with historical scores}
\label{sec:method}

\subsection{Renewable surrogate}

To update the estimator without revisiting historical data, we
approximate each historical batch loss by a second-order Taylor
expansion. Let \(\check\bbeta_s\in\mathbb R^p\) denote the renewable
estimator obtained after processing batch \(s\). Expanding
\(\widehat L_{s,h_s}(\bbeta)\) around \(\check\bbeta_s\) gives
\begin{align}
\widehat L_{s,h_s}(\bbeta)
&\approx
\widehat L_{s,h_s}(\check{\bbeta}_s)
+
\widehat S_{s,h_s}(\check{\bbeta}_s)^{\T}
(\bbeta-\check{\bbeta}_s)
+
\frac{1}{2}
(\bbeta-\check{\bbeta}_s)^{\T}
\widehat H_{s,h_s}(\check{\bbeta}_s)
(\bbeta-\check{\bbeta}_s).
\label{eq:ge-taylor}
\end{align}
Up to terms independent of \(\bbeta\), the right-hand side
of \eqref{eq:ge-taylor} is
\begin{align*}
&\frac{1}{2}
\bbeta^{\T}
\widehat H_{s,h_s}(\check{\bbeta}_s)
\bbeta
+
\left\{
\widehat S_{s,h_s}(\check{\bbeta}_s)
-
\widehat H_{s,h_s}(\check{\bbeta}_s)
\check{\bbeta}_s
\right\}^{\T}
\bbeta.
\end{align*}
Collecting the quadratic and linear coefficients across batches,
we define the cumulative summaries
\begin{align*}
\mathbf H_s
&=
\sum_{r=1}^s
n_r\widehat H_{r,h_r}(\check{\bbeta}_r),\qquad
\mathbf G_s
=
\sum_{r=1}^s n_r
\left\{
\widehat S_{r,h_r}(\check{\bbeta}_r)
-
\widehat H_{r,h_r}(\check{\bbeta}_r)
\check{\bbeta}_r
\right\}.
\end{align*}
When batch \(\cD_b\) arrives, we combine these approximations for
the historical batches with the current batch loss
\(n_b\widehat L_{b,h_b}(\bbeta)\). This gives the renewable surrogate loss
\begin{equation}
\widetilde L_b(\bbeta)
=
\frac{1}{N_b}
\left\{
\frac{1}{2}
\bbeta^{\T}
\mathbf H_{b-1}\bbeta
+
\mathbf G_{b-1}^{\T}\bbeta
+
n_b\widehat L_{b,h_b}(\bbeta)
\right\}.
\label{eq:ge-renewable-loss}
\end{equation}
The corresponding renewable score and Hessian are
\begin{align*}
\nabla\widetilde L_b(\bbeta)
&=
\frac{1}{N_b}
\left\{
\mathbf H_{b-1}\bbeta
+
\mathbf G_{b-1}
+
n_b\widehat S_{b,h_b}(\bbeta)
\right\},\\
\nabla^2\widetilde L_b(\bbeta)
&=
\frac{1}{N_b}
\left\{
\mathbf H_{b-1}
+
n_b\widehat H_{b,h_b}(\bbeta)
\right\}.
\end{align*}

\begin{remark}
By \eqref{eq:ge-renewable-loss}, the historical component
of the renewable surrogate loss is
\(
N_b^{-1}\{
\frac12\bbeta^\T\mathbf H_{b-1}\bbeta
+\mathbf G_{b-1}^\T\bbeta
\}.
\)
Writing
\(\boldsymbol\Delta_{b-1}
=\bbeta-\check\bbeta_{b-1}\),
and ignoring constants independent of \(\bbeta\), we obtain
\[
\begin{aligned}
&\underbrace{
\frac{1}{N_b}
(\mathbf H_{b-1}\check\bbeta_{b-1}
+\mathbf G_{b-1})^\T
\boldsymbol\Delta_{b-1}
}_{\text{linear term}}+
\underbrace{
\frac{1}{2N_b}
\boldsymbol\Delta_{b-1}^\T
\mathbf H_{b-1}\boldsymbol\Delta_{b-1}
}_{\text{quadratic term}}.
\end{aligned}
\]
The linear term can also be written as
\(
\frac{N_{b-1}}{N_b}
\nabla\widetilde L_{b-1}(\check\bbeta_{b-1})^\T
\boldsymbol\Delta_{b-1}.
\)
The quadratic term has the curvature-only form used by
\citet{xie2025streamingqr}, whereas the linear term is
omitted in their renewable surrogate.

In the unpenalized case, the linear term vanishes
by the first-order optimality condition
\(
\nabla\widetilde L_{b-1}(\check\bbeta_{b-1})=0.
\)
Under \(\ell_1\) penalization, however, the KKT condition gives
\(
\nabla\widetilde L_{b-1}(\check\bbeta_{b-1})
=-\lambda_{b-1}\boldsymbol\kappa_{b-1},
\)
where
\(
\boldsymbol\kappa_{b-1}
\in\partial\|\check\bbeta_{b-1}\|_1
\)
and \(\|\boldsymbol\kappa_{b-1}\|_\infty\leq1\).
Consequently, the omitted linear term satisfies
\[
\begin{aligned}
&\left|
\frac{1}{N_b}
(\mathbf H_{b-1}\check\bbeta_{b-1}
+\mathbf G_{b-1})^\T
\boldsymbol\Delta_{b-1}
\right|\leq
\frac{N_{b-1}}{N_b}
\lambda_{b-1}\|\boldsymbol\Delta_{b-1}\|_1.
\end{aligned}
\]
At \(\bbeta=\bbeta^*\), this bound is
\(O_{\Pp}(s_0\lambda_{b-1}^2)\),
which need not be of smaller order than the quadratic term.
More importantly, omitting the linear term introduces a
first-order score discrepancy
\(
-\frac{N_{b-1}}{N_b}
\lambda_{b-1}\boldsymbol\kappa_{b-1},
\)
which need not be \(o(\lambda_b)\).
Such errors may propagate across renewable updates.
In contrast, retaining the historical linear term eliminates
this first-order discrepancy, leaving
\begin{equation}
\nabla\widetilde L_b(\bbeta^*)
-
\frac{1}{N_b}
\sum_{s=1}^b n_s
\widehat S_{s,h_s}(\bbeta^*)
=
\frac{1}{N_b}
\sum_{s=1}^{b-1}n_sR_s,
\label{eq:renewable-score-discrepancy}
\end{equation}
where \(R_s\) is the remainder in the Taylor expansion of the batch score. We can give some mild conditions to ensure  the accumulated
remainder is \(o_{\Pp}(\lambda_b)\), thereby avoiding error
accumulation across updates, as demonstrated in Section~\ref{sec:theory}.
\end{remark}

\subsection{Online estimation}

At update \(b\), we obtain \(\check\bbeta_b\) by minimizing the
\(\ell_1\)-penalized surrogate loss:
\begin{equation}
\check\bbeta_b
\in
\argmin_{\bbeta\in\mathbb R^p}
\left\{
\widetilde L_b(\bbeta)
+
\lambda_b\|\bbeta\|_1
\right\},
\label{eq:ge-estimator}
\end{equation}
where \(\lambda_b>0\) is a regularization parameter.

We solve \eqref{eq:ge-estimator} by the proximal gradient descent algorithm.
For \(b\geq2\), we initialize the iterations at
\(\bbeta^{(0)}=\check\bbeta_{b-1}\).
At iteration \(t\), we update
\begin{equation}
\bbeta^{(t+1)}
=
\operatorname{prox}_{\eta_t\lambda_b\|\cdot\|_1}
\left\{
\bbeta^{(t)}
-
\eta_t\nabla\widetilde L_b(\bbeta^{(t)})
\right\},
\label{eq:proximal-beta-update}
\end{equation}
where \(\eta_t>0\) is the step size. The proximal operator
performs soft thresholding componentwise, mapping each
coordinate \(u_j\) of \(\boldsymbol u\in\mathbb R^p\) to
\(\operatorname{sgn}(u_j)(|u_j|-\eta_t\lambda_b)_+\).
The iterations are repeated until convergence. Once
\(\check\bbeta_b\) is obtained, we update the cumulative
summaries as
\begin{align}
\mathbf H_b
&=
\mathbf H_{b-1}
+
n_b\widehat H_{b,h_b}(\check{\bbeta}_b),
\qquad
\mathbf G_b
=
\mathbf G_{b-1}
+
n_b
\left\{
\widehat S_{b,h_b}(\check{\bbeta}_b)
-
\widehat H_{b,h_b}(\check{\bbeta}_b)
\check{\bbeta}_b
\right\}.
\label{renewable_H_G}
\end{align}

\subsection{Online debiased estimation}
\label{sec:debiased-estimation}

To correct for regularization bias, we construct a one-step
debiased estimator for each coefficient.
Since \(\mathbf H_b/N_b\) may be singular in high dimensions,
we obtain an approximate inverse direction
\(\widehat{\boldsymbol{\Theta}}_{b,k}\) for coordinate
\(k\in\{1,\ldots,p\}\) by solving the CLIME-type optimization
problem \citep{cai2011clime}
\begin{equation}
\widehat{\boldsymbol{\Theta}}_{b,k}
=
\argmin_{\boldsymbol v\in\mathbb R^p}
\|\boldsymbol v\|_1
\quad\text{subject to}\quad
\left\|
\frac{\mathbf H_b}{N_b}\boldsymbol v
-
\boldsymbol e_k
\right\|_\infty
\leq\zeta_b,
\label{eq:approx-inverse}
\end{equation}
where \(\boldsymbol e_k\in\mathbb R^p\) is the \(k\)-th canonical
basis vector and \(\zeta_b>0\) is a tolerance parameter.

The debiased estimator of \(\beta_j^*\) is
\begin{equation}
\check\beta_{b,j}^{\mathrm{de}}
=
\check\beta_{b,j}
-
\widehat{\boldsymbol{\Theta}}_{b,j}^{\T}
\nabla\widetilde L_b(\check{\bbeta}_b),
\qquad j=1,\ldots,p.
\label{eq:debiased-estimator}
\end{equation}
The renewable score in \eqref{eq:debiased-estimator} can be
evaluated from the cumulative summaries as
\begin{align}
\nabla\widetilde L_b(\check{\bbeta}_b)
&=
\frac{1}{N_b}
\left\{
\mathbf H_b\check{\bbeta}_b
+
\mathbf G_b
\right\}
\notag\\
&=
\frac{1}{N_b}
\sum_{s=1}^b n_s
\left[
\widehat S_{s,h_s}(\check{\bbeta}_s)
+
\widehat H_{s,h_s}(\check{\bbeta}_s)
\left(
\check{\bbeta}_b
-
\check{\bbeta}_s
\right)
\right].
\label{eq:renewable-score-identity}
\end{align}

The asymptotic normality of the online debiased estimator
in \eqref{eq:debiased-estimator} is established in
Section~\ref{sec:theory}.
For variance estimation, let
\(
\mathcal V_b
=
\frac{1}{N_b}\sum_{s=1}^b n_s\mathcal V_{s,h_s},
\)
where
\(
\mathcal V_{s,h_s}
=
n_s\Var\left\{
\widehat S_{s,h_s}(\bbeta^*)
\right\}.
\)
We estimate \(\mathcal V_b\) recursively by
\begin{equation}
\begin{aligned}
\mathbf W_b
&=
\mathbf W_{b-1}
+
\sum_{i=1}^{n_b}
\bX_{bi}\bX_{bi}^{\T}
\left[
\cK\left\{
\frac{\bX_{bi}^{\T}\check{\bbeta}_b-Y_{bi}}{h_b}
\right\}
-\tau
\right]^2,
\qquad
\widehat{\mathcal V}_b
=
\frac{\mathbf W_b}{N_b}.
\end{aligned}
\label{eq:renewable-score-variance}
\end{equation}
The asymptotic variance of
\(\sqrt{N_b}(\check\beta_{b,j}^{\mathrm{de}}-\beta_j^*)\) is then estimated by
\begin{equation}
\widehat\sigma_{b,j}^2
=
\widehat{\boldsymbol{\Theta}}_{b,j}^{\T}
\widehat{\mathcal V}_b
\widehat{\boldsymbol{\Theta}}_{b,j},
\qquad j=1,\ldots,p.
\label{var-estimate}
\end{equation}

\begin{remark}
The decomposition in \eqref{eq:renewable-score-identity}
reveals two components of online debiasing.
The score term corresponds to the usual correction for
regularization bias, while the Hessian term provides a
first-order correction for the online approximation error
arising from evaluating historical scores at
\(\check{\bbeta}_s\) rather than at the current estimate
\(\check{\bbeta}_b\).
Related corrections are used in the online debiasing
procedures of
\citet{xie2025streamingqr,rao2025density,luo2023streamingglm}.
In our formulation, the two corrections are incorporated
into a single renewable score, so
\eqref{eq:debiased-estimator} retains the standard one-step
form of an offline debiased estimator while preserving
the renewable structure.
\end{remark}

\subsection{Selection of tuning parameters}
\label{sec:tuning}

We select the initial tuning parameters
\((\lambda_1,h_1,\zeta_1)\) by five-fold cross-validation
on the first batch. For subsequent batches, the tuning
parameters are obtained by scaling these 
initial values according to their theoretical rates:
\begin{equation}
\begin{aligned}
\lambda_b
&=
\left(\frac{N_1}{N_b}\right)^{1/2}\lambda_1,\qquad
h_b
=
\left(\frac{N_1}{N_b}\right)^{3/10}h_1,\qquad
\zeta_b
=
\frac{\widetilde{\mathcal R}_{\zeta,b}}
{\widetilde{\mathcal R}_{\zeta,1}}\zeta_1,
\qquad b\geq2.
\end{aligned}
\label{eq:tuning-update}
\end{equation}
Here, \(\widetilde{\mathcal R}_{\zeta,b}\) is obtained from
\(\mathcal R_{\zeta,b}\) in \eqref{eq:zeta-rate-factor}
by omitting the unknown sparsity factor \(s_0\) in practice.

This strategy differs from the rolling-origin recalibration
(ROR) approach used in existing online methods, which selects
the tuning parameter by minimizing the prediction error on the
current batch using the estimates obtained at the preceding
update for each candidate tuning value
\citep{xie2025streamingqr,luo2023streamingglm}.
Our procedure avoids maintaining and updating separate estimates
for multiple candidate tuning values in subsequent batches,
reducing the associated computational and storage costs.

\subsection{Algorithmic implementation}

Algorithm~\ref{alg:gradient-enhanced-renewable} summarizes the
renewable estimation and inference procedure for smoothed
quantile regression.

\begin{algorithm}
\caption{Renewable estimation and inference for smoothed
quantile regression}
\label{alg:gradient-enhanced-renewable}

\begin{algorithmic}[1]
\REQUIRE Streaming batches \(\cD_1,\cD_2,\ldots\);
quantile level \(\tau\);
candidate multiplier grids
\(\mathcal C_\lambda\), \(\mathcal C_h\), and
\(\mathcal C_\zeta\);
target coordinates \(\mathcal I\subseteq[p]\);
significance level \(0<\alpha<1\).

\STATE Initialize \(N_0=0\),
\(\mathbf H_0=\boldsymbol0_{p\times p}\),
\(\mathbf G_0=\boldsymbol0_p\), and
\(\mathbf W_0=\boldsymbol0_{p\times p}\).

\FOR{\(b=1,2,\ldots\)}

    \STATE Read \(\cD_b\) and set \(N_b=N_{b-1}+n_b\).

    \IF{\(b=1\)}
        \STATE Select \((\lambda_1,h_1,\zeta_1)\) by
        five-fold cross-validation on \(\cD_1\) using
        \(\mathcal C_\lambda\), \(\mathcal C_h\), and
        \(\mathcal C_\zeta\).
    \ELSE
        \STATE Set \((\lambda_b,h_b,\zeta_b)\) according to
        \eqref{eq:tuning-update}.
    \ENDIF

    \STATE Obtain \(\check{\bbeta}_b\) by iterating
    the following update until convergence:
    \[
    \bbeta^{(t+1)}
    =
    \operatorname{prox}_{\eta_t\lambda_b\|\cdot\|_1}
    \!\left[
        \bbeta^{(t)}
        -
        \frac{\eta_t}{N_b}
        \left\{
            \mathbf H_{b-1}\bbeta^{(t)}
            +\mathbf G_{b-1}
            +n_b\widehat S_{b,h_b}(\bbeta^{(t)})
        \right\}
    \right].
    \]

    \STATE Update the summary statistics:
    \[
    \begin{aligned}
    \mathbf H_b
    &=
    \mathbf H_{b-1}
    +n_b\widehat H_{b,h_b}(\check{\bbeta}_b),
    \\
    \mathbf G_b
    &=
    \mathbf G_{b-1}
    +n_b
    \left\{
        \widehat S_{b,h_b}(\check{\bbeta}_b)
        -
        \widehat H_{b,h_b}(\check{\bbeta}_b)
        \check{\bbeta}_b
    \right\},
    \\
    \mathbf W_b
    &=
    \mathbf W_{b-1}
    +
    \sum_{i=1}^{n_b}
    \bX_{bi}\bX_{bi}^{\T}
    \left[
        \cK\left\{
            \frac{
                \bX_{bi}^{\T}\check{\bbeta}_b-Y_{bi}
            }{h_b}
        \right\}
        -\tau
    \right]^2.
    \end{aligned}
    \]

    \FOR{each \(j\in\mathcal I\)}

        \STATE Compute the inverse direction:
        \[
        \begin{aligned}
        \widehat{\boldsymbol\Theta}_{b,j}
        &\in
        \argmin_{\boldsymbol v\in\mathbb R^p}
        \|\boldsymbol v\|_1
        \quad \text{subject to}\quad
        \left\|
            \frac{\mathbf H_b}{N_b}\boldsymbol v
            -\boldsymbol e_j
        \right\|_\infty
        \leq\zeta_b.
        \end{aligned}
        \]

        \STATE Compute the debiased estimate and variance estimate:
        \[
        \begin{aligned}
        \check\beta_{b,j}^{\rm de}
        &=
        \check\beta_{b,j}
        -
        \widehat{\boldsymbol\Theta}_{b,j}^{\T}
        \nabla\widetilde L_b(\check{\bbeta}_b),
        \\
        \widehat\sigma_{b,j}^2
        &=
        \widehat{\boldsymbol\Theta}_{b,j}^{\T}
        \widehat{\mathcal V}_b
        \widehat{\boldsymbol\Theta}_{b,j},
        \end{aligned}
        \]
        where
        \(\nabla\widetilde L_b(\check{\bbeta}_b)
        =
        (\mathbf H_b\check{\bbeta}_b+\mathbf G_b)/N_b\)
        and
        \(\widehat{\mathcal V}_b=\mathbf W_b/N_b\).

        \STATE Construct the confidence interval:
        \[
        \left[
            \check\beta_{b,j}^{\rm de}
            -
            z_{1-\alpha/2}
            \frac{\widehat\sigma_{b,j}}{\sqrt{N_b}},
            \quad
            \check\beta_{b,j}^{\rm de}
            +
            z_{1-\alpha/2}
            \frac{\widehat\sigma_{b,j}}{\sqrt{N_b}}
        \right].
        \]

    \ENDFOR

    \STATE Release \(\cD_b\) from memory.

\ENDFOR
\end{algorithmic}
\end{algorithm}

\section{Theory}
\label{sec:theory}

This section establishes uniform estimation error bounds
for the renewable estimator and coordinatewise asymptotic
normality of the debiased estimator. To clarify theoretical results, we first introduce some notations.

Let \(B\) denote the number of batches, which may increase with the total sample size \(N_B\).
For bounds that hold simultaneously over \(b=1,\ldots,B\),
we assume \(Bp^{-\nu}=o(1)\) for some fixed \(\nu>0\). Define the active index set
\(S_0=\supp(\bbeta^*)\) and \(s_0=|S_0|\geq1\).
For batch \(s\), let
\(
S_{s,h}(\bbeta)
=
\E\{\widehat S_{s,h}(\bbeta)\}
\)
and
\(
H_{s,h}(\bbeta)
=
\E\{\widehat H_{s,h}(\bbeta)\}
\).
The cumulative empirical and population scores at update \(b\)
are
\(
\widehat{\mathbb S}_b(\bbeta)
=
N_b^{-1}\sum_{s=1}^b n_s
\widehat S_{s,h_s}(\bbeta)
\)
and
\(
\mathbb S_b(\bbeta)
=
N_b^{-1}\sum_{s=1}^b n_s
S_{s,h_s}(\bbeta)
\),
respectively.
For \(r>0\), define
\(
\overline h_{r,b}
=
N_b^{-1}\sum_{s=1}^b n_sh_s^r
\).
For \(\alpha>0\), \(\|\cdot\|_{\psi_\alpha}\) denotes
the sub-Weibull Orlicz norm; \(\alpha=2\) and \(\alpha=1\)
correspond to the sub-Gaussian and sub-exponential norms,
respectively. Write
\(
\varepsilon_{si}
=
Y_{si}-\bX_{si}^{\T}\bbeta^*
\)
and let \(f_s(\cdot\mid\bX)\) denote its conditional density.

\begin{assumption}[Sampling design]
\label{ass:sampling-design}
Let
\(
\boldsymbol\Sigma_s
=
\E(\bX_{si}\bX_{si}^{\T})
\).
There exist constants
\(0<\underline\kappa_X\leq\overline\kappa_X<\infty\)
and \(\nu_0>0\) such that
\(
\underline\kappa_X
\leq
\lambda_{\min}(\boldsymbol\Sigma_s)
\leq
\lambda_{\max}(\boldsymbol\Sigma_s)
\leq
\overline\kappa_X
\)
and
\(
\Pp\left(
\left|
\boldsymbol u^{\T}
\boldsymbol\Sigma_s^{-1/2}\bX_{si}
\right|
>
\nu_0\|\boldsymbol u\|_2t
\right)
\leq
2\exp(-t^2/2)
\)
for all \(s=1,\ldots,B\),
\(\boldsymbol u\in\mathbb R^p\), and \(t>0\).
\end{assumption}

\begin{assumption}[Conditional density]
\label{ass:density}
There exist constants \(0<f_-\leq f_+<\infty\) and
\(0\leq L_f<\infty\) such that, almost surely,
\(
f_s(0\mid\bX_{si})\geq f_-
\),
\(
\sup_{u\in\mathbb R}f_s(u\mid\bX_{si})\leq f_+
\),
and
\(
|f_s(u\mid\bX_{si})-f_s(0\mid\bX_{si})|
\leq L_f|u|
\)
for all \(s=1,\ldots,B\) and \(u\in\mathbb R\).
\end{assumption}

\begin{assumption}[Convolution kernel]
\label{ass:kernel}
The kernel \(K\) is a symmetric density,
with
\(
\kappa_2=\int_{\mathbb R}u^2K(u)\,du<\infty
\),
\(
\kappa_\ell=\inf_{|u|\leq1}K(u)>0
\),
and
\(
\kappa_u=\sup_{u\in\mathbb R}K(u)<\infty
\).
Moreover, \(K\) is twice continuously differentiable, with
\(
\kappa_u'=\sup_{u\in\mathbb R}|K'(u)|<\infty
\)
and
\(
\kappa_u''=\sup_{u\in\mathbb R}|K''(u)|<\infty
\).
Its first derivative satisfies
\(
\int_{\mathbb R}\{K'(u)\}^2\,du<\infty
\)
and
\(
\int_{\mathbb R}|uK'(u)|\,du<\infty
\).
\end{assumption}

\begin{remark}
\label{rem:theory-assumptions}
Assumption~\ref{ass:sampling-design} is used to establish
concentration bounds for the scores and Hessians.
The density condition in Assumption~\ref{ass:density},
together with kernel symmetry and the finite second moment
in Assumption~\ref{ass:kernel}, gives the \(O(h_s^2)\)
score bias bound in Lemma~\ref{lem:smoothing-bias}.
The bounded kernel derivatives and the additional
integrability conditions on \(K'\) are used to control
the historical Taylor remainders.
These design, density, and basic kernel conditions are
commonly used in the analysis of smoothed quantile
regression
\citep{tan2022HDquantreg,he2023conquer,yan2023debiasedsqr}.
Here, the design and density conditions
are required to hold uniformly across batches.
Similar conditions are imposed in the streaming setting
by \citet{xie2025streamingqr}.
\end{remark}

\subsection{Estimation error bounds}

\begin{lemma}[Smoothing bias of the population score]
\label{lem:smoothing-bias}
Under Assumptions~\ref{ass:sampling-design}--\ref{ass:kernel}, uniformly
over \(b\leq B\),
$$
\|S_{b,h_b}(\bbeta^*)\|_\infty
\leq
\|S_{b,h_b}(\bbeta^*)\|_2
\leq
\frac{L_f\kappa_2}{2}\,
\overline\kappa_X^{1/2}h_b^2.
$$
\end{lemma}

\begin{lemma}[Cumulative score concentration]
\label{lem:cumulative-score}
Under Assumption~\ref{ass:sampling-design}, for any fixed
\(\nu>0\), there exists a constant \(C_\nu>0\) such that
\[
\left\|
\widehat{\mathbb S}_b(\bbeta^*)
-
\mathbb S_b(\bbeta^*)
\right\|_\infty
\leq
C_\nu
\left(\frac{\log p}{N_b}\right)^{1/2},
\qquad b=1,\ldots,B,
\]
simultaneously with probability at least
\(1-2Bp^{-\nu}\).
\end{lemma}

Lemmas~\ref{lem:smoothing-bias}
and~\ref{lem:cumulative-score} imply that
\(
\|\widehat{\mathbb S}_b(\bbeta^*)\|_\infty
\lesssim
(\log p/N_b)^{1/2}+\overline h_{2,b}
\)
simultaneously for \(b=1,\ldots,B\) with high probability.
The two terms correspond to sampling variability and
smoothing bias, respectively.
The following theorem then establishes \(\ell_1\)- and
\(\ell_2\)-estimation error bounds for
\(\check{\bbeta}_b\) that hold simultaneously
for \(b=1,\ldots,B\).

\begin{theorem}
\label{thm:estimation-error}
Suppose Assumptions~\ref{ass:sampling-design}--\ref{ass:kernel} hold. Let
\(h_s=c_h(s_0\log p/N_s)^{\gamma/3}\), with
\(\gamma\in[3/4,1)\), and let
\(\lambda_s=c_\lambda(\log p/N_s)^{1/2}\),
for \(s=1,\ldots,B\), where \(c_h>0\) and \(c_\lambda>0\), with
\(c_\lambda\) sufficiently large. Define
\(n_{\min}=\min_{s\leq B}n_s\) and
\(n_{\max}=\max_{s\leq B}n_s\). Suppose that
\(s_0\log p/N_1=o(1)\) and
\(n_{\min}\gtrsim {(\log p)^2}\).
Assume further that
\begin{equation}
\begin{split}
\max_{2\leq b\leq B}\Bigg[
&s_0\lambda_b
\{1+\log(N_{b-1}/N_1)\}+\\
&
s_0^2\lambda_b
\left\{
\left(\frac{\log p}{n_{\min}h_{b-1}^3}\right)^{1/2}
+
\frac{\log p\,\{\log(n_{\max}\vee p)\}^{1/2}}
{n_{\min}h_{b-1}^2}
+
\frac{s_0\lambda_{b-1}}{h_{b-1}^3}
\right\}
\Bigg]
=o(1).
\end{split}
\label{eq:estimation-initial-scaling}
\end{equation}
Then there exist constants \(C_1,C_2>0\) such that, simultaneously for
\(b=1,\ldots,B\),
\begin{equation*}
\|\check{\bbeta}_b-\bbeta^*\|_2
\leq C_2\sqrt{s_0}\lambda_b,
\qquad
\|\check{\bbeta}_b-\bbeta^*\|_1
\leq C_1s_0\lambda_b,
\end{equation*}
with probability at least \(1-C_\nu B p^{-\nu}\).
\end{theorem}

\begin{remark}
\label{rem:estimation-scaling}
Theorem~\ref{thm:estimation-error} establishes
\(\ell_1\)- and \(\ell_2\)-error bounds that hold
simultaneously across all updates, with constants
independent of the update index \(b\).
By contrast, \citet{xie2025streamingqr} obtain
\(
\|\widehat{\boldsymbol\beta}_{h_b}-\boldsymbol\beta^*\|_2
\leq
C_{2,b}\sqrt{s_0}\lambda_b
\)
and
\(
\|\widehat{\boldsymbol\beta}_{h_b}-\boldsymbol\beta^*\|_1
\leq
C_{1,b}s_0\lambda_b,
\)
where
\(C_{1,b}\asymp(1+c_1)^{2(b-1)}\)
and
\(C_{2,b}\asymp(1+c_2)^{b-1}\)
for some positive constants \(c_1\) and \(c_2\).
To control the accumulation of historical approximation
errors, their Theorem~2 imposes the scaling condition
\[
\frac{
C_{1,b}^{2}\{1+\log(N_b/N_1)\}
}{
(N_b/N_1)^{1-\gamma}
}
\leq M_1
\]
for some positive constant \(M_1\), and they further
consider the regime \(B=o\{\log(N_B)\}\).
In particular, for equal-sized batches, \(N_b/N_1=b\),
their scaling condition reduces to
\[
\frac{
(1+c_1)^{4(b-1)}(1+\log b)
}{
b^{1-\gamma}
}
=O(1),
\]
which cannot hold when \(B\to\infty\).
In contrast, our scaling condition
\eqref{eq:estimation-initial-scaling} does not involve
exponentially growing factors in the update index.
It ensures that the accumulated historical score remainder
\(
N_b^{-1}\sum_{s=1}^{b-1}n_sR_s
\)
is uniformly negligible in the \(\ell_\infty\)-norm
relative to the regularization level \(\lambda_b\).
Consequently, our analysis allows the number of updates
to diverge under suitable scaling conditions while
maintaining the estimation error rates of the
corresponding offline estimator.

For the initial batch size, Theorem~2 of
\citet{xie2025streamingqr} requires
\(
N_1\geq(s_0\log p)^{(3-\gamma)/(1-\gamma)}.
\)
Under the same bandwidth and regularization orders,
the last term in \eqref{eq:estimation-initial-scaling}
satisfies
\[
\frac{s_0^3\lambda_b\lambda_{b-1}}{h_{b-1}^3}
\lesssim
\frac{
s_0^{3-\gamma}(\log p)^{1-\gamma}
}{
N_1^{1-\gamma}
}.
\]
Thus, a sufficient condition for this term to be uniformly
negligible is
\(
s_0^{(3-\gamma)/(1-\gamma)}\log p=o(N_1),
\)
which has a substantially weaker dependence on \(\log p\)
than the initial batch size requirement of
\citet{xie2025streamingqr}, allowing for higher-dimensional
settings or smaller initial batches, subject to the
remaining scaling conditions.
\end{remark}

\subsection{Asymptotic normality}

For inference, define
\(
\mathcal J_b
=\frac{1}{N_b}\sum_{s=1}^bn_sH_{s,h_s}(\bbeta^*)\) and \(
\boldsymbol\Theta_b=\mathcal J_b^{-1}\). Write
\(\widehat{\boldsymbol\Theta}_b
=(\widehat{\boldsymbol\Theta}_{b,1},\ldots,
\widehat{\boldsymbol\Theta}_{b,p})\), where each column is defined by
\eqref{eq:approx-inverse}.

\begin{assumption}[Approximate sparsity of the inverse Hessian]
\label{ass:inverse-hessian}
There exists some constant \(M_\Theta>0\) such that
\(
\sup_{b\leq B}\|\boldsymbol\Theta_b\|_{L_1}
\leq M_\Theta.
\)
In addition, for some \(q\in[0,1)\),
\(
\max_{b\leq B}\max_{1\leq k\leq p}
\sum_{\ell=1}^p
|\Theta_{b,\ell k}|^q
\leq s_{\Theta,q},
\)
where \(s_{\Theta,q}\geq1\) is allowed to diverge with \(p\) and
\(N_B\).
\end{assumption}

Assumption~\ref{ass:inverse-hessian} is required only for
debiasing and variance estimation. The bound
\(
\|\boldsymbol\Theta_b\|_{L_1}\leq M_\Theta
\)
controls the stability of the one-step correction, while the
\(\ell_q\)-condition accommodates both exact sparsity (\(q=0\)) and
weak sparsity (\(0<q<1\)) of the inverse-Hessian columns, as in the
CLIME and debiased-inference literature
\citep{cai2011clime,
vandegeer2014asymptotically,
ning2017general,yan2023debiasedsqr}.

\begin{lemma}[Rate of the approximate inverse Hessian]
\label{lem:inverse-rate}
Assume that the conditions of Theorem~\ref{thm:estimation-error} and Assumption~\ref{ass:inverse-hessian} hold.
{Suppose in addition that
\(n_{\min}\gtrsim s_0^2\log p\vee s_0(\log p)^2\).} Let \(C>0\) be a sufficiently large constant, and set \(C_\zeta=CM_\Theta>0\). Define
\(
\zeta_b
=
C_\zeta \mathcal R_{\zeta,b}, \) where
\begin{align}
\label{eq:zeta-rate-factor}
\mathcal R_{\zeta,b}=
\left(\frac{\log p}{N_bh_b}\right)^{1/2}
+\frac{\log p}{N_bh_b}
+s_0\lambda_b
\left\{
\left(\frac{\log p}{n_{\min,b}h_b^3}\right)^{1/2}
+
\frac{\log p\,\{\log(n_{\max,b}\vee p)\}^{1/2}}
{n_{\min,b}h_b^2}
+
\frac{\lambda_b}{h_b^3}
\right\},
\end{align}
and \(n_{\min,b}\) and \(n_{\max,b}\) denote the running minimum and maximum batch sizes, respectively. Then, with probability at least \(1-C_\nu Bp^{-\nu}\), the following bounds hold simultaneously for all \(b=1,\ldots,B\):
\[
\left\|
\frac{\mathbf H_b}{N_b}
\widehat{\boldsymbol\Theta}_b-\boldsymbol I_p
\right\|_{\max}
\leq \zeta_b,
\qquad
\|\widehat{\boldsymbol\Theta}_b\|_{L_1}
\leq M_\Theta,
\]
and
\[
\|\widehat{\boldsymbol\Theta}_b-\boldsymbol\Theta_b\|_{\max}
\leq
2M_\Theta\zeta_b,
\qquad
\|\widehat{\boldsymbol\Theta}_b-\boldsymbol\Theta_b\|_{L_1}
\leq
4s_{\Theta,q}(2M_\Theta\zeta_b)^{1-q}.
\]
\end{lemma}

Therefore, with \(\zeta_b\) as specified in Lemma~\ref{lem:inverse-rate}, the optimization problem \eqref{eq:approx-inverse} is feasible with high probability. The lemma also provides an upper bound on \(\|\widehat{\boldsymbol\Theta}_b-\boldsymbol\Theta_b\|_{L_1}\). When \(q=0\), a sufficient condition for \(\widehat{\boldsymbol\Theta}_b\) to be \(L_1\)-consistent for \(\boldsymbol\Theta_b\) is \(s_{\Theta,0}M_\Theta\zeta_b=o(1)\), that is,
\[
s_{\Theta,0}M_\Theta^2
\Bigg[
\left(\frac{\log p}{N_bh_b}\right)^{1/2}
+\frac{\log p}{N_bh_b}
+s_0\lambda_b
\left\{
\left(\frac{\log p}{n_{\min,b}h_b^3}\right)^{1/2}
+
\frac{\log p\,\{\log(n_{\max,b}\vee p)\}^{1/2}}
{n_{\min,b}h_b^2}
+
\frac{\lambda_b}{h_b^3}
\right\}
\Bigg]
=o(1).
\]
These bounds provide the uniform control of entrywise errors
and columnwise \(\ell_1\) errors required to establish the
asymptotic normality of the debiased estimator and the
consistency of the renewable sandwich variance estimator.

\begin{theorem}
\label{thm:asymptotic-normality}
Suppose the conditions of Theorem~\ref{thm:estimation-error} and
Lemma~\ref{lem:inverse-rate} hold, and
\begin{align}
\max_{1\leq b\leq B}\Bigg[
&s_0^2\sqrt{\log p}\,\zeta_b
+s_{\Theta,q}(2M_\Theta\zeta_b)^{1-q}
\sqrt{s_0\log p}
+M_\Theta
\frac{s_0\log p}{\sqrt{N_b}}
\left[1+\log\left(\frac{N_b}{N_1}\right)\right]\Bigg]=o(1).
\label{eq:inference-scaling}
\end{align} 
Then, for every fixed
\(j\in\{1,\ldots,p\}\),
\begin{align*}
\sqrt{N_b}
(
\check\beta_{b,j}^{\mathrm{de}}-\beta_j^*
)
&=
-\sqrt{N_b}\,
\boldsymbol\Theta_{b,j}^{\T}
\widehat{\mathbb S}_b(\bbeta^*)
+o_{\Pp}(1)
\nonumber\\
&=
-\frac{1}{\sqrt{N_b}}
\sum_{s=1}^b\boldsymbol\Theta_{b,j}^{\T}
n_s
\widehat S_{s,h_s}(\bbeta^*)
+o_{\Pp}(1).
\end{align*} 
\end{theorem}

\begin{corollary}[Asymptotic normality]
\label{cor:unsmoothed-target-normality}
Suppose the conditions of Theorem~\ref{thm:asymptotic-normality} hold. Then
\begin{align*}
\sqrt{N_b}
\left\{
\check\beta_{b,j}^{\mathrm{de}}-\beta_j^*-\mu_{b,j}
\right\}
=
-\sqrt{N_b}\,
\boldsymbol\Theta_{b,j}^{\T}
\left\{
\widehat{\mathbb S}_b(\bbeta^*)
-\mathbb S_b(\bbeta^*)
\right\}
+o_{\Pp}(1),
\end{align*}
where
\(
\mu_{b,j}
=
-\boldsymbol\Theta_{b,j}^{\T}
\mathbb S_b(\bbeta^*).
\)
Define
\(
\mathcal V_{s,h_s}
=
n_s\Var\{\widehat S_{s,h_s}(\bbeta^*)\},
\
\mathcal V_b
=
N_b^{-1}\sum_{s=1}^b n_s\mathcal V_{s,h_s}.
\)
Then
\[
\frac{
\sqrt{N_b}
\{\check\beta_{b,j}^{\mathrm{de}}-\beta_j^*-\mu_{b,j}\}
}{\sigma_{b,j}}
\Longrightarrow N(0,1),
\qquad
\sigma_{b,j}^2
=
\boldsymbol\Theta_{b,j}^{\T}
\mathcal V_b
\boldsymbol\Theta_{b,j}.
\]
If, in addition, \(\gamma\in(3/4,1)\) and
\(
{(s_0\log p)^{4\gamma}}/
{N_b^{4\gamma-3}}
=o(1),
\)
then \(\sqrt{N_b}\mu_{b,j}=o(1)\), and hence
\(
{
\sqrt{N_b}
(\check\beta_{b,j}^{\mathrm{de}}-\beta_j^*)/\sigma_{b,j}
}
\Longrightarrow N(0,1).
\)
\end{corollary}

\begin{remark}
\label{rem:inference-scaling}
The terms in~\eqref{eq:inference-scaling} control the
remainders in the debiased linear representation.
Specifically,
\(s_0^2\sqrt{\log p}\,\zeta_b\)
dominates the approximate-inverse remainder, whereas
\(s_{\Theta,q}(2M_\Theta\zeta_b)^{1-q}\sqrt{s_0\log p}\)
controls the product of the columnwise inverse-Hessian
estimation error and the cumulative smoothed score.
The third term, together with the first, controls the
accumulated Taylor remainder
\(
N_b^{-1}\sum_{s=1}^{b} n_s R_s
\).
\citet{xie2025streamingqr} control the remainder terms
in their debiased linear representation by imposing
the following scaling condition in Theorem~5:
\[
\frac{
M_\Theta s_{\Theta,0} C_{1,B}^3 s_0^3(\log p)^4
\{1+\log(N_B/N_1)\}
}{
N_Bh_B^3
}
=o(1).
\]
By contrast, when \(q=0\), the contribution of
\(s_0\lambda_B^2/h_B^3\) in
\eqref{eq:zeta-rate-factor} to the remainder terms in
\eqref{eq:inference-scaling} is of order
\[
O\left(
\frac{
M_\Theta s_{\Theta,0}s_0^3(\log p)^{3/2}
}{
N_Bh_B^3
}
\right).\]
With the same bandwidth order
\(h_B\asymp(s_0\log p/N_B)^{1/4}\),
this contribution is asymptotically negligible if
\(
(M_\Theta s_{\Theta,0})^4s_0^9(\log p)^3=o(N_B),
\)
whereas \citet{xie2025streamingqr} require
\(
(M_\Theta s_{\Theta,0})^4C_{1,B}^{12}
s_0^9(\log p)^{13}
\{1+\log(N_B/N_1)\}^4=o(N_B).
\)
Thus, controlling this contribution requires a
substantially weaker condition on \(\log p\)
and does not involve the batch-dependent factor \(C_{1,B}\).
Moreover, although we require \(M_\Theta\) to be bounded,
our inference theory accommodates weak sparsity
of the inverse Hessian (\(0<q<1\)), whereas their
Theorem~5 is established under exact sparsity (\(q=0\)).

The approximate-inverse and inverse-Hessian estimation
remainders also arise in offline debiased inference
\citep{yan2023debiasedsqr}.
The accumulation of historical approximation errors is
an additional consideration in online debiasing
\citep{luo2023streamingglm,xie2025streamingqr}.
Under the stated conditions, the stochastic remainder
terms are \(o_p(N_b^{-1/2})\).
For asymptotic normality centered at \(\beta_j^*\),
the smoothing bias \(\mu_{b,j}\) must additionally satisfy
\(\sqrt{N_b}\mu_{b,j}=o(1)\), as specified in
Corollary~\ref{cor:unsmoothed-target-normality}.

To illustrate the bandwidth tradeoff, consider
\(q=0\) with fixed \(s_0\) and \(s_{\Theta,0}\).
Balancing the contribution
\((\log p)^{3/2}/(N_bh_b^3)\)
with the smoothing-bias bound
\(\sqrt{N_b}h_b^2\)
suggests
\(h_b\asymp(\log p/N_b)^{3/10}\),
corresponding to \(\gamma=9/10\).
This motivates the bandwidth order used in
Section~\ref{sec:tuning}.
\end{remark}

\begin{theorem}
\label{thm:variance-consistency}

Suppose the conditions of
Theorem~\ref{thm:asymptotic-normality} hold.
At update \(b\), recall the estimators \(\widehat{\mathcal V}_b\) and
\(\widehat\sigma_{b,j}^2\) defined in
\eqref{eq:renewable-score-variance} and \eqref{var-estimate},
respectively.
Then there exists \(C_\nu>0\) such that, simultaneously for \(b=1,\ldots,B\),
\begin{align*}
\|\widehat{\mathcal V}_b-\mathcal V_b\|_{\max}
\leq C_\nu\Bigg[
&\left(\frac{\log p}{N_b}\right)^{1/2}
+\frac{\log p}{N_b}
+\frac{s_0\lambda_b}{h_b}
+
\overline h_{4,b}
\Bigg],
\end{align*} 
with probability at least \(1-C_\nu Bp^{-\nu}\).
Consequently,
\(
\|\widehat{\mathcal V}_b-\mathcal V_b\|_{\max}
=o_{\Pp}(1)
\)
uniformly over \(b\leq B\). Moreover, for every fixed
\(j\in\{1,\ldots,p\}\),
\begin{equation*}
\widehat\sigma_{b,j}^2-\sigma_{b,j}^2=o_{\Pp}(1).
\end{equation*}

\end{theorem}

\section{Numerical studies}
\label{sec:numer}

This section evaluates the finite-sample estimation and inference
performance of the proposed renewable quantile regression estimator
through Monte Carlo simulations.

\subsection{Monte Carlo design}
\label{sec:simulation-design}

For each quantile level \(\tau\), we generate \(N\)
independent observations and divide them into \(B\)
sequentially arriving batches
\(\mathcal D_1,\ldots,\mathcal D_B\).
The covariates are independently generated as
\(
\boldsymbol X_{bi}\sim N_p(\boldsymbol0,\boldsymbol\Sigma),
\)
where
\(\Sigma_{jk}=0.5^{|j-k|}\), \(1\leq j,k\leq p\).
The true intercept and slope coefficients are
\(
\beta_0^*=1,\) \(
\boldsymbol\beta^*
=
(1,1,1,1,1,0,\ldots,0)^{\top}.
\)
Thus, \(S_0=\{1,\ldots,5\}\) and \(s_0=5\).
The random noise \(e_{bi}\) is generated from two different distributions
(i) Gaussian distribution, \(N(0,3)\);
and (ii) \(t\) distribution with three
degrees of freedom, \(t_3\).
Let \(F_e\) denote the distribution function of \(e_{bi}\).
We consider the following two models:

\paragraph{Model 1 (Homoscedastic).}
\[
Y_{bi}
=
\beta_0^*
+\boldsymbol X_{bi}^{\T}\boldsymbol\beta^*
+\{e_{bi}-F_e^{-1}(\tau)\}.
\]

\paragraph{Model 2 (Heteroscedastic).}
\[
Y_{bi}
=
\beta_0^*
+\boldsymbol X_{bi}^{\T}\boldsymbol\beta^*
+\frac12\{1+(0.25X_{bi,p}-1)^2\}
\{e_{bi}-F_e^{-1}(\tau)\}.
\]

We set \(N=1200\) and \(p=200\), with
\(B=6\) equal-sized batches of \(n_b=200\)
observations each. The quantile levels are
\(\tau\in\{0.2,0.5,0.8\}\).

We compare the proposed \textbf{GE-SQR} with
offline smoothed quantile regression
(\textbf{OFF-SQR}; \citealp{fernandes2021smoothing})
and the online smoothed quantile regression estimator
of \citet{xie2025streamingqr} (\textbf{QC-SQR}).
A Gaussian kernel is used for smoothing.
For GE-SQR, tuning parameters are selected according
to Section~\ref{sec:tuning}, with subsequent updates
given by \eqref{eq:tuning-update}.
For QC-SQR, we use the ROR procedure of
\citet{xie2025streamingqr}.
The candidate multiplier grids are
\begin{align*}
\mathcal C_h
&=\{0.5,1,2,4,12,24\},\\
\mathcal C_\lambda
&=\{0.0625,0.125,0.25,0.5\},\\
\mathcal C_\zeta
&=\{0.025,0.05,0.0625,0.1,0.125,0.2,0.4\}.
\end{align*}

All experiments are implemented in Python 3.12
on a cloud server running Ubuntu 22.04.

Estimation performance is evaluated using mean squared
error (MSE), test error (TE), \(\ell_2\)-error,
and the average numbers of selected active and inactive
variables (Signal and Noise, respectively).
For inference, we report average absolute bias (Abias),
average estimated standard error (ASE),
empirical standard error (ESE), the ratio ASE/ESE,
and the empirical coverage probability (CP)
and average length (AL) of the 95\% confidence intervals.
Coverage and interval length are also reported separately
for active coordinates
(\(\mathrm{CP}_{S_0}\), \(\mathrm{AL}_{S_0}\))
and inactive coordinates
(\(\mathrm{CP}_{S_0^c}\), \(\mathrm{AL}_{S_0^c}\)).

\subsection{Main simulation results}
\label{sec:simulation-main-results}

\begin{figure}
    \centering
    \includegraphics[width=0.95\linewidth]{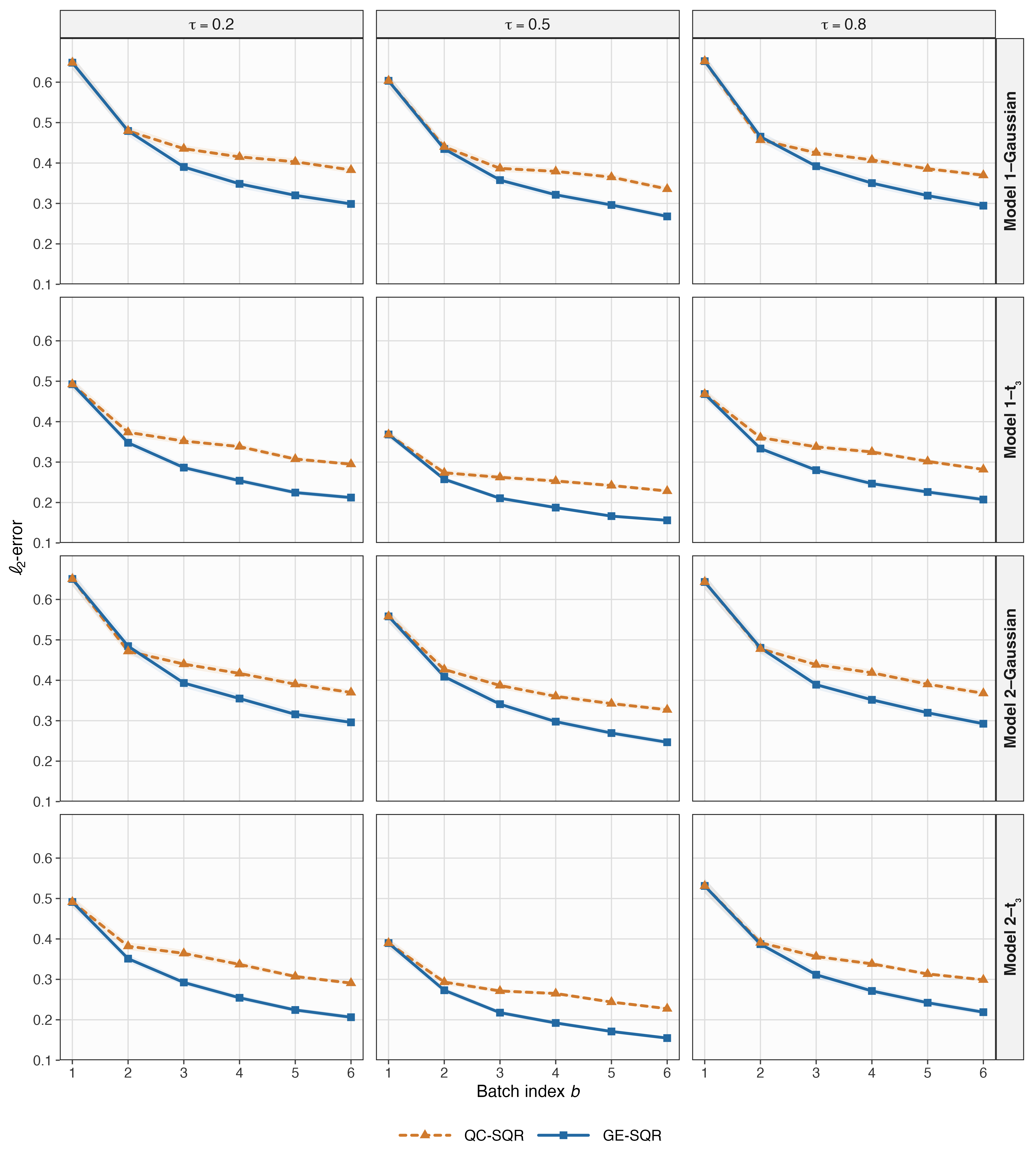}
    \caption{Batchwise mean \(\ell_2\)-error trajectories of GE-SQR and
    QC-SQR under the four model error designs at \(\tau=0.2,0.5,\) and \(0.8\).
    Rows correspond to Model~1--Gaussian, Model~1--\(t_3\),
    Model~2--Gaussian, and Model~2--\(t_3\); columns correspond to the
    three quantile levels.}
    \label{fig:batchwise-l2-path}
\end{figure}

Table~\ref{tab:main-simulation-estimation} shows that GE-SQR
consistently achieves lower MSE, TE, and \(\ell_2\)-error than
QC-SQR across all model error designs and quantile levels,
with reductions in \(\ell_2\)-error of approximately
\(20\%\)--\(32\%\).
Its estimation accuracy is closer to that of OFF-SQR,
particularly under \(t_3\) errors.
Both renewable methods retain all five active variables,
while GE-SQR consistently selects fewer inactive variables
than QC-SQR.
Figure~\ref{fig:batchwise-l2-path} further shows that, starting
from comparable initial errors, GE-SQR improves more rapidly
and maintains lower errors in later batches.

Table~\ref{tab:main-simulation-inference} shows that the
debiased estimators have small absolute biases, with GE-SQR
consistently exhibiting smaller biases than QC-SQR.
The ASE/ESE ratios of GE-SQR range from \(0.916\) to \(0.946\),
compared with \(0.844\) to \(0.925\) for QC-SQR, indicating
more accurate standard error estimation.
GE-SQR achieves overall coverage probabilities ranging from
\(0.925\) to \(0.937\), with improvements over QC-SQR in most
configurations and consistently shorter confidence intervals.

Table~\ref{tab:main-simulation-time} compares the computational
efficiency of the two renewable methods.
GE-SQR requires less computation time for both initialization
and subsequent updates across all configurations.
In particular, its mean update time ranges from \(11.6\)
to \(40.5\) seconds, compared with \(91.4\) to \(159.0\)
seconds for QC-SQR, corresponding to a speedup of
approximately \(3.4\)--\(9.5\) times.

\begin{figure}
    \centering
    \includegraphics[width=0.99\linewidth]{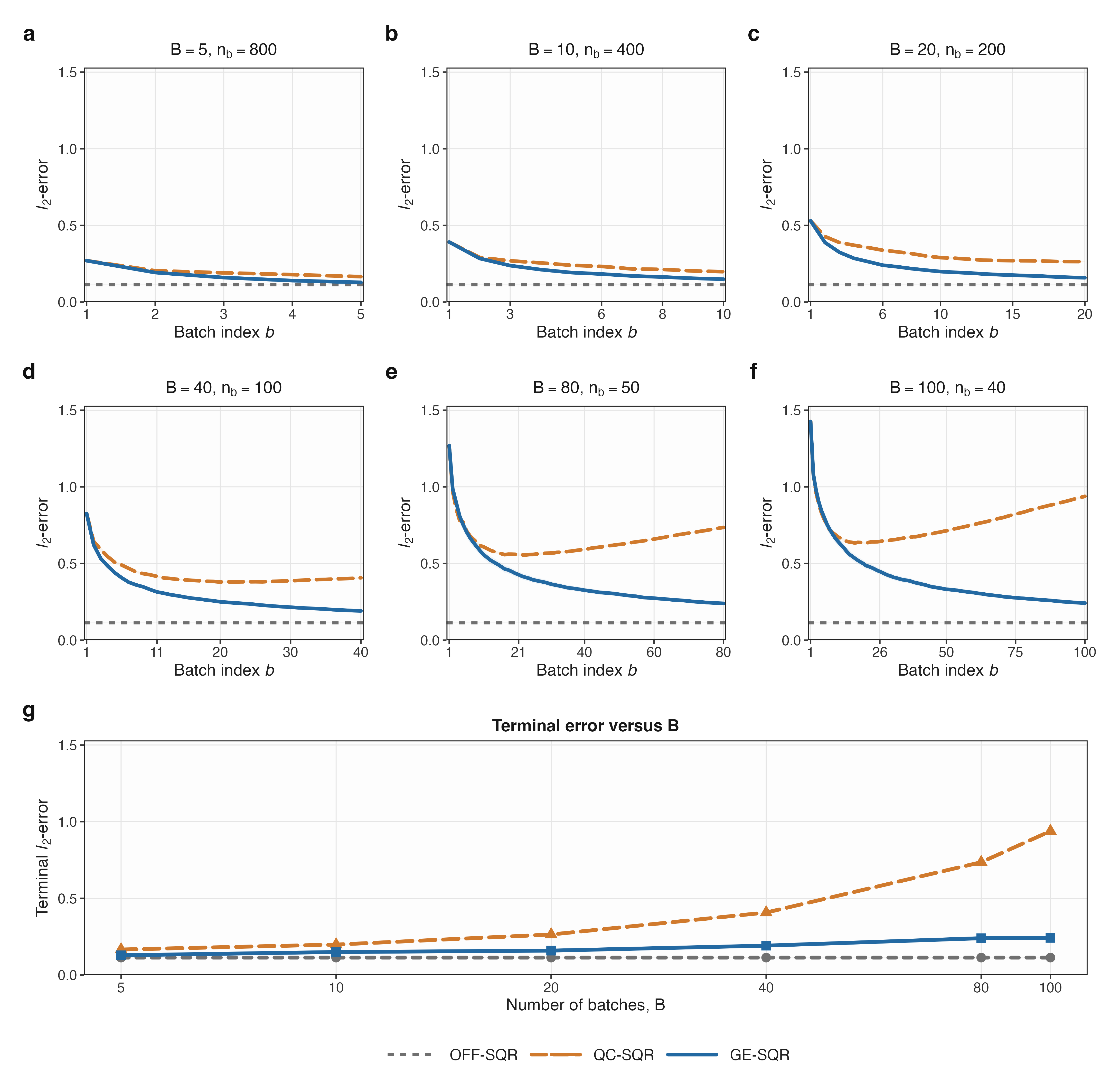}
    \caption{Batch-size sensitivity under Model~1 with Gaussian errors at
    \(\tau=0.5\), fixed total sample size \(N=4000\), and dimension \(p=200\).
    Panels~(a)--(f) show the batchwise mean \(\ell_2\)-error trajectories
    of QC-SQR and GE-SQR, with OFF-SQR as the full-data benchmark, for
    \(B=5,10,20,40,80,100\). Panel~(g) compares terminal
    mean \(\ell_2\)-errors across \(B\).}
    \label{fig:batch-stress-model-1}
\end{figure}

To examine the effect of the number of batches on estimation
performance, we vary \(B\) from \(5\) to \(100\) while
keeping the total sample size fixed at \(N=4000\).
Figure~\ref{fig:batch-stress-model-1} shows that, for larger
values of \(B\), the estimation error of QC-SQR levels off
and eventually increases after an initial decline, whereas
that of GE-SQR continues to decrease with successive updates.
As reported in Table~\ref{tab:batch-stress-n4000-estimation},
the terminal \(\ell_2\)-error of GE-SQR increases from
\(0.128\) to \(0.242\) as \(B\) increases from \(5\) to \(100\),
compared with an increase from \(0.166\) to \(0.938\) for
QC-SQR. Similar patterns are observed for MSE and TE.
Together with the additional simulation results in
Section~\ref{app:minimum-batch-sensitivity} of the
Supplementary Material, these findings indicate that
the estimation accuracy of GE-SQR is substantially less
sensitive to the partitioning of data into batches than
that of QC-SQR.

Table~\ref{tab:batch-stress-n4000-inference} further examines
the inference performance of GE-SQR under homoscedastic
and heteroscedastic Gaussian designs.
For \(B=5,10,20\), the ASE/ESE ratios range from \(0.945\)
to \(0.983\), and the overall coverage probabilities range
from \(0.934\) to \(0.945\), approaching those of OFF-SQR.
GE-SQR also produces shorter confidence intervals than
OFF-SQR across all configurations.
Overall, GE-SQR maintains satisfactory inference performance
under the batch configurations considered, although
inference for active coordinates remains more sensitive
to batch fragmentation.

\begin{table}[!htbp]
\centering
\caption{Estimation performance of QC-SQR, GE-SQR, and OFF-SQR
across the four model error designs at three quantile levels, based on 100 replications. Signal and Noise are the average numbers of selected
active and inactive variables, respectively.}
\label{tab:main-simulation-estimation}

\small
\setlength{\tabcolsep}{1.8pt}
\renewcommand{\arraystretch}{1.84}

\begin{tabular}{
  ll
  ccc
  @{\hspace{7pt}}ccc
  @{\hspace{7pt}}ccc
}
\toprule
& &
\multicolumn{3}{c}{$\tau=0.2$} &
\multicolumn{3}{c}{$\tau=0.5$} &
\multicolumn{3}{c}{$\tau=0.8$} \\
\cmidrule(lr){3-5}
\cmidrule(lr){6-8}
\cmidrule(lr){9-11}
Model & Criterion
& QC-SQR & GE-SQR & OFF-SQR
& QC-SQR & GE-SQR & OFF-SQR
& QC-SQR & GE-SQR & OFF-SQR \\
\midrule

\multirow{5}{*}{\shortstack{Model 1\\Gaussian}}
& MSE
& 0.212 & 0.093 & 0.069 & 0.162 & 0.076 & 0.054 & 0.208 & 0.091 & 0.068 \\

& TE
& 0.0182 & 0.0088 & 0.0065 & 0.0185 & 0.0089 & 0.0062 & 0.0184 & 0.0088 & 0.0064 \\

& $\ell_2$-error
& 0.383 & 0.299 & 0.254 & 0.336 & 0.268 & 0.218 & 0.370 & 0.294 & 0.248 \\

& Signal
& 5.00 & 5.00 & 5.00 & 5.00 & 5.00 & 5.00 & 5.00 & 5.00 & 5.00 \\

& Noise
& 38.78 & 30.87 & 14.15 & 35.68 & 31.65 & 15.38 & 36.10 & 33.56 & 14.60 \\

\midrule

\multirow{5}{*}{\shortstack{Model 1\\$t_3$}}
& MSE
& 0.133 & 0.049 & 0.043 & 0.078 & 0.026 & 0.024 & 0.122 & 0.047 & 0.039 \\

& TE
& 0.0148 & 0.0061 & 0.0049 & 0.0142 & 0.0048 & 0.0045 & 0.0134 & 0.0058 & 0.0047 \\

& $\ell_2$-error
& 0.295 & 0.212 & 0.199 & 0.228 & 0.156 & 0.151 & 0.282 & 0.207 & 0.189 \\

& Signal
& 5.00 & 5.00 & 5.00 & 5.00 & 5.00 & 5.00 & 5.00 & 5.00 & 5.00 \\

& Noise
& 37.96 & 23.67 & 17.55 & 37.44 & 23.57 & 18.21 & 38.05 & 23.79 & 16.28 \\

\midrule

\multirow{5}{*}{\shortstack{Model 2\\Gaussian}}
& MSE
& 0.208 & 0.097 & 0.073 & 0.157 & 0.065 & 0.055 & 0.209 & 0.093 & 0.073 \\

& TE
& 0.0186 & 0.0093 & 0.0071 & 0.0189 & 0.0081 & 0.0069 & 0.0185 & 0.0087 & 0.0068 \\

& $\ell_2$-error
& 0.370 & 0.296 & 0.251 & 0.327 & 0.247 & 0.220 & 0.368 & 0.293 & 0.256 \\

& Signal
& 5.00 & 5.00 & 5.00 & 5.00 & 5.00 & 5.00 & 5.00 & 5.00 & 5.00 \\

& Noise
& 41.06 & 32.28 & 17.66 & 36.34 & 27.84 & 15.56 & 36.73 & 31.61 & 17.72 \\

\midrule

\multirow{5}{*}{\shortstack{Model 2\\$t_3$}}
& MSE
& 0.125 & 0.046 & 0.037 & 0.077 & 0.025 & 0.024 & 0.134 & 0.050 & 0.038 \\

& TE
& 0.0143 & 0.0057 & 0.0047 & 0.0145 & 0.0049 & 0.0047 & 0.0152 & 0.0065 & 0.0045 \\

& $\ell_2$-error
& 0.291 & 0.206 & 0.186 & 0.228 & 0.155 & 0.147 & 0.299 & 0.219 & 0.191 \\

& Signal
& 5.00 & 5.00 & 5.00 & 5.00 & 5.00 & 5.00 & 5.00 & 5.00 & 5.00 \\

& Noise
& 37.11 & 23.38 & 15.21 & 34.87 & 22.51 & 15.44 & 37.60 & 27.07 & 15.86 \\
\bottomrule
\end{tabular}
\end{table}

\begin{table}[!htbp]
\centering
\caption{Finite-sample performance of the debiased estimators and associated
\(95\%\) confidence intervals across the four model error designs based on 100 replications.}
\label{tab:main-simulation-inference}

\small
\setlength{\tabcolsep}{1.8pt}
\renewcommand{\arraystretch}{1.82}

\begin{tabular}{
  ll
  ccc
  @{\hspace{7pt}}ccc
  @{\hspace{7pt}}ccc
}
\toprule
& &
\multicolumn{3}{c}{$\tau=0.2$} &
\multicolumn{3}{c}{$\tau=0.5$} &
\multicolumn{3}{c}{$\tau=0.8$} \\
\cmidrule(lr){3-5}
\cmidrule(lr){6-8}
\cmidrule(lr){9-11}
Model & Criterion
& QC-SQR & GE-SQR & OFF-SQR
& QC-SQR & GE-SQR & OFF-SQR
& QC-SQR & GE-SQR & OFF-SQR \\
\midrule

\multirow{6}{*}{\shortstack{Model 1\\Gaussian}}
& Abias
& 0.0078 & 0.0060 & 0.0069 & 0.0080 & 0.0054 & 0.0053 & 0.0077 & 0.0061 & 0.0073 \\

& ASE
& 0.0837 & 0.0733 & 0.0886 & 0.0818 & 0.0581 & 0.0662 & 0.0869 & 0.0713 & 0.0851 \\

& ESE
& 0.0992 & 0.0790 & 0.0899 & 0.0892 & 0.0634 & 0.0669 & 0.0988 & 0.0763 & 0.0871 \\

& ASE/ESE
& 0.844 & 0.928 & 0.985 & 0.916 & 0.917 & 0.989 & 0.880 & 0.935 & 0.978 \\

& CP
& 0.926 & 0.931 & 0.948 & 0.936 & 0.925 & 0.946 & 0.928 & 0.931 & 0.947 \\

& AL
& 0.328 & 0.287 & 0.347 & 0.321 & 0.228 & 0.259 & 0.341 & 0.280 & 0.334 \\

\midrule

\multirow{6}{*}{\shortstack{Model 1\\$t_3$}}
& Abias
& 0.0056 & 0.0043 & 0.0048 & 0.0046 & 0.0031 & 0.0034 & 0.0059 & 0.0044 & 0.0052 \\

& ASE
& 0.0619 & 0.0528 & 0.0634 & 0.0526 & 0.0386 & 0.0432 & 0.0600 & 0.0516 & 0.0619 \\

& ESE
& 0.0696 & 0.0569 & 0.0642 & 0.0577 & 0.0408 & 0.0442 & 0.0668 & 0.0553 & 0.0631 \\

& ASE/ESE
& 0.890 & 0.928 & 0.987 & 0.911 & 0.946 & 0.978 & 0.898 & 0.933 & 0.981 \\

& CP
& 0.928 & 0.931 & 0.948 & 0.935 & 0.937 & 0.945 & 0.931 & 0.932 & 0.948 \\

& AL
& 0.243 & 0.207 & 0.249 & 0.206 & 0.151 & 0.169 & 0.235 & 0.202 & 0.243 \\

\midrule

\multirow{6}{*}{\shortstack{Model 2\\Gaussian}}
& Abias
& 0.0074 & 0.0060 & 0.0064 & 0.0073 & 0.0054 & 0.0057 & 0.0089 & 0.0071 & 0.0081 \\

& ASE
& 0.0798 & 0.0702 & 0.0850 & 0.0813 & 0.0613 & 0.0687 & 0.0870 & 0.0717 & 0.0866 \\

& ESE
& 0.0932 & 0.0759 & 0.0861 & 0.0879 & 0.0655 & 0.0700 & 0.1005 & 0.0767 & 0.0877 \\

& ASE/ESE
& 0.856 & 0.925 & 0.987 & 0.925 & 0.936 & 0.982 & 0.865 & 0.935 & 0.988 \\

& CP
& 0.922 & 0.930 & 0.948 & 0.937 & 0.931 & 0.946 & 0.928 & 0.930 & 0.947 \\

& AL
& 0.313 & 0.275 & 0.333 & 0.319 & 0.240 & 0.269 & 0.341 & 0.281 & 0.340 \\

\midrule

\multirow{6}{*}{\shortstack{Model 2\\$t_3$}}
& Abias
& 0.0052 & 0.0043 & 0.0048 & 0.0049 & 0.0031 & 0.0032 & 0.0059 & 0.0044 & 0.0051 \\

& ASE
& 0.0572 & 0.0508 & 0.0615 & 0.0532 & 0.0373 & 0.0398 & 0.0600 & 0.0516 & 0.0625 \\

& ESE
& 0.0643 & 0.0547 & 0.0622 & 0.0591 & 0.0405 & 0.0420 & 0.0687 & 0.0563 & 0.0637 \\

& ASE/ESE
& 0.890 & 0.930 & 0.989 & 0.901 & 0.921 & 0.948 & 0.873 & 0.916 & 0.982 \\

& CP
& 0.927 & 0.932 & 0.948 & 0.934 & 0.932 & 0.945 & 0.925 & 0.928 & 0.947 \\

& AL
& 0.224 & 0.199 & 0.241 & 0.209 & 0.146 & 0.156 & 0.235 & 0.202 & 0.245 \\

\bottomrule
\end{tabular}
\end{table}

\begin{table}[!htbp]
\centering
\caption{Computation times (in seconds) of QC-SQR and GE-SQR
across the four model error designs at three quantile levels,
based on 100 replications per configuration. Init.time denotes the first-batch
computation time, and Update.time denotes the average computation
time per subsequent update over batches $b=2,\ldots,6$.}
\label{tab:main-simulation-time}

\setlength{\tabcolsep}{8pt}
\renewcommand{\arraystretch}{1.24}

\begin{tabular}{
  ll
  cc
  @{\hspace{7pt}}cc
  @{\hspace{7pt}}cc
}
\toprule
& &
\multicolumn{2}{c}{$\tau=0.2$} &
\multicolumn{2}{c}{$\tau=0.5$} &
\multicolumn{2}{c}{$\tau=0.8$} \\
\cmidrule(lr){3-4}
\cmidrule(lr){5-6}
\cmidrule(lr){7-8}
Model & Criterion
& QC-SQR & GE-SQR
& QC-SQR & GE-SQR
& QC-SQR & GE-SQR \\
\midrule

\multirow{2}{*}{\shortstack{Model 1\\Gaussian}}
& Init.time
& 1178.2 & 998.8
& 1292.6 & 970.0
& 1205.3 & 1025.7 \\

& Update.time
& 142.1 & 40.1
& 91.4 & 18.7
& 138.0 & 40.5 \\

\midrule

\multirow{2}{*}{\shortstack{Model 1\\$t_3$}}
& Init.time
& 1092.6 & 852.2
& 1158.3 & 948.5
& 1129.5 & 862.7 \\

& Update.time
& 158.7 & 21.0
& 108.2 & 13.0
& 158.0 & 19.4 \\

\midrule

\multirow{2}{*}{\shortstack{Model 2\\Gaussian}}
& Init.time
& 1083.3 & 882.8
& 1256.7 & 973.8
& 1136.1 & 953.8 \\

& Update.time
& 147.6 & 36.3
& 98.3 & 22.4
& 139.3 & 39.7 \\

\midrule

\multirow{2}{*}{\shortstack{Model 2\\$t_3$}}
& Init.time
& 1096.6 & 872.7
& 1107.6 & 891.9
& 1098.7 & 840.1 \\

& Update.time
& 159.0 & 19.4
& 110.4 & 11.6
& 158.3 & 21.6 \\

\bottomrule
\end{tabular}
\end{table}

\begin{table}[!htbp]
\centering
\caption{Finite-sample estimation performance under Model~1 with Gaussian errors at $\tau=0.5$, fixed total sample size $N=4000$, and dimension $p=200$. Each batch configuration is based on 100 replications. Time denotes the average computation time (in seconds) for estimation only.}
\label{tab:batch-stress-n4000-estimation}

\setlength{\tabcolsep}{6pt}
\renewcommand{\arraystretch}{1.46}
\begin{tabular}{rrlccccccc}
\toprule
$B$ & $n_b$ & Method & MSE & TE & $\ell_2$-error & Signal & Noise & Init.time (s) & Update.time (s) \\
\midrule
\multirow{2}{*}{5} & \multirow{2}{*}{800} & QC-SQR & 0.041 & 0.0050 & 0.166 & 5.00 & 28.11 & 18.35 & 1.108 \\
 &  & GE-SQR & 0.017 & 0.0022 & 0.128 & 5.00 & 25.90 & 15.06 & 0.032 \\
\midrule
\multirow{2}{*}{10} & \multirow{2}{*}{400} & QC-SQR & 0.063 & 0.0074 & 0.198 & 5.00 & 35.57 & 23.55 & 0.699 \\
 &  & GE-SQR & 0.022 & 0.0029 & 0.150 & 5.00 & 40.72 & 20.05 & 0.022 \\
\midrule
\multirow{2}{*}{20} & \multirow{2}{*}{200} & QC-SQR & 0.122 & 0.0143 & 0.264 & 5.00 & 22.15 & 44.45 & 0.569 \\
 &  & GE-SQR & 0.025 & 0.0031 & 0.159 & 5.00 & 45.43 & 38.37 & 0.016 \\
\midrule
\multirow{2}{*}{40} & \multirow{2}{*}{100} & QC-SQR & 0.305 & 0.0348 & 0.407 & 5.00 & 8.33 & 68.50 & 0.476 \\
 &  & GE-SQR & 0.037 & 0.0044 & 0.191 & 5.00 & 60.51 & 57.10 & 0.019 \\
\midrule
\multirow{2}{*}{80} & \multirow{2}{*}{50} & QC-SQR & 1.022 & 0.1093 & 0.735 & 5.00 & 1.40 & 66.86 & 0.464 \\
 &  & GE-SQR & 0.057 & 0.0066 & 0.240 & 5.00 & 75.00 & 55.32 & 0.035 \\
\midrule
\multirow{2}{*}{100} & \multirow{2}{*}{40} & QC-SQR & 1.657 & 0.1702 & 0.938 & 5.00 & 0.45 & 61.18 & 0.435 \\
 &  & GE-SQR & 0.059 & 0.0071 & 0.242 & 5.00 & 75.76 & 50.29 & 0.036 \\
\bottomrule
\end{tabular}
\end{table}

\begin{table}[!htbp]
\centering
\caption{Finite-sample inference performance of GE-SQR under homoscedastic and heteroscedastic Gaussian designs with $N=4000$ and $p=200$, alongside the full-data OFF-SQR reference. Each setting is based on 100 replications.}
\label{tab:batch-stress-n4000-inference}

\setlength{\tabcolsep}{7pt}
\renewcommand{\arraystretch}{1.44}
\begin{tabular}{lcccc@{\hspace{12pt}}cccc}
\toprule
& \multicolumn{4}{c}{$\tau=0.2$} & \multicolumn{4}{c}{$\tau=0.8$} \\
\cmidrule(lr){2-5}\cmidrule(lr){6-9}
& \multicolumn{3}{c}{GE-SQR} & OFF-SQR & \multicolumn{3}{c}{GE-SQR} & OFF-SQR \\
\cmidrule(lr){2-4}\cmidrule(lr){5-5}\cmidrule(lr){6-8}\cmidrule(lr){9-9}
Criterion & $B=5$ & $B=10$ & $B=20$ & Full data & $B=5$ & $B=10$ & $B=20$ & Full data \\
Sample size & 800 & 400 & 200 & 4000 & 800 & 400 & 200 & 4000 \\
\midrule
\multicolumn{9}{c}{\textbf{Heteroscedastic Gaussian}} \\
Abias & 0.0036 & 0.0035 & 0.0034 & 0.0038 & 0.0035 & 0.0036 & 0.0034 & 0.0038 \\
ASE & 0.0431 & 0.0409 & 0.0403 & 0.0454 & 0.0420 & 0.0411 & 0.0394 & 0.0459 \\
ESE & 0.0439 & 0.0424 & 0.0418 & 0.0454 & 0.0431 & 0.0425 & 0.0415 & 0.0458 \\
ASE/ESE & 0.983 & 0.965 & 0.963 & 0.999 & 0.975 & 0.965 & 0.950 & 1.001 \\
CP & 0.944 & 0.941 & 0.938 & 0.949 & 0.942 & 0.940 & 0.935 & 0.950 \\
$\mathrm{CP}_{S_0}$ & 0.934 & 0.908 & 0.922 & 0.936 & 0.902 & 0.904 & 0.878 & 0.930 \\
$\mathrm{CP}_{S_0^c}$ & 0.945 & 0.942 & 0.939 & 0.950 & 0.943 & 0.941 & 0.936 & 0.951 \\
AL & 0.169 & 0.160 & 0.158 & 0.178 & 0.165 & 0.161 & 0.154 & 0.180 \\
$\mathrm{AL}_{S_0}$ & 0.165 & 0.156 & 0.154 & 0.174 & 0.161 & 0.158 & 0.151 & 0.176 \\
$\mathrm{AL}_{S_0^c}$ & 0.169 & 0.160 & 0.158 & 0.178 & 0.165 & 0.161 & 0.155 & 0.180 \\
\midrule
\multicolumn{9}{c}{\textbf{Homoscedastic Gaussian}} \\
Abias & 0.0035 & 0.0035 & 0.0032 & 0.0037 & 0.0036 & 0.0035 & 0.0035 & 0.0039 \\
ASE & 0.0433 & 0.0422 & 0.0399 & 0.0459 & 0.0421 & 0.0423 & 0.0406 & 0.0458 \\
ESE & 0.0446 & 0.0437 & 0.0423 & 0.0465 & 0.0437 & 0.0440 & 0.0429 & 0.0463 \\
ASE/ESE & 0.973 & 0.964 & 0.945 & 0.988 & 0.964 & 0.961 & 0.948 & 0.989 \\
CP & 0.945 & 0.941 & 0.934 & 0.948 & 0.941 & 0.940 & 0.936 & 0.947 \\
$\mathrm{CP}_{S_0}$ & 0.918 & 0.908 & 0.884 & 0.926 & 0.926 & 0.932 & 0.918 & 0.946 \\
$\mathrm{CP}_{S_0^c}$ & 0.945 & 0.942 & 0.936 & 0.949 & 0.941 & 0.940 & 0.937 & 0.947 \\
AL & 0.170 & 0.165 & 0.157 & 0.180 & 0.165 & 0.166 & 0.159 & 0.180 \\
$\mathrm{AL}_{S_0}$ & 0.165 & 0.161 & 0.153 & 0.175 & 0.161 & 0.161 & 0.155 & 0.175 \\
$\mathrm{AL}_{S_0^c}$ & 0.170 & 0.165 & 0.157 & 0.180 & 0.165 & 0.166 & 0.159 & 0.180 \\
\bottomrule
\end{tabular}
\end{table}

\section{Application}
\label{sec:application}

We apply the proposed renewable method to study the conditional
quantiles of CSI~300 index returns given constituent stock returns,
using the Qlib China daily data. The sample spans 1,956 trading days from
28 May 2012 to 29 July 2020 and includes the adjusted closing prices of
the CSI~300 index (\texttt{SH000300}), used to construct the response,
and those of its 300 constituent stocks, used to construct the covariates.
Stocks are retained if prices are available at both sample endpoints and
for at least 95\% of the trading days. Internal missing prices are
forward-filled, with no backward filling. After screening, 219 stocks
remain.

We convert both the index and stock price series into non-overlapping
three-day log returns. Specifically, for series \(j\), we define
\[
r_{j,k}
=
100\log\{P_{j,t_k}/P_{j,t_{k-1}}\},
\]
where successive endpoints are three trading days apart.
For each three-day interval \(k\), the response \(Y_k\) is the
CSI~300 index return, and the covariate vector \(\bX_k\) contains
a constant and the returns of the 219 retained stocks over the
same interval. This yields \(N=651\) observations with \(p=220\).
The return observations are partitioned by calendar year. The eight
annual batches from 2012 to 2019, with sizes
\((49,79,82,76,76,81,81,81)\), are used sequentially for estimation
and updating. The remaining 46 observations from January to July 2020
are reserved as the prediction batch.

We compare GE-SQR
with QC-SQR at \(\tau\in\{0.2,0.5,0.8\}\). The tuning grids are
\(c_h\in\{2,4,6,8,10\}\),
\(c_\lambda\in\{0.0625,0.125,0.25,0.5,1\}\), and
\(c_\zeta\in\{0.025,0.05,0.1,0.2,0.5,1\}\).
For GE-SQR, the tuning parameters are selected by five-fold
cross-validation on the first batch and updated at subsequent
batches according to \eqref{eq:tuning-update}, whereas the ROR
procedure is used to tune QC-SQR \citep{xie2025streamingqr}.
For the 2020 prediction batch, prediction performance is evaluated using
the quantile loss
\[
\operatorname{QL}_{\tau}
=
\frac{1}{n_{\rm pred}}
\sum_{i\in\mathcal D_{\rm pred}}
\rho_{\tau}
\left(
Y_i-\widehat Q_i(\tau)
\right),
\]
where \(n_{\rm pred}=46\) and \(\widehat Q_i(\tau)\) denotes the
estimated conditional \(\tau\)-quantile. We additionally report the
empirical quantile calibration
\[
\operatorname{CAL}_{\tau}
=
\frac{1}{n_{\rm pred}}
\sum_{i\in\mathcal D_{\rm pred}}
I\left\{
Y_i\leq \widehat Q_i(\tau)
\right\},
\]
which is expected to be close to the target quantile level \(\tau\).
Time includes estimation and batchwise debiased inference. 
A stock is considered significant if its terminal 95\% confidence interval excludes zero.

\begin{table}
\centering
\caption{{Prediction performance, quantile calibration,
and selection results for GE-SQR and the QC-SQR benchmark of
\citet{xie2025streamingqr} at three quantile levels.}}
\label{tab:application-ge-summary}
\begin{tabular*}{\textwidth}{l@{\extracolsep{\fill}}cccc}
\toprule
Method & Quantile loss & Calibration & Time (s) & Significant variables \\
\midrule
GE-SQR ($\tau=0.2$) & {0.4080} & {0.217} & {159.8} & {101} \\
GE-SQR ($\tau=0.5$) & {0.3250} & {0.348} & {183.6} & {115} \\
GE-SQR ($\tau=0.8$) & {0.3264} & {0.848} & {177.0} & {99} \\
QC-SQR ($\tau=0.2$) & {1.9449} & {0.413} & {2222.4} & {158} \\
QC-SQR ($\tau=0.5$) & {1.3861} & {0.478} & {2398.7} & {159} \\
QC-SQR ($\tau=0.8$) & {1.9922} & {0.609} & {2060.1} & {155} \\
\bottomrule
\end{tabular*}
\end{table}

\begin{figure}
  \centering
  \includegraphics[width=0.99\linewidth]{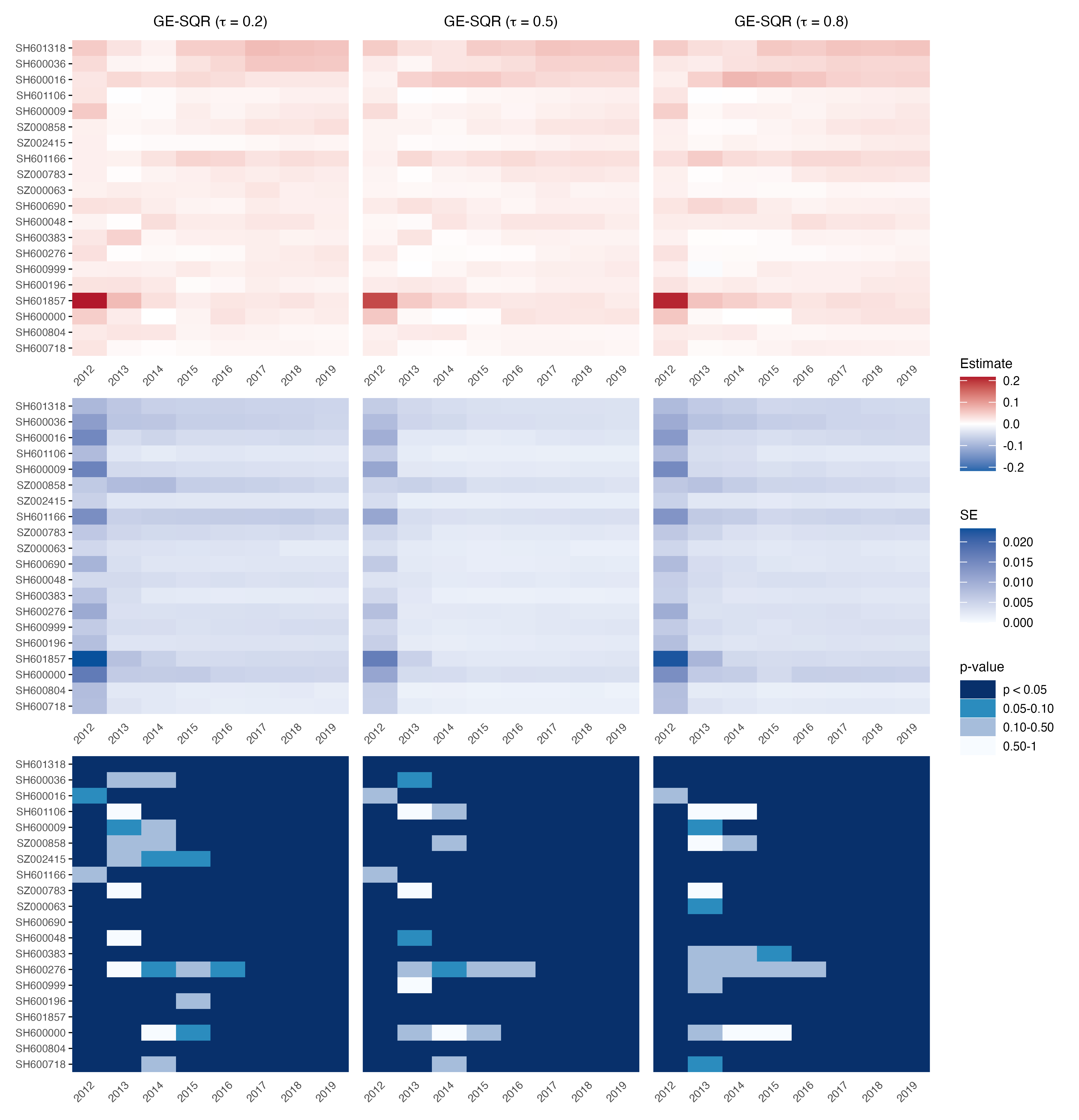}
  \caption{{Batchwise debiased inference for GE-SQR at
  \(\tau=0.2,0.5,\) and \(0.8\). Rows report the debiased estimates,
  estimated standard errors, and two-sided raw \(p\)-values over the
  eight annual updates from 2012 to 2019.}}
  \label{fig:application-ge-heatmaps}
\end{figure}

Table~\ref{tab:application-ge-summary} shows that GE-SQR achieves
substantially lower quantile loss than QC-SQR at all three quantile
levels. GE-SQR also exhibits good quantile calibration at the two tail
quantiles and requires substantially less computation time.
Figure~\ref{fig:application-ge-heatmaps} reports the batchwise
debiased estimates, standard errors, and \(p\)-values for 20 variables
that are significant at the terminal update under all three GE-SQR
fits. As additional batches are incorporated, the estimated standard
errors generally decrease, while the coefficient estimates and
\(p\)-values become more stable after the early updates.

\begin{figure}
  \centering
  \includegraphics[width=0.95\linewidth]{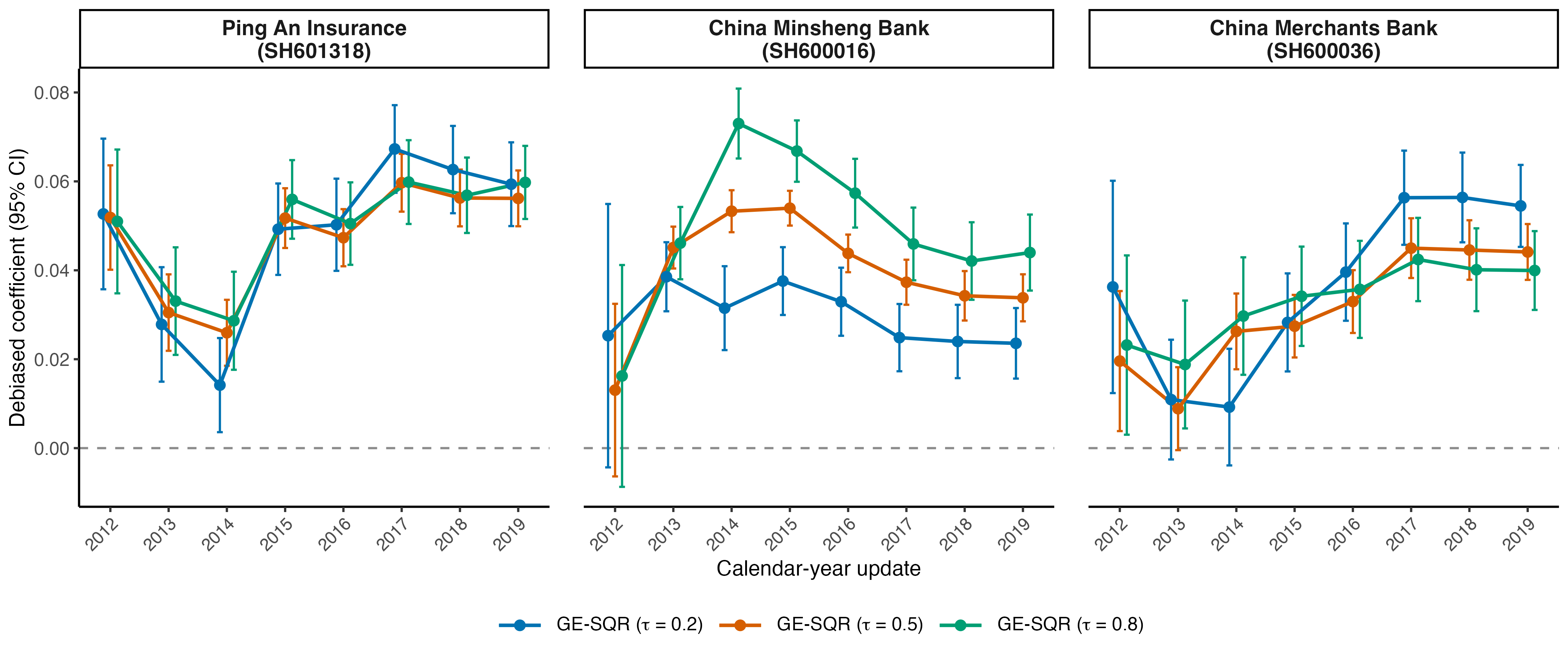}
  \caption{Annual trajectories of the debiased estimates and pointwise
  95\% confidence intervals for three representative stocks: Ping An
  Insurance (SH601318), China Minsheng Bank (SH600016), and China
  Merchants Bank (SH600036).}
  \label{fig:application-ge-trajectories}
\end{figure}

Figure~\ref{fig:application-ge-trajectories} shows the coefficient
trajectories for three representative financial-sector stocks.
The estimates for Ping An Insurance decline through 2014 and remain
positive after rebounding in 2015. China Minsheng Bank shows a stronger
increase in the early updates, particularly at \(\tau=0.8\), followed
by a gradual moderation. China Merchants Bank increases after 2014,
with its 95\% confidence intervals excluding zero at all three quantile
levels from 2015 onward. Overall, the trajectories become more stable
as additional batches are incorporated, illustrating the use of
GE-SQR for renewable quantile estimation and inference.

\section{Discussion}
\label{dis}

In this paper, we develop renewable estimation and inference
for high-dimensional quantile regression with streaming data.
The proposed method requires only the current data batch and
summary statistics from historical data, avoiding repeated
access to the entire data history.
By retaining both historical score and curvature information,
the proposed estimator achieves convergence rates matching
those of offline estimators and enables valid coordinatewise
inference with consistent variance estimation.
The estimation error bounds have constants independent of
the update index and do not require the restriction
\(B=o\{\log(N_B)\}\) used in \citet{xie2025streamingqr}.
Simulation studies demonstrate improved stability as the
number of batches increases, and an application to CSI 300
index returns illustrates the practical performance of
the proposed method.

There are several directions for future work.
The present analysis assumes independence within and across
batches. One interesting extension is to longitudinal data,
where repeated measurements on the same subjects are correlated.
Weighted smoothed quantile regression methods
\citep{song2024weightedqr} provide a possible starting point.
A key question is how to incorporate within-subject dependence
into renewable updates and variance estimation when measurements
from the same subject arrive in different batches.

Another direction is to consider data streams arriving at
multiple sites. Existing distributed quantile regression methods
\citep{wang2024distributedqr,volgushev2019distributedqr,
zhao2020debiaseddistributedqr} provide useful tools for combining
information across sites.
It would be of interest to investigate how local renewable
summaries can be combined with limited communication while
maintaining valid coordinatewise inference as new data arrive.

\begin{appendices}
\numberwithin{lemma}{section}
\setcounter{equation}{0}
\renewcommand{\theequation}{S\arabic{equation}}
\setcounter{table}{0}
\renewcommand{\thetable}{S\arabic{table}}
\setcounter{figure}{0}
\renewcommand{\thefigure}{S\arabic{figure}}

\section{Proofs of the main results}
\label{app:main-proofs}

\subsection{Proof of Lemma~\ref{lem:smoothing-bias}}

Recall that
\begin{align*}
S_{b,h_b}(\bbeta^*)
&=
\E\left[
\bX_{bi}
\left\{
\cK\left(-\frac{\varepsilon_{bi}}{h_b}\right)-\tau
\right\}
\right].
\end{align*}
Fix \(b\), write \(h=h_b\), and suppress the observation and batch
indices. Let \(F(\cdot\mid\bX)\) and \(f(\cdot\mid\bX)\) denote the
conditional distribution function and density of \(\varepsilon\).
Writing \(\cK(z)=\int K(u)\ind\{u\leq z\}\,du\), we can apply
Tonelli's theorem conditionally on \(\bX\) to obtain
\begin{equation*}
\E\left\{
\left.\cK\left(-\frac{\varepsilon}{h}\right)\right|\bX
\right\}
=\int_{\mathbb R} K(u)F(-hu\mid\bX)\,du
=\int_{\mathbb R} K(u)F(hu\mid\bX)\,du,
\end{equation*}
where the last equality uses the symmetry of \(K\).
Since \(F(0\mid\bX)=\tau\), absolute continuity of
\(F(\cdot\mid\bX)\) gives
\[
F(hu\mid\bX)-\tau-hu f(0\mid\bX)
=
\int_0^{hu}
\left\{
f(v\mid\bX)-f(0\mid\bX)
\right\}
\,dv.
\]
By Assumption~\ref{ass:density},
\[
\left|
F(hu\mid\bX)-\tau-hu f(0\mid\bX)
\right|
\leq
L_f\int_0^{|hu|}v\,dv
=
\frac{L_f}{2}h^2u^2.
\]
Symmetry gives \(\int uK(u)\,du=0\), and hence
\begin{equation}
\left|
\E\left\{
\left.\cK\left(-\frac{\varepsilon}{h}\right)-\tau
\right|\bX
\right\}
\right|
\leq
\frac{L_f\kappa_2}{2}h^2,
\qquad
\kappa_2=\int u^2K(u)\,du.
\label{eq:conditional-score-bias}
\end{equation}
For any \(\boldsymbol v\in\mathbb R^p\) with
\(\|\boldsymbol v\|_2=1\), Cauchy--Schwarz's inequality and
\eqref{eq:conditional-score-bias} give
 \begin{align*}
&\left|
\boldsymbol v^{\T}
\E\left[
\bX_{bi}
\E\left\{
\left.\cK\left(-\frac{\varepsilon_{bi}}{h_b}\right)-\tau
\right|\bX_{bi}
\right\}
\right]
\right|\leq
\lambda_{\max}^{1/2}
\{\E(\bX_{bi}\bX_{bi}^{\T})\}
\frac{L_f\kappa_2}{2}h_b^2
\leq
\frac{L_f\kappa_2}{2}\overline\kappa_X^{1/2}h_b^2.
\end{align*}
Taking the supremum over all
\(\boldsymbol v\in\mathbb R^p\) with \(\|\boldsymbol v\|_2=1\) gives
$$
\|S_{b,h_b}(\bbeta^*)\|_2
\leq
C_{\rm sm}h_b^2,
\qquad
C_{\rm sm}
:=
\frac{L_f\kappa_2}{2}\overline\kappa_X^{1/2}.
$$
Since
\(\|\boldsymbol a\|_\infty\leq\|\boldsymbol a\|_2\),
it follows that
$$
\|S_{b,h_b}(\bbeta^*)\|_\infty
\leq
C_{\rm sm}h_b^2.
$$
This proves the lemma.
\qed

\subsection{Proof of Lemma~\ref{lem:cumulative-score}}

For $s\leq B$ and $i\leq n_s$, define
\[
\boldsymbol U_{si}
=\bX_{si}\left\{
\cK\left(-\frac{\varepsilon_{si}}{h_s}\right)-\tau
\right\},
\qquad
\boldsymbol\xi_{si}
=\boldsymbol U_{si}-\E\boldsymbol U_{si}.
\]
Then
\begin{equation}
\widehat{\mathbb S}_b(\bbeta^*)
-\mathbb S_b(\bbeta^*)
=
\frac{1}{N_b}\sum_{s=1}^b\sum_{i=1}^{n_s}
\boldsymbol\xi_{si}.
\label{eq:centered-score-sum}
\end{equation}

Since $0\leq\cK\leq1$ and $0<\tau<1$,
$|[\boldsymbol U_{si}]_j|\leq|X_{si,j}|$.
By Assumption~\ref{ass:sampling-design},
\[
\|[\boldsymbol\xi_{si}]_j\|_{\psi_2}
\leq C\|[\boldsymbol U_{si}]_j\|_{\psi_2}
\leq C\|X_{si,j}\|_{\psi_2}
\leq C
\]
uniformly over $s,i,j$.

Applying the sub-Gaussian Hoeffding inequality to the
independent centered variables $[\boldsymbol\xi_{si}]_j$
gives, for every $x>0$,
\[
\Pp\left[
\left|\frac{1}{N_b}
\sum_{s=1}^b\sum_{i=1}^{n_s}
[\boldsymbol\xi_{si}]_j\right|
>C\left(\frac{x}{N_b}\right)^{1/2}
\right]\leq2e^{-x}.
\]
Taking $x=(\nu+1)\log p$ and applying a union bound
over $j=1,\ldots,p$ and $b=1,\ldots,B$ yield,
for a sufficiently large constant $c_\lambda>0$,
\[
\Pp\left\{
\max_{1\leq b\leq B}
\frac{
\|\widehat{\mathbb S}_b(\bbeta^*)
-\mathbb S_b(\bbeta^*)\|_\infty
}{
(\log p/N_b)^{1/2}
}
>c_\lambda
\right\}
\leq2Bp^{-\nu}.
\]
This proves the result.
\qed

\subsection{Proof of Theorem~\ref{thm:estimation-error}}

Let
\(
\boldsymbol\delta_b
=
\check{\bbeta}_b-\bbeta^*.
\)
We proceed by induction over \(b\). Suppose that, for every \(s<b\),
\[
\|\boldsymbol\delta_s\|_2
\leq
C_2\sqrt{s_0}\lambda_s,
\qquad
\|\boldsymbol\delta_s\|_1
\leq
C_1s_0\lambda_s,
\qquad
\|\boldsymbol\delta_s\|_1
\leq
L_0\sqrt{s_0}\|\boldsymbol\delta_s\|_2,
\]
where the fixed constants \(C_1,C_2,L_0\) are specified below.

For \(1\leq s\leq B\), define
\begin{equation}
R_s
=
\widehat S_{s,h_s}(\check{\bbeta}_s)
-
\widehat S_{s,h_s}(\bbeta^*)
-
\widehat H_{s,h_s}(\check{\bbeta}_s)
\boldsymbol\delta_s.
\label{eq:historical-remainder-definition}
\end{equation}
Lemma~\ref{lem:second-order-remainder} gives
\begin{align*}
\|R_s\|_\infty
\leq C_\nu\Bigg[
&
\|\boldsymbol\delta_s\|_2^2
+
\left\{
\left(\frac{\log p}{n_sh_s^3}\right)^{1/2}
+
\frac{
\log p\,\{\log(2n_sp)\}^{1/2}
}{
n_sh_s^2
}
\right\}
\|\boldsymbol\delta_s\|_1^2
\nonumber\\
&+
\frac{1}{h_s^3}
\left\{
1+
\left(\frac{\log p}{n_s}\right)^{1/2}
+
\frac{(\log p)^2}{n_s}
\right\}
\|\boldsymbol\delta_s\|_1^3
\Bigg].
\end{align*}
For later use, define
\begin{align}
\eta_{1,s}
=
\left(\frac{\log p}{n_sh_s^3}\right)^{1/2}
+
\frac{
\log p\,\{\log(n_s\vee p)\}^{1/2}
}{
n_sh_s^2
},\qquad
\eta_{2,s}
=
\frac{1}{h_s^3}
\left\{
\left(\frac{\log p}{n_s}\right)^{1/2}
+
\frac{(\log p)^2}{n_s}
\right\},
\label{eq:kernel-fluctuation-coefficients}
\end{align}
and define the cumulative upper bound
\[
\mathfrak R_b
=
\frac{1}{N_b}\sum_{s=1}^b n_s
\left\{
s_0\lambda_s^2
+
s_0^2\eta_{1,s}\lambda_s^2
+
s_0^3(h_s^{-3}+\eta_{2,s})\lambda_s^3
\right\}.
\]

For \(s\leq b\), we have
\(n_s\geq n_{\min,b}\) and
\(\log(n_s\vee p)\leq\log(n_{\max,b}\vee p)\). Moreover, the
batch-size condition implies
\begin{equation}
{h_s^3\eta_{2,s}
\leq
\left(\frac{\log p}{n_{\min,b}}\right)^{1/2}
+
\frac{(\log p)^2}{n_{\min,b}}
\lesssim 1.}
\label{eq:eta2-minimum-batch-reduction}
\end{equation}
Keeping both terms in \(\eta_{1,s}\) and applying
Lemma~\ref{lem:regular-allocation} yield
\begin{align}
\mathfrak R_b
\lesssim{}&
s_0\lambda_b^2
\{1+\log(N_b/N_1)\}
+
s_0^2\lambda_b^2
\left\{
\left(
\frac{\log p}{n_{\min,b}h_b^3}
\right)^{1/2}
+
\frac{
\log p\,\{\log(n_{\max,b}\vee p)\}^{1/2}
}{
n_{\min,b}h_b^2
}
\right\}
+
\frac{s_0^3\lambda_b^3}{h_b^3}.
\label{eq:cumulative-remainder-simplified}
\end{align}

It follows that
\[
\left\|
\frac{1}{N_b}
\sum_{s=1}^{b-1}n_sR_s
\right\|_\infty
\leq
C_\nu
\frac{N_{b-1}}{N_b}\mathfrak R_{b-1}.
\]
Since
\(
\lambda_{b-1}
\left({N_{b-1}}/{N_b}\right)^{1/2}
=
\lambda_b,
\)
and
\(n_{\min,b-1}\geq n_{\min}\) and
\(n_{\max,b-1}\leq n_{\max}\),
\eqref{eq:cumulative-remainder-simplified} gives
\begin{align*}
\frac{N_{b-1}\mathfrak R_{b-1}}
{N_b\lambda_b}
\lesssim{}&
s_0\lambda_b
\{1+\log(N_{b-1}/N_1)\}
\nonumber\\
&+
s_0^2\lambda_b
\left\{
\left(
\frac{\log p}{n_{\min}h_{b-1}^3}
\right)^{1/2}
+
\frac{
\log p\,\{\log(n_{\max}\vee p)\}^{1/2}
}{
n_{\min}h_{b-1}^2
}
+
\frac{s_0\lambda_{b-1}}{h_{b-1}^3}
\right\}.
\end{align*}
By~\eqref{eq:estimation-initial-scaling}, the right-hand side is
\(o(1)\) uniformly over \(2\leq b\leq B\). Thus, under the induction hypothesis,
\begin{equation}
\lambda_b^{-1}
\left\|
\frac{1}{N_b}
\sum_{s=1}^{b-1}n_sR_s
\right\|_\infty
=o(1).
\label{eq:historical-remainder-negligible}
\end{equation}

The gradient-enhanced construction gives
\[
\nabla\widetilde L_b(\bbeta^*)
=
\widehat{\mathbb S}_b(\bbeta^*)
+
\frac{1}{N_b}
\sum_{s=1}^{b-1}n_sR_s.
\]
Set
\(
\boldsymbol U_b
=
\widehat{\mathbb S}_b(\bbeta^*)
-
\mathbb S_b(\bbeta^*)
+
N_b^{-1}\sum_{s<b}n_sR_s.
\)
By Lemma~\ref{lem:cumulative-score}, choosing \(c_\lambda\)
sufficiently large ensures
\(
\|\widehat{\mathbb S}_b(\bbeta^*)
-
\mathbb S_b(\bbeta^*)\|_\infty
\leq\lambda_b/6
\)
simultaneously over \(b\leq B\). Equation
\eqref{eq:historical-remainder-negligible} bounds the historical
term by \(\lambda_b/6\) for all
sufficiently large \(N_1\). Hence
\begin{equation}
\|\boldsymbol U_b\|_\infty
\leq
\frac{\lambda_b}{3}.
\label{eq:effective-score-bound}
\end{equation}

Lemmas~\ref{lem:smoothing-bias}
and~\ref{lem:regular-allocation} also imply
\begin{equation}
\|\mathbb S_b(\bbeta^*)\|_2
\leq
C\overline h_{2,b}
\lesssim
h_b^2
\leq
C_{\rm sm}\sqrt{s_0}\lambda_b,
\label{eq:cumulative-smoothing-bias}
\end{equation}
Here \(h_b^2\lesssim\sqrt{s_0}\lambda_b\) follows from
\(2\gamma/3\geq1/2\).
The constant \(C_{\rm sm}>0\) incorporates the bandwidth and tuning
multipliers.

For \(\boldsymbol u\in\mathbb R^p\), define
\(
\mathcal C_b(\boldsymbol u)
=
\langle
\nabla\widetilde L_b(\bbeta^*+\boldsymbol u)
-
\nabla\widetilde L_b(\bbeta^*),
\boldsymbol u
\rangle.
\)
Since \(K\geq0\), the renewable loss is convex and
\(\mathcal C_b(\boldsymbol u)\geq0\).
The KKT condition gives
\(
\nabla\widetilde L_b(\check{\bbeta}_b)
+
\lambda_b
\boldsymbol\kappa_b
=
\boldsymbol0,
\)
where \(\boldsymbol\kappa_b\in\partial\|\check\bbeta_b\|_1\).
Using
\(
\nabla\widetilde L_b(\bbeta^*)
=
\boldsymbol U_b+\mathbb S_b(\bbeta^*),
\)
the subgradient inequality,
\eqref{eq:effective-score-bound}, and
\eqref{eq:cumulative-smoothing-bias}, we obtain
\begin{equation}
\mathcal C_b(\boldsymbol\delta_b)
\leq
\frac{4\lambda_b}{3}
\|\boldsymbol\delta_{b,S_0}\|_1
-
\frac{2\lambda_b}{3}
\|\boldsymbol\delta_{b,S_0^c}\|_1
+
C_{\rm sm}\sqrt{s_0}\lambda_b
\|\boldsymbol\delta_b\|_2.
\label{eq:core-upper-cone}
\end{equation}
Nonnegativity of the left-hand side implies
\(
\|\boldsymbol\delta_{b,S_0^c}\|_1
\leq
2\|\boldsymbol\delta_{b,S_0}\|_1
+
(3C_{\rm sm}/2)
\sqrt{s_0}\|\boldsymbol\delta_b\|_2.
\)
Since \(|S_0|=s_0\), it follows that
\begin{align}
\|\boldsymbol\delta_b\|_1
\leq
3\|\boldsymbol\delta_{b,S_0}\|_1
+
\frac{3C_{\rm sm}}{2}
\sqrt{s_0}\|\boldsymbol\delta_b\|_2
\leq
L_0\sqrt{s_0}\|\boldsymbol\delta_b\|_2,
\qquad
L_0=3+\frac{3C_{\rm sm}}{2}.
\label{eq:cone-final}
\end{align}
Dropping the negative term in \eqref{eq:core-upper-cone} gives
\begin{equation}
\mathcal C_b(\boldsymbol\delta_b)
\leq
\left(
\frac43+C_{\rm sm}
\right)
\sqrt{s_0}\lambda_b
\|\boldsymbol\delta_b\|_2.
\label{eq:core-upper-l2}
\end{equation}


If \(\boldsymbol\delta_b=\boldsymbol0\), the asserted bounds are
immediate. Otherwise, set
\(
\gamma_b
=
\min\{1,c_rh_b/\|\boldsymbol\delta_b\|_2\}
\)
and
\(
\widetilde{\boldsymbol\delta}_b
=
\gamma_b\boldsymbol\delta_b.
\)
By \eqref{eq:cone-final},
\(\widetilde{\boldsymbol\delta}_b\in\mathcal U_b\).
Lemma~\ref{lem:renewable-rsc-basic} therefore gives
\begin{equation}
\mathcal C_b(\widetilde{\boldsymbol\delta}_b)
\geq
\kappa_0
\|\widetilde{\boldsymbol\delta}_b\|_2^2.
\label{eq:localized-rsc-use}
\end{equation}
Since the Hessian of the renewable loss is positive semidefinite,
\begin{align}
\mathcal C_b(\widetilde{\boldsymbol\delta}_b)
&=
\gamma_b
\int_0^{\gamma_b}
\boldsymbol\delta_b^{\T}
\nabla^2\widetilde L_b
(\bbeta^*+t\boldsymbol\delta_b)
\boldsymbol\delta_b\,dt
\nonumber\\
&\leq
\gamma_b
\int_0^1
\boldsymbol\delta_b^{\T}
\nabla^2\widetilde L_b
(\bbeta^*+t\boldsymbol\delta_b)
\boldsymbol\delta_b\,dt
=
\gamma_b\mathcal C_b(\boldsymbol\delta_b).
\label{eq:localized-core-monotonicity}
\end{align}
Combining
\eqref{eq:core-upper-l2},
\eqref{eq:localized-rsc-use}, and
\eqref{eq:localized-core-monotonicity} yields
\begin{equation}
\|\widetilde{\boldsymbol\delta}_b\|_2
\leq
C_2\sqrt{s_0}\lambda_b,
\qquad
C_2=
\frac{4/3+C_{\rm sm}}{\kappa_0}.
\label{eq:localized-l2-bound}
\end{equation}
If \(\gamma_b<1\), then
\(
\|\widetilde{\boldsymbol\delta}_b\|_2=c_rh_b,
\)
and \eqref{eq:localized-l2-bound} implies
\(
c_r
\leq
C_2\sqrt{s_0}\lambda_b/h_b=o(1),
\)
uniformly over \(b\leq B\), contradicting the fixed positivity
of \(c_r\). Hence \(\gamma_b=1\), and
\(
\|\boldsymbol\delta_b\|_2
\leq C_2\sqrt{s_0}\lambda_b.
\)
Equation~\eqref{eq:cone-final} then gives
\(
\|\boldsymbol\delta_b\|_1
\leq C_1s_0\lambda_b,
\)
where \(C_1=L_0C_2\).
\qed

\subsection{Proof of Lemma~\ref{lem:inverse-rate}}

Write
\(
\widehat{\mathcal J}_b=\mathbf H_b/N_b
\).
By definition,
\begin{align}
\widehat{\mathcal J}_b-\mathcal J_b
&=
\frac{1}{N_b}\sum_{s=1}^bn_s
\left[
\widehat H_{s,h_s}(\bbeta^*)
-
\E\{\widehat H_{s,h_s}(\bbeta^*)\}
\right]
\nonumber\\
&\quad+
\frac{1}{N_b}\sum_{s=1}^bn_s
\left[
\widehat H_{s,h_s}(\check{\bbeta}_s)
-
\widehat H_{s,h_s}(\bbeta^*)
\right]
=:\mathbf A_{b,1}+\mathbf A_{b,2}.
\label{eq:inverse-hessian-decomposition}
\end{align}
For the first term, let
\(
\boldsymbol W_{si}
=
\bX_{si}\bX_{si}^{\T}
K_{h_s}(-\varepsilon_{si}),
\
\widehat H_{s,h_s}(\bbeta^*)
=
\frac{1}{n_s}\sum_{i=1}^{n_s}\boldsymbol W_{si}.
\)
Then, for each \(1\leq j,k\leq p\),
\(
A_{b,1,jk}
=
\frac{1}{N_b}
\sum_{s=1}^b\sum_{i=1}^{n_s}
\left\{
W_{si,jk}-\E W_{si,jk}
\right\}.
\)
For every integer $q\geq 2$, by conditioning on
$\bX_{si}$ and using the boundedness of $K$, we obtain
\[
\begin{aligned}
\E|W_{si,jk}|^q
&\leq
\left(\frac{\kappa_u}{h_s}\right)^{q-2}
\E\left[
|X_{si,j}X_{si,k}|^q
\E\left\{
K_{h_s}^2(-\varepsilon_{si})\mid\bX_{si}
\right\}
\right]\\
&\leq
\frac{C}{h_s}
\left(\frac{\kappa_u}{h_s}\right)^{q-2}
\E|X_{si,j}X_{si,k}|^q\\
&\leq
\frac{q!}{2}\frac{C}{h_s}
\left(\frac{C}{h_s}\right)^{q-2},
\end{aligned}
\]
where the last inequality follows from
$\E|X_{si,j}X_{si,k}|^q\leq (Cq)^q$
and $q^q\leq e^q q!$.
Since $h_s\geq h_b$ for all $s\leq b$,
applying Bernstein's inequality
yields, for every $x>0$,
\[
\Pp\left[
|N_bA_{b,1,jk}|
>
C\left\{
\left(x\sum_{s=1}^b\frac{n_s}{h_s}\right)^{1/2}
+\frac{x}{h_b}
\right\}
\right]
\leq 2e^{-x}.
\]
Dividing by $N_b$ and using
$\sum_{s=1}^b n_s/h_s\leq N_b/h_b$, we obtain
\[
\Pp\left[
|A_{b,1,jk}|
>
C\left\{
\sqrt{\frac{x}{N_bh_b}}
+\frac{x}{N_bh_b}
\right\}
\right]
\leq 2e^{-x}.
\]
Taking \(x=(\nu+2)\log p\) and applying a union bound over the
\(p^2\) entries and \(b\leq B\) yield
\begin{equation}
\|\mathbf A_{b,1}\|_{\max}
\leq
C_\nu
\left\{
\left(\frac{\log p}{N_bh_b}\right)^{1/2}
+
\frac{\log p}{N_bh_b}
\right\},
\qquad b=1,\ldots,B,
\label{eq:cumulative-hessian-at-truth}
\end{equation}
simultaneously with probability at least \(1-2Bp^{-\nu}\).

Let  \(\boldsymbol\delta_s=\check{\bbeta}_s-
\bbeta^*\). Theorem~\ref{thm:estimation-error}  and
Lemma~\ref{lem:cumulative-hessian-plugin}  give
\begin{align*}
\|\mathbf A_{b,2}\|_{\max}
\leq\frac{C_\nu}{N_b}\sum_{s=1}^bn_s
\left\{\sqrt{s_0}\lambda_s
+s_0\eta_{1,s}\lambda_s
+\frac{s_0\lambda_s^2}{h_s^3}
+s_0^2\eta_{2,s}\lambda_s^2\right\}.
\end{align*}
For later use, define 
\begin{align}
\mathfrak H_b
&=\left(\frac{\log p}{N_bh_b}\right)^{1/2}
+\frac{\log p}{N_bh_b}
+\frac{1}{N_b}\sum_{s=1}^b n_s
\left\{\sqrt{s_0}\lambda_s
+s_0\eta_{1,s}\lambda_s
+\frac{s_0\lambda_s^2}{h_s^3}
+s_0^2\eta_{2,s}\lambda_s^2\right\}.
\label{eq:cumulative-hessian-envelope}
\end{align}
{
The additional batch-size condition in Lemma~\ref{lem:inverse-rate} gives
\[
s_0h_s^3\eta_{2,s}
=s_0\left(\frac{\log p}{n_s}\right)^{1/2}
+\frac{s_0(\log p)^2}{n_s}
\lesssim 1,
\qquad s\leq B.
\]
Thus \(s_0^2\eta_{2,s}\lambda_s^2\lesssim s_0\lambda_s^2/h_s^3\).
}
By Lemma~\ref{lem:regular-allocation},

\begin{align}
\mathfrak H_b
&\lesssim\left(\frac{\log p}{N_bh_b}\right)^{1/2}
+\frac{\log p}{N_bh_b}
+s_0\lambda_b
\left\{\left(\frac{\log p}{n_{\min,b}h_b^3}\right)^{1/2}
+\frac{\log p\,\{\log(n_{\max,b}\vee p)\}^{1/2}}{n_{\min,b}h_b^2}
+\frac{\lambda_b}{h_b^3}\right\}.
\label{eq:cumulative-hessian-simplified}
\end{align}
Then for sufficiently large \(C_\zeta\), this yields
\begin{equation*}
\|\widehat{\mathcal J}_b-\mathcal J_b\|_{\max}
\leq C_\nu\mathfrak H_b
\leq\zeta_b/M_\Theta,
\end{equation*}

For every \(k=1,\ldots,p\),
\[
\|\widehat{\mathcal J}_b\boldsymbol\Theta_{b,k}
-\boldsymbol e_k\|_\infty
\leq
\|\widehat{\mathcal J}_b-\mathcal J_b\|_{\max}
\|\boldsymbol\Theta_{b,k}\|_1
\leq\zeta_b.
\]
Thus \(\boldsymbol\Theta_{b,k}\) is feasible in
\eqref{eq:approx-inverse}. Optimality gives
\begin{equation}
\|\widehat{\boldsymbol\Theta}_{b,k}\|_1
\leq\|\boldsymbol\Theta_{b,k}\|_1
\leq M_\Theta.
\label{eq:estimated-inverse-column-l1}
\end{equation}
Moreover,
\[
\|\mathcal J_b\widehat{\boldsymbol\Theta}_{b,k}
-\boldsymbol e_k\|_\infty
\leq
\|\mathcal J_b-\widehat{\mathcal J}_b\|_{\max}
\|\widehat{\boldsymbol\Theta}_{b,k}\|_1
+
\|\widehat{\mathcal J}_b\widehat{\boldsymbol\Theta}_{b,k}
-\boldsymbol e_k\|_\infty
\leq2\zeta_b.
\]
Because \(\boldsymbol\Theta_b=\mathcal J_b^{-1}\) is symmetric and
\(\|\boldsymbol\Theta_b\|_{\infty}
=\|\boldsymbol\Theta_b\|_{L_1}\leq M_\Theta\),
\begin{equation}
\|\widehat{\boldsymbol\Theta}_{b,k}
-\boldsymbol\Theta_{b,k}\|_\infty
\leq \|\boldsymbol\Theta_b\|_{\infty}\|\mathcal J_b\widehat{\boldsymbol\Theta}_{b,k}
-\boldsymbol e_k\|_\infty\leq2M_\Theta\zeta_b.
\label{eq:inverse-column-max-rate}
\end{equation}
Taking maxima over \(k\) proves the stated matrix bounds \(\left\| \widehat{\boldsymbol\Theta}_b - \boldsymbol\Theta_b \right\|_{\max}
\leq
2M_\Theta\zeta_b.\)

It remains to control the columnwise \(\ell_1\)-error. Let
\(
t_b=2M_\Theta\zeta_b
\)
and
\(
\mathcal S_{b,k}=\{\ell:|\Theta_{b,\ell k}|>t_b\}
\). By weak sparsity,
\begin{align}
&|\mathcal S_{b,k}|
(2M_\Theta\zeta_b)^q
\leq
\sum_{\ell\in\mathcal S_{b,k}}
|\Theta_{b,\ell k}|^q
\leq
\sum_{\ell=1}^p
|\Theta_{b,\ell k}|^q
\leq
s_{\Theta,q},\qquad |\mathcal S_{b,k}|
\leq
s_{\Theta,q}
(2M_\Theta\zeta_b)^{-q}, 
\\
&\|\boldsymbol\Theta_{b,k,\mathcal S_{b,k}^c}\|_1
=
\sum_{\ell\in\mathcal S_{b,k}^c}
|\Theta_{b,\ell k}|^q
|\Theta_{b,\ell k}|^{1-q}
\leq
(2M_\Theta\zeta_b)^{1-q}
\sum_{\ell\in\mathcal S_{b,k}^c}
|\Theta_{b,\ell k}|^q
\leq
s_{\Theta,q}
(2M_\Theta\zeta_b)^{1-q}.
\label{eq:inverse-weak-sparsity-bounds}
\end{align}
The
optimality in \eqref{eq:estimated-inverse-column-l1} implies
\[
\left\| \widehat{\boldsymbol\Theta}_{b,k} - \boldsymbol\Theta_{b,k} \right\|_1
\leq
2 \left\| \widehat{\boldsymbol\Theta}_{b,k,\mathcal S_{b,k}} - \boldsymbol\Theta_{b,k,\mathcal S_{b,k}} \right\|_1
+ 2 \left\| \boldsymbol\Theta_{b,k,\mathcal S_{b,k}^c} \right\|_1.
\]
Hence, by \eqref{eq:inverse-column-max-rate} --
\eqref{eq:inverse-weak-sparsity-bounds},
\[
\left\|
\widehat{\boldsymbol\Theta}_{b,k,\mathcal S_{b,k}}
-
\boldsymbol\Theta_{b,k,\mathcal S_{b,k}}
\right\|_1
\leq
|\mathcal S_{b,k}|
\left\|
\widehat{\boldsymbol\Theta}_{b,k}
-
\boldsymbol\Theta_{b,k}
\right\|_\infty
\leq
s_{\Theta,q}
(2M_\Theta\zeta_b)^{1-q},
\]
\[
\left\|
\widehat{\boldsymbol\Theta}_{b,k}
-
\boldsymbol\Theta_{b,k}
\right\|_1
\leq
4s_{\Theta,q}
(2M_\Theta\zeta_b)^{1-q}.
\]
Taking maxima over \(k\) proves the stated matrix bounds \(\left\| \widehat{\boldsymbol\Theta}_b - \boldsymbol\Theta_b \right\|_{L_1}
\leq
4s_{\Theta,q}
(2M_\Theta\zeta_b)^{1-q}.\)
\qed

\subsection{Proof of Theorem~\ref{thm:asymptotic-normality} and Corollary~\ref{cor:unsmoothed-target-normality}}

Fix $j\in[p]$. Let $\boldsymbol\delta_s=\check{\bbeta}_s-\bbeta^*$ and
$\overline R_b=N_b^{-1}\sum_{s=1}^bn_sR_s$, where $R_s$ is defined in
\eqref{eq:historical-remainder-definition}.

\paragraph{Linear representation.}
By the renewable score identity and the definition of $R_s$,
\begin{align}
\nabla\widetilde L_b(\check{\bbeta}_b)
&=\frac{1}{N_b}\sum_{s=1}^bn_s
\left\{\widehat S_{s,h_s}(\check{\bbeta}_s)
+\widehat H_{s,h_s}(\check{\bbeta}_s)
(\check{\bbeta}_b-\check{\bbeta}_s)\right\}
=\widehat{\mathbb S}_b(\bbeta^*)
+\widehat{\mathcal J}_b\boldsymbol\delta_b+\overline R_b,
\label{eq:exact-renewable-score-expansion}
\end{align}
where \(\widehat{\mathcal J}_b=\frac{\mathbf H_b}{N_b}\).
Substituting \eqref{eq:exact-renewable-score-expansion} into the
debiased estimator, adding and subtracting
$\boldsymbol\Theta_{b,j}^{\T}\widehat{\mathbb S}_b(\bbeta^*)$,
and recalling $\mu_{b,j}=-\boldsymbol\Theta_{b,j}^{\T}\mathbb S_b(\bbeta^*)$
give
\begin{align}
\check\beta_{b,j}^{\mathrm{de}}-\beta_j^*-\mu_{b,j}
={}&-\boldsymbol\Theta_{b,j}^{\T}
\{\widehat{\mathbb S}_b(\bbeta^*)-\mathbb S_b(\bbeta^*)\}
\nonumber\\
&-(\widehat{\boldsymbol\Theta}_{b,j}-\boldsymbol\Theta_{b,j})^{\T}
\widehat{\mathbb S}_b(\bbeta^*)
\nonumber\\
&+\{\boldsymbol e_j-\widehat{\mathcal J}_b
\widehat{\boldsymbol\Theta}_{b,j}\}^{\T}\boldsymbol\delta_b
-\widehat{\boldsymbol\Theta}_{b,j}^{\T}\overline R_b,
\label{eq:debiased-centered-decomposition}
\end{align}
where we used the symmetry of $\widehat{\mathcal J}_b$.

To control the last three terms, note that
Lemmas~\ref{lem:cumulative-score}, \ref{lem:smoothing-bias}, and
\ref{lem:regular-allocation} give
$\|\widehat{\mathbb S}_b(\bbeta^*)\|_\infty
\lesssim\lambda_b+h_b^2\lesssim\sqrt{s_0}\lambda_b$
on their common high-probability event.
By Lemma~\ref{lem:inverse-rate} and Theorem~\ref{thm:estimation-error},
\begin{align}
&\left|(\widehat{\boldsymbol\Theta}_{b,j}-\boldsymbol\Theta_{b,j})^{\T}
\widehat{\mathbb S}_b(\bbeta^*)\right|
\leq
\|\widehat{\boldsymbol\Theta}_{b,j}-\boldsymbol\Theta_{b,j}\|_1
\|\widehat{\mathbb S}_b(\bbeta^*)\|_\infty
\lesssim s_{\Theta,q}(2M_\Theta\zeta_b)^{1-q}\sqrt{s_0}\lambda_b,
\label{eq:inverse-score-remainder-bound}\\
&\left|\{\boldsymbol e_j-\widehat{\mathcal J}_b
\widehat{\boldsymbol\Theta}_{b,j}\}^{\T}\boldsymbol\delta_b\right|
\leq\zeta_b\|\boldsymbol\delta_b\|_1
\lesssim s_0\lambda_b\zeta_b
\label{eq:orthogonalization-remainder-bound}
\end{align}
on the intersection of the corresponding uniform events.
Similarly, the bound on $\|\widehat{\boldsymbol\Theta}_{b,j}\|_1$,
Theorem~\ref{thm:estimation-error}, and
Lemmas~\ref{lem:second-order-remainder} and \ref{lem:regular-allocation}
imply
\begin{align}
\left|\widehat{\boldsymbol\Theta}_{b,j}^{\T}\overline R_b\right|
&\leq\frac{M_\Theta}{N_b}\sum_{s=1}^bn_s\|R_s\|_\infty
\leq C_\nu M_\Theta\mathfrak R_b.
\label{eq:renewable-remainder-inference-bound}
\end{align}
By \eqref{eq:cumulative-remainder-simplified},
\[
\sqrt{N_b}\mathfrak R_b\lesssim
\frac{s_0\log p}{\sqrt{N_b}}\{1+\log(N_b/N_1)\}
+\frac{s_0^2\sqrt{\log p}}{M_\Theta}\zeta_b.
\]
Together with \eqref{eq:inference-scaling} and
$\sqrt{N_b}\lambda_b\asymp\sqrt{\log p}$, this shows that
the three remainder terms in \eqref{eq:debiased-centered-decomposition}
are $o_{\Pp}(N_b^{-1/2})$ uniformly over $b\leq B$
(the common event has probability at least $1-C_\nu Bp^{-\nu}=1-o(1)$
for a fixed $\nu$ satisfying the stated growth condition).
Hence,
\begin{equation}
\sqrt{N_b}\{\check\beta_{b,j}^{\mathrm{de}}-\beta_j^*-\mu_{b,j}\}
=-\sqrt{N_b}\,\boldsymbol\Theta_{b,j}^{\T}
\{\widehat{\mathbb S}_b(\bbeta^*)-\mathbb S_b(\bbeta^*)\}
+o_{\Pp}(1).
\label{eq:linear-representation-proof}
\end{equation}

\paragraph{Asymptotic normality.}
Recall $\boldsymbol U_{si}$ and its centered version
$\boldsymbol\xi_{si}$ in the proof of Lemma~\ref{lem:cumulative-score}.
Let $\xi_{si,b,j}=\boldsymbol\Theta_{b,j}^{\T}\boldsymbol\xi_{si}$.
By \eqref{eq:centered-score-sum}, the leading term in
\eqref{eq:linear-representation-proof} is
$-N_b^{-1/2}\sum_{s=1}^b\sum_{i=1}^{n_s}\xi_{si,b,j}$.
Since the score summands are independent and centered, with
$\mathcal V_{s,h_s}=\Var(\boldsymbol U_{si})$,
\begin{align}
\Var\left(\frac{1}{\sqrt{N_b}}
\sum_{s=1}^b\sum_{i=1}^{n_s}\xi_{si,b,j}\right)
&=\frac{1}{N_b}\sum_{s=1}^bn_s
\boldsymbol\Theta_{b,j}^{\T}\mathcal V_{s,h_s}\boldsymbol\Theta_{b,j}
=\boldsymbol\Theta_{b,j}^{\T}\mathcal V_b\boldsymbol\Theta_{b,j}
=\sigma_{b,j}^2.
\label{eq:scalar-score-total-variance}
\end{align}

We first show that $\sigma_{b,j}^2$ is bounded away from zero.
Let $\kappa_1=\int_{\mathbb R}|u|K(u)\,du<\infty$.
A change of variables and the conditional density upper bound give
\begin{align*}
&\E\left[\left.
\left|\cK(-\varepsilon_{si}/h_s)-\ind\{\varepsilon_{si}\leq0\}\right|
\right|\bX_{si}\right]\leq f_+h_s\int_{\mathbb R}
|\cK(u)-\ind\{u\geq0\}|\,du
=f_+\kappa_1h_s.
\end{align*}
Since both variables take values in $[0,1]$ and
$\Pp(\varepsilon_{si}\leq0\mid\bX_{si})=\tau$,
\[
\Var\{\cK(-\varepsilon_{si}/h_s)\mid\bX_{si}\}
\geq\tau(1-\tau)-4f_+\kappa_1h_s
\geq\frac{\tau(1-\tau)}{2},
\]
uniformly over $s\leq B$ for sufficiently large $N_1$,
because $h_s\leq h_1=o(1)$.
Thus, the law of total variance and Assumption~\ref{ass:sampling-design}
yield, for all $\boldsymbol v\in\mathbb R^p$,
\[
\frac{\tau(1-\tau)}{2}\boldsymbol v^{\T}\boldsymbol\Sigma_s\boldsymbol v
\leq\boldsymbol v^{\T}\mathcal V_{s,h_s}\boldsymbol v
\leq\E(\boldsymbol v^{\T}\bX_{si})^2
=\boldsymbol v^{\T}\boldsymbol\Sigma_s\boldsymbol v,
\]
where the upper bound uses
$|\cK(-\varepsilon_{si}/h_s)-\tau|\leq1$.
Averaging over $s$ gives
\begin{align}
\lambda_{\min}(\mathcal V_b)
&\geq\frac{\tau(1-\tau)\underline\kappa_X}{2},
\qquad
\|\mathcal V_b\|_{\max}\leq\|\mathcal V_b\|_{\op}
\leq\overline\kappa_X,
\label{eq:cumulative-score-covariance-bound}
\end{align}
uniformly over $b\leq B$.
Moreover, $\|\mathcal J_b\|_{\op}\leq f_+\overline\kappa_X$
by the conditional density upper bound.
Since $\mathcal J_b\boldsymbol\Theta_{b,j}=\boldsymbol e_j$,
$\|\boldsymbol\Theta_{b,j}\|_2\geq(f_+\overline\kappa_X)^{-1}$.
Therefore,
\[
\sigma_{b,j}^2\geq
\frac{\tau(1-\tau)\underline\kappa_X}
{2(f_+\overline\kappa_X)^2}
=: \underline\sigma^2>0.
\]

By the coordinatewise sub-Gaussian bound in the proof of
Lemma~\ref{lem:cumulative-score} and $\|\boldsymbol\Theta_{b,j}\|_1\leq M_\Theta$,
\[
\|\xi_{si,b,j}\|_{\psi_2}
\leq\sum_{k=1}^p|\Theta_{b,kj}|\,
\|[\boldsymbol\xi_{si}]_k\|_{\psi_2}
\leq C.
\]
In particular, $\E|\xi_{si,b,j}|^4\leq C$ uniformly over $b,s,i,j$.
Consequently,
\[
\frac{1}{(N_b\sigma_{b,j}^2)^2}
\sum_{s=1}^b\sum_{i=1}^{n_s}\E|\xi_{si,b,j}|^4
\leq\frac{C}{N_b\underline\sigma^4}=o(1).
\]
Lyapunov's condition (with exponent $4$) implies the Lindeberg
condition, so the Lindeberg--Feller central limit theorem gives,
along any deterministic sequence of updates $b\leq B$ with $N_b\to\infty$,
\begin{equation}
-\frac{N_b^{-1/2}\sum_{s=1}^b\sum_{i=1}^{n_s}\xi_{si,b,j}}
{\sigma_{b,j}}
\Longrightarrow N(0,1).
\label{eq:lindeberg-score-clt}
\end{equation}
Combining \eqref{eq:linear-representation-proof} and
\eqref{eq:lindeberg-score-clt}, using the uniform lower bound on
$\sigma_{b,j}$, yields
\[
\frac{\sqrt{N_b}\{\check\beta_{b,j}^{\mathrm{de}}-\beta_j^*-\mu_{b,j}\}}
{\sigma_{b,j}}\Longrightarrow N(0,1).
\]

\paragraph{Smoothing bias.}
The uniform bound on $\|\boldsymbol\Theta_{b,j}\|_2$ and
Lemmas~\ref{lem:smoothing-bias} and
\ref{lem:regular-allocation} imply
\[
|\mu_{b,j}|\leq\|\boldsymbol\Theta_{b,j}\|_2
\|\mathbb S_b(\bbeta^*)\|_2
\lesssim\overline h_{2,b}\lesssim h_b^2.
\]
Under $(s_0\log p)^{4\gamma}/N_b^{4\gamma-3}=o(1)$,
\[
\sqrt{N_b}|\mu_{b,j}|\lesssim\sqrt{N_b}h_b^2
\asymp\left\{\frac{(s_0\log p)^{4\gamma}}{N_b^{4\gamma-3}}\right\}^{1/6}
=o(1).
\]
Slutsky's theorem and the lower bound on $\sigma_{b,j}$ then give
$\sqrt{N_b}(\check\beta_{b,j}^{\mathrm{de}}-\beta_j^*)/
\sigma_{b,j}\Longrightarrow N(0,1)$.
\qed

\subsection{Proof of Theorem~\ref{thm:variance-consistency}}

Let $\boldsymbol\delta_s=\check{\bbeta}_s-\bbeta^*$,
$\widehat\omega_{si}=\cK\{(\bX_{si}^{\T}\check{\bbeta}_s-Y_{si})/h_s\}-\tau$,
and $\omega_{si}^*=\cK(-\varepsilon_{si}/h_s)-\tau$.
By the definitions of $\widehat{\mathcal V}_b$ and $\mathcal V_b$,
\begin{equation}
\widehat{\mathcal V}_b-\mathcal V_b
=\mathbf C_{b,1}+\mathbf C_{b,2}+\mathbf C_{b,3},
\label{eq:variance-error-decomposition}
\end{equation}
where
\begin{align*}
\mathbf C_{b,1}
&=\frac{1}{N_b}\sum_{s=1}^b\sum_{i=1}^{n_s}
\bX_{si}\bX_{si}^{\T}
\{\widehat\omega_{si}^2-(\omega_{si}^*)^2\},\\
\mathbf C_{b,2}
&=\frac{1}{N_b}\sum_{s=1}^b\sum_{i=1}^{n_s}
\left[\bX_{si}\bX_{si}^{\T}(\omega_{si}^*)^2
-\E\{\bX_{si}\bX_{si}^{\T}(\omega_{si}^*)^2\}\right],\\
\mathbf C_{b,3}
&=\frac{1}{N_b}\sum_{s=1}^bn_s
S_{s,h_s}(\bbeta^*)S_{s,h_s}(\bbeta^*)^{\T}.
\end{align*}

Since $|\widehat\omega_{si}|,|\omega_{si}^*|\leq1$ and
$\cK'=K$ with $\|K\|_\infty=\kappa_u$,
\(
|\widehat\omega_{si}^2-(\omega_{si}^*)^2|
\leq2|\widehat\omega_{si}-\omega_{si}^*|
\leq\frac{2\kappa_u}{h_s}|\bX_{si}^{\T}\boldsymbol\delta_s|.
\)
Expanding $\bX_{si}^{\T}\boldsymbol\delta_s$ gives
\begin{align}
\|\mathbf C_{b,1}\|_{\max}
&\leq\frac{C}{N_b}\sum_{s=1}^b
\frac{n_s\|\boldsymbol\delta_s\|_1}{h_s}
\max_{j,k,\ell}\frac{1}{n_s}\sum_{i=1}^{n_s}
|X_{si,j}X_{si,k}X_{si,\ell}|.
\label{eq:variance-replacement-entry-bound}
\end{align}

By the sub-Gaussian design assumption,
\[
\big\||X_{si,j}X_{si,k}X_{si,\ell}|\big\|_{\psi_{2/3}}
\leq
\|X_{si,j}\|_{\psi_2}
\|X_{si,k}\|_{\psi_2}
\|X_{si,\ell}\|_{\psi_2}
\leq C.
\]
The centered variables therefore also have uniformly bounded
$\psi_{2/3}$ quasi-norms. Applying
\citet[Theorem~3.1]{kuchibhotla2022moving}
with $x=(\nu+3)\log p$ and a union bound over the
$p^3$ coordinate triples and $B$ batches gives
\begin{align}
\max_{j,k,\ell}\frac1{n_s}\sum_{i=1}^{n_s}
|X_{si,j}X_{si,k}X_{si,\ell}|
&\leq C_\nu\left\{
1+\left(\frac{\log p}{n_s}\right)^{1/2}
+\frac{(\log p)^{3/2}}{n_s}
\right\}
\leq C_\nu,
\label{eq:variance-cubic-moment-uniform}
\end{align}
simultaneously for all $s\leq B$ with probability at least
$1-2Bp^{-\nu}$, where the last inequality follows from
$n_{\min}\gtrsim(\log p)^2$.
Combining \eqref{eq:variance-replacement-entry-bound} and
\eqref{eq:variance-cubic-moment-uniform} with
Theorem~\ref{thm:estimation-error} and
Lemma~\ref{lem:regular-allocation} gives
\begin{equation}
\|\mathbf C_{b,1}\|_{\max}
\leq \frac{C_\nu s_0}{N_b}
\sum_{s=1}^b\frac{n_s\lambda_s}{h_s}
\leq C_\nu\frac{s_0\lambda_b}{h_b},
\label{eq:variance-replacement-bound}
\end{equation}
simultaneously for all $b\leq B$ with probability at least
$1-C_\nu Bp^{-\nu}$.

Since $|\omega_{si}^*|\leq1$, the sub-Gaussian design assumption gives
\[
\|X_{si,j}X_{si,k}(\omega_{si}^*)^2\|_{\psi_1}
\leq\|X_{si,j}\|_{\psi_2}\|X_{si,k}\|_{\psi_2}
\leq C,
\]
and the centered summands in $\mathbf C_{b,2}$ have uniformly
bounded $\psi_1$ norms.
Applying the sub-exponential Bernstein inequality with
$x=(\nu+2)\log p$ and a union bound over the $p^2$ entries and
$b=1,\ldots,B$ gives
\begin{equation}
\|\mathbf C_{b,2}\|_{\max}
\leq C_\nu\left\{\left(\frac{\log p}{N_b}\right)^{1/2}
+\frac{\log p}{N_b}\right\},\qquad b=1,\ldots,B,
\label{eq:variance-fluctuation-bound}
\end{equation}
simultaneously with probability at least $1-2Bp^{-\nu}$.
For $\mathbf C_{b,3}$, Lemma~\ref{lem:smoothing-bias} gives
\begin{align}
\|\mathbf C_{b,3}\|_{\max}
&\leq\frac{1}{N_b}\sum_{s=1}^bn_s
\|S_{s,h_s}(\bbeta^*)\|_\infty^2
\lesssim\frac{1}{N_b}\sum_{s=1}^bn_sh_s^4=\bar h_{4,b}.
\label{eq:variance-centering-bound}
\end{align}
Combining \eqref{eq:variance-replacement-bound},
\eqref{eq:variance-fluctuation-bound}, and
\eqref{eq:variance-centering-bound} yields, with probability at least
$1-C_\nu Bp^{-\nu}$, simultaneously for all $b\leq B$,
\[
\|\widehat{\mathcal V}_b-\mathcal V_b\|_{\max}
\leq C_\nu\left\{
\left(\frac{\log p}{N_b}\right)^{1/2}+\frac{\log p}{N_b}
+\frac{s_0\lambda_b}{h_b}+\bar h_{4,b}\right\}.
\]

By the definition of $\zeta_b$ in Lemma~\ref{lem:inverse-rate},
$\zeta_b\gtrsim M_\Theta s_0\lambda_b^2/h_b^3$.
Thus
\[
\left(\frac{s_0\lambda_b}{h_b}\right)^2
\lesssim\frac{s_0h_b\zeta_b}{M_\Theta}=o(1)
\]
uniformly over $b\leq B$ by \eqref{eq:inference-scaling},
since $h_b\leq h_1=o(1)$ and $M_\Theta>0$ is fixed.
The remaining terms are uniformly $o(1)$ because
$\log p/N_b\leq\log p/N_1=o(1)$ and
$\bar h_{4,b}\leq h_1^4=o(1)$.
Since $Bp^{-\nu}=o(1)$ for a fixed $\nu>0$,
\[
\max_{1\leq b\leq B}
\|\widehat{\mathcal V}_b-\mathcal V_b\|_{\max}
=o_{\Pp}(1).
\]

Fix $j\in[p]$. The exact decomposition
\begin{align}
\widehat\sigma_{b,j}^2-\sigma_{b,j}^2
={}&\widehat{\boldsymbol\Theta}_{b,j}^{\T}
(\widehat{\mathcal V}_b-\mathcal V_b)
\widehat{\boldsymbol\Theta}_{b,j}
+(\widehat{\boldsymbol\Theta}_{b,j}-\boldsymbol\Theta_{b,j})^{\T}
\mathcal V_b\widehat{\boldsymbol\Theta}_{b,j}
+\boldsymbol\Theta_{b,j}^{\T}\mathcal V_b
(\widehat{\boldsymbol\Theta}_{b,j}-\boldsymbol\Theta_{b,j})
\label{eq:sandwich-variance-decomposition}
\end{align}
implies, by \eqref{eq:cumulative-score-covariance-bound} and
Lemma~\ref{lem:inverse-rate},
\begin{align*}
|\widehat\sigma_{b,j}^2-\sigma_{b,j}^2|
&\leq M_\Theta^2\|\widehat{\mathcal V}_b-\mathcal V_b\|_{\max}
+2CM_\Theta\|\widehat{\boldsymbol\Theta}_{b,j}
-\boldsymbol\Theta_{b,j}\|_1\\
&\leq M_\Theta^2\|\widehat{\mathcal V}_b-\mathcal V_b\|_{\max}
+8CM_\Theta s_{\Theta,q}(2M_\Theta\zeta_b)^{1-q}
=o_{\Pp}(1)
\end{align*}
uniformly over $b\leq B$, where the last step follows from
\eqref{eq:inference-scaling}. This proves the theorem.
\qed

\section{Additional lemmas}
\label{app:additional-lemmas}

\begin{lemma}[Second-order remainder]
\label{lem:second-order-remainder}
Suppose Assumptions~\ref{ass:sampling-design}--\ref{ass:kernel}
hold. For every fixed \(\nu>0\), there exists a constant
\(C_\nu>0\), independent of \((n_s,p,h_s)\), such that, with probability at least \(1-C_\nu p^{-\nu}\)
\begin{align}
\|R_s\|_\infty
\leq C_\nu\Bigg[
&
\|\boldsymbol\delta_s\|_2^2
+
\left\{
\left(\frac{\log p}{n_sh_s^3}\right)^{1/2}
+
\frac{
\log p\,\{\log(2n_sp)\}^{1/2}
}{
n_sh_s^2
}
\right\}
\|\boldsymbol\delta_s\|_1^2
\nonumber\\
&+
\frac{1}{h_s^3}
\left\{
1+
\left(\frac{\log p}{n_s}\right)^{1/2}
+
\frac{(\log p)^2}{n_s}
\right\}
\|\boldsymbol\delta_s\|_1^3
\Bigg].
\label{eq:second-order-remainder-general}
\end{align}
\end{lemma}

\begin{proof}
Let
\(
a_{si}=(\bX_{si}^{\T}\bbeta^*-Y_{si})/h_s
\)
and
\(
v_{si}=\bX_{si}^{\T}\boldsymbol\delta_s/h_s.
\)
By the definitions of the score and Hessian,
\[
R_s=\frac{1}{n_s}\sum_{i=1}^{n_s}\bX_{si}
\left\{\cK(a_{si}+v_{si})-\cK(a_{si})
-K(a_{si}+v_{si})v_{si}\right\}.
\]
Since $\cK'=K$ and $K''$ is bounded, Taylor's theorem yields
\begin{align}
R_s
&=-\frac{1}{2n_sh_s^2}\sum_{i=1}^{n_s}
\bX_{si}K'(a_{si})
(\bX_{si}^{\T}\boldsymbol\delta_s)^2
+\widetilde R_s,
\label{eq:Rs-qr-second-order-decomposition}
\end{align}
where
\[
\|\widetilde R_s\|_\infty
\leq\frac{C}{n_sh_s^3}
\max_{1\leq j\leq p}\sum_{i=1}^{n_s}
|X_{si,j}|\,|\bX_{si}^{\T}\boldsymbol\delta_s|^3.
\]

We first bound the leading term in
\eqref{eq:Rs-qr-second-order-decomposition}. Write
\(
\zeta_{si}=h_s^{-2}K'(a_{si}),\
Z_{si,jk\ell}=X_{si,j}X_{si,k}X_{si,\ell}\zeta_{si},
\)
and define
\[
\widehat{\mathcal T}_{s,jk\ell}
=\frac{1}{n_s}\sum_{i=1}^{n_s}Z_{si,jk\ell},
\qquad
\mathcal T_{s,jk\ell}=\E\widehat{\mathcal T}_{s,jk\ell}.
\]
For any fixed $\boldsymbol\delta\in\mathbb R^p$,
\begin{align*}
&\left\|\frac{1}{n_s}\sum_{i=1}^{n_s}
\bX_{si}\zeta_{si}(\bX_{si}^{\T}\boldsymbol\delta)^2\right\|_\infty\leq
\max_{j}\left|\sum_{k,\ell}\delta_k\delta_\ell
\mathcal T_{s,jk\ell}\right|
+\max_{j,k,\ell}|\widehat{\mathcal T}_{s,jk\ell}
-\mathcal T_{s,jk\ell}|\,
\|\boldsymbol\delta\|_1^2.
\end{align*}

For the population term, a change of variables and
$\int_{\mathbb R}K'(u)\,du=0$ give
\begin{align}
\left|\E(\zeta_{si}\mid\bX_{si})\right|
&=\left|\frac{1}{h_s}\int_{\mathbb R}K'(u)
\{f_s(-h_su\mid\bX_{si})-f_s(0\mid\bX_{si})\}\,du\right|
\nonumber\\
&\leq L_f\int_{\mathbb R}|uK'(u)|\,du
\leq C.
\label{eq:Rs-qr-kernel-cancellation-bound}
\end{align}
By Cauchy--Schwarz's inequality and the sub-Gaussian moment bounds,
\begin{align*}
\max_j\left|\sum_{k,\ell}\delta_k\delta_\ell
\mathcal T_{s,jk\ell}\right|
&\leq C\max_{i,j}\E\left[
|X_{si,j}|(\bX_{si}^{\T}\boldsymbol\delta)^2\right]\\
&\leq C\max_{i,j}(\E X_{si,j}^2)^{1/2}
\left(\E|\bX_{si}^{\T}\boldsymbol\delta|^4\right)^{1/2}
\leq C\|\boldsymbol\delta\|_2^2.
\end{align*}

For the empirical fluctuation, let
$L_s=\{\log(2n_sp)\}^{1/2}$ and $\tau_s=C_\nu L_s$.
Truncate one coordinate of the cubic product and write
\[
\widetilde Z_{si,jk\ell}
=Z_{si,jk\ell}\ind\{|X_{si,j}|\leq\tau_s\}.
\]
The triangle inequality gives
\begin{align*}
\max_{j,k,\ell}|\widehat{\mathcal T}_{s,jk\ell}
-\mathcal T_{s,jk\ell}|&\leq
\max_{j,k,\ell}\left|\frac1{n_s}\sum_{i=1}^{n_s}
(\widetilde Z_{si,jk\ell}-\E\widetilde Z_{si,jk\ell})\right|\\
&\qquad+
\max_{j,k,\ell}\left|\frac1{n_s}\sum_{i=1}^{n_s}
(Z_{si,jk\ell}-\widetilde Z_{si,jk\ell})\right|\\
&\qquad+
\max_{i,j,k,\ell}|\E Z_{si,jk\ell}-\E\widetilde Z_{si,jk\ell}|.
\end{align*}
By the sub-Gaussian tail bound and a union bound,
$C_\nu$ can be chosen sufficiently large so that
\[
\max_{i,j}\Pp(|X_{si,j}|>\tau_s)
\leq 2(2n_sp)^{-(\nu+4)},\qquad
\Pp\left(\max_{i\leq n_s}\|\bX_{si}\|_\infty>\tau_s\right)
\leq C_\nu p^{-\nu}.
\]
Hence the second term in the preceding decomposition is zero with
probability at least $1-C_\nu p^{-\nu}$.
For the third term, boundedness of $K'$ and Cauchy--Schwarz's inequality
give
\begin{align*}
|\E Z_{si,jk\ell}-\E\widetilde Z_{si,jk\ell}|
&\leq\frac{C}{h_s^2}
(\E|X_{si,j}X_{si,k}X_{si,\ell}|^2)^{1/2}
\Pp(|X_{si,j}|>\tau_s)^{1/2}\leq\frac{C_\nu}{n_s^2h_s^2},
\end{align*}
uniformly over $i,j,k,\ell$.

It remains to bound the truncated empirical fluctuation.
Since
\[
\E(\zeta_{si}^2\mid\bX_{si})
=\frac{1}{h_s^3}\int_{\mathbb R}K'^2(u)
f_s(-h_su\mid\bX_{si})\,du
\leq\frac{C}{h_s^3},
\qquad
|\zeta_{si}|\leq\frac{\|K'\|_\infty}{h_s^2},
\]
it follows that, for every integer $m\geq2$,
\begin{align*}
\E|\widetilde Z_{si,jk\ell}|^m
&\leq\frac{C}{h_s^3}
\left(\frac{\tau_s\|K'\|_\infty}{h_s^2}\right)^{m-2}
\E\left[|X_{si,j}|^2|X_{si,k}X_{si,\ell}|^m\right]\\
&\leq\frac{C}{h_s^3}
\left(\frac{C\tau_s}{h_s^2}\right)^{m-2}(Cm)^m\\
&\leq\frac{m!}{2}\frac{C}{h_s^3}
\left(\frac{C\tau_s}{h_s^2}\right)^{m-2}.
\end{align*}
Here the second inequality follows from H\"older's inequality and
the sub-Gaussian moment bound:
\[
\E\left[|X_{si,j}|^2|X_{si,k}X_{si,\ell}|^m\right]
\leq\|X_{si,j}\|_{L_4}^2
\|X_{si,k}\|_{L_{4m}}^m\|X_{si,\ell}\|_{L_{4m}}^m
\leq C(Cm)^m,
\]
and the last inequality uses $m^m\leq e^m m!$.
Applying Bernstein's inequality to the
independent truncated variables yields, for every $x>0$,
\[
\Pp\left[
\left|\frac1{n_s}\sum_{i=1}^{n_s}
(\widetilde Z_{si,jk\ell}-\E\widetilde Z_{si,jk\ell})\right|
>C_\nu\left\{
\left(\frac{x}{n_sh_s^3}\right)^{1/2}
+\frac{L_s x}{n_sh_s^2}\right\}\right]\leq2e^{-x}.
\]
Taking $x=(\nu+3)\log p$, applying a union bound over the
$p^3$ triples, and combining with the two truncation error bounds
give, with probability at least $1-C_\nu p^{-\nu}$,
\begin{align}
\max_{j,k,\ell}|\widehat{\mathcal T}_{s,jk\ell}
-\mathcal T_{s,jk\ell}|
&\leq C_\nu\left\{
\left(\frac{\log p}{n_sh_s^3}\right)^{1/2}
+\frac{L_s\log p}{n_sh_s^2}\right\},
\label{ZZZ}
\end{align}
where the population truncation error is absorbed into the second term
(for $p\geq2$).

Combining the population and empirical bounds yields
\begin{align}
&\left\|\frac{1}{2n_sh_s^2}\sum_{i=1}^{n_s}
\bX_{si}K'(a_{si})(\bX_{si}^{\T}\boldsymbol\delta_s)^2
\right\|_\infty
\leq C_\nu\left[
\|\boldsymbol\delta_s\|_2^2+
\left\{\left(\frac{\log p}{n_sh_s^3}\right)^{1/2}
+\frac{L_s\log p}{n_sh_s^2}\right\}
\|\boldsymbol\delta_s\|_1^2\right].
\label{eq:Rs-qr-second-order-final}
\end{align}

We next bound $\widetilde R_s$. For every
$\boldsymbol\delta\in\mathbb R^p$,
\[
\max_j\frac1{n_s}\sum_{i=1}^{n_s}|X_{si,j}|
|\bX_{si}^{\T}\boldsymbol\delta|^3
\leq\|\boldsymbol\delta\|_1^3
\max_{j,k,\ell,r}\frac1{n_s}\sum_{i=1}^{n_s}
|X_{si,j}X_{si,k}X_{si,\ell}X_{si,r}|.
\]
For each fixed quadruple $(j,k,\ell,r)$, let
$V_{si,jk\ell r}
=|X_{si,j}X_{si,k}|X_{si,\ell}X_{si,r}$.
By the sub-Gaussian design assumption,
\begin{align}
\|V_{si,jk\ell r}\|_{\psi_{1/2}}
&=\||V_{si,jk\ell r}|\|_{\psi_{1/2}}
\leq\|X_{si,j}\|_{\psi_2}\|X_{si,k}\|_{\psi_2}
\|X_{si,\ell}\|_{\psi_2}\|X_{si,r}\|_{\psi_2}
\leq C.
\label{AA}
\end{align}
By \citet[Theorem~3.1]{kuchibhotla2022moving},
for every $x>0$,
\[
\Pp\left[
\left|\frac1{n_s}\sum_{i=1}^{n_s}
\left\{|V_{si,jk\ell r}|-\E|V_{si,jk\ell r}|\right\}\right|
>C\left\{\left(\frac{x}{n_s}\right)^{1/2}
+\frac{x^2}{n_s}\right\}\right]\leq2e^{-x}.
\]
Since $\E|V_{si,jk\ell r}|\leq C$ uniformly over
$i,j,k,\ell,r$, taking $x=(\nu+4)\log p$ and
applying a union bound over the $p^4$ quadruples give,
with probability at least $1-2p^{-\nu}$,
\[
\max_{j,k,\ell,r}\frac1{n_s}\sum_{i=1}^{n_s}
|X_{si,j}X_{si,k}X_{si,\ell}X_{si,r}|
\leq C_\nu\left\{1+
\left(\frac{\log p}{n_s}\right)^{1/2}
+\frac{(\log p)^2}{n_s}\right\}.
\]
Consequently,
\begin{align}
\|\widetilde R_s\|_\infty
&\leq\frac{C_\nu}{h_s^3}
\left\{1+\left(\frac{\log p}{n_s}\right)^{1/2}
+\frac{(\log p)^2}{n_s}\right\}
\|\boldsymbol\delta_s\|_1^3.
\label{eq:Rs-qr-third-order-final}
\end{align}
Combining \eqref{eq:Rs-qr-second-order-decomposition},
\eqref{eq:Rs-qr-second-order-final}, and
\eqref{eq:Rs-qr-third-order-final} proves the lemma.
\end{proof}
\begin{lemma}[Cumulative Hessian perturbation]
\label{lem:cumulative-hessian-plugin}
Under Assumptions~\ref{ass:sampling-design}--\ref{ass:kernel}, for
every fixed \(\nu>0\), there exists \(C_\nu>0\), independent of
\(b,B,n_s,p\), and \(h_s\), such that, with probability at least
\(1-C_\nu Bp^{-\nu}\), simultaneously for \(b=1,\ldots,B\),
\begin{align*}
&
\left\|
\frac{1}{N_b}
\sum_{s=1}^bn_s
\left[
\widehat H_{s,h_s}(\check{\bbeta}_s)
-
\widehat H_{s,h_s}(\bbeta^*)
\right]
\right\|_{\max}
\leq
\frac{C_{\nu}}{N_b}
\sum_{s=1}^bn_s
\left[
\|\boldsymbol\delta_s\|_2
+
\eta_{1,s}\|\boldsymbol\delta_s\|_1
+
\frac{\|\boldsymbol\delta_s\|_2^2}{h_s^3}
+
\eta_{2,s}\|\boldsymbol\delta_s\|_1^2
\right],
\end{align*}
where
\(
\boldsymbol\delta_s
=
\check{\bbeta}_s-\bbeta^*
\),
and \(\eta_{1,s}, \eta_{2,s}\) are defined in \eqref{eq:kernel-fluctuation-coefficients}.
\end{lemma}

\begin{proof}
Let $a_{si}=(\bX_{si}^{\T}\bbeta^*-Y_{si})/h_s$ and
$v_{si}=\bX_{si}^{\T}\boldsymbol\delta_s/h_s$.
By the definition of the empirical Hessian,
\[
\widehat H_{s,h_s}(\check{\bbeta}_s)
-\widehat H_{s,h_s}(\bbeta^*)
=\frac{1}{n_sh_s}\sum_{i=1}^{n_s}
\bX_{si}\bX_{si}^{\T}\{K(a_{si}+v_{si})-K(a_{si})\}.
\]
Recall the kernel-weighted cubic tensor
$\widehat{\mathcal T}_{s,jk\ell}$ defined in the proof of
Lemma~\ref{lem:second-order-remainder}, and let
$\mathcal T_{s,jk\ell}=\E\widehat{\mathcal T}_{s,jk\ell}$.
A Taylor expansion gives
\begin{align}
\left[\widehat H_{s,h_s}(\check{\bbeta}_s)
-\widehat H_{s,h_s}(\bbeta^*)\right]_{jk}
&=\sum_{\ell=1}^p\delta_{s,\ell}
\widehat{\mathcal T}_{s,jk\ell}+R_{s,jk},
\label{eq:hessian-difference-taylor}
\end{align}
where
\[
|R_{s,jk}|\leq\frac{\|K''\|_\infty}{2n_sh_s^3}
\sum_{i=1}^{n_s}|X_{si,j}X_{si,k}|
(\bX_{si}^{\T}\boldsymbol\delta_s)^2.
\]
Adding and subtracting $\mathcal T_{s,jk\ell}$ and taking the
maximum over $j,k$ yield
\begin{align}
\|\widehat H_{s,h_s}(\check{\bbeta}_s)
-\widehat H_{s,h_s}(\bbeta^*)\|_{\max}
&\leq G_{1s}+G_{2s}+G_{3s},
\label{eq:hessian-perturbation-decomposition}
\end{align}
where
\begin{align*}
G_{1s}&=\max_{j,k,\ell}|\widehat{\mathcal T}_{s,jk\ell}
-\mathcal T_{s,jk\ell}|\,\|\boldsymbol\delta_s\|_1,\\
G_{2s}&=\max_{j,k}\left|\sum_{\ell=1}^p
\delta_{s,\ell}\mathcal T_{s,jk\ell}\right|,\\
G_{3s}&=\frac{\|K''\|_\infty}{2n_sh_s^3}
\max_{j,k}\sum_{i=1}^{n_s}|X_{si,j}X_{si,k}|
(\bX_{si}^{\T}\boldsymbol\delta_s)^2.
\end{align*}

The bound in \eqref{ZZZ} immediately gives, with probability
at least $1-C_\nu p^{-\nu}$,
\begin{align}
G_{1s}&\leq C_\nu\eta_{1,s}\|\boldsymbol\delta_s\|_1.
\label{G1}
\end{align}
For $G_{2s}$, by \eqref{eq:Rs-qr-kernel-cancellation-bound}
and Cauchy--Schwarz's inequality, for every fixed
$\boldsymbol\delta\in\mathbb R^p$,
\begin{align}
\max_{j,k}\left|\sum_{\ell=1}^p\delta_\ell
\mathcal T_{s,jk\ell}\right|
&\leq C\max_{i,j,k}\E\left[
|X_{si,j}X_{si,k}|\,|\bX_{si}^{\T}\boldsymbol\delta|\right]
\nonumber\\
&\leq C\max_{i,j,k}(\E X_{si,j}^2X_{si,k}^2)^{1/2}
\left(\E|\bX_{si}^{\T}\boldsymbol\delta|^2\right)^{1/2}\leq C\|\boldsymbol\delta\|_2.
\label{eq:hessian-G2-bound}
\end{align}
In particular, $G_{2s}\leq C\|\boldsymbol\delta_s\|_2$.

It remains to bound $G_{3s}$. Let
\[
B_{s,jk}(\boldsymbol\delta)=\frac{1}{n_s}
\sum_{i=1}^{n_s}|X_{si,j}X_{si,k}|
(\bX_{si}^{\T}\boldsymbol\delta)^2.
\]
By Cauchy--Schwarz's inequality and the sub-Gaussian moment bounds,
\[
\max_{j,k}\E B_{s,jk}(\boldsymbol\delta)
\leq\max_{i,j,k}
(\E X_{si,j}^2X_{si,k}^2)^{1/2}
\left(\E|\bX_{si}^{\T}\boldsymbol\delta|^4\right)^{1/2}
\leq C\|\boldsymbol\delta\|_2^2.
\]
To control the empirical fluctuation, expanding
$(\bX_{si}^{\T}\boldsymbol\delta)^2$ gives
\begin{align*}
&\max_{j,k}|B_{s,jk}(\boldsymbol\delta)
-\E B_{s,jk}(\boldsymbol\delta)|\leq\|\boldsymbol\delta\|_1^2
\max_{j,k,\ell,r}\left|\frac1{n_s}\sum_{i=1}^{n_s}
(V_{si,jk\ell r}-\E V_{si,jk\ell r})\right|.
\end{align*}
By \eqref{AA},
$\|V_{si,jk\ell r}-\E V_{si,jk\ell r}\|_{\psi_{1/2}}
\leq C$.
Applying \citet[Theorem~3.1]{kuchibhotla2022moving} with
$x=(\nu+4)\log p$ and a union bound over the $p^4$ quadruples
gives, with probability at least $1-C_\nu p^{-\nu}$,
\[
\max_{j,k,\ell,r}\left|\frac1{n_s}\sum_{i=1}^{n_s}
(V_{si,jk\ell r}-\E V_{si,jk\ell r})\right|
\leq C_\nu\left\{\left(\frac{\log p}{n_s}\right)^{1/2}
+\frac{(\log p)^2}{n_s}\right\}.
\]
Combining the population and empirical bounds and using the
definition of $\eta_{2,s}$, we obtain
\begin{align}
G_{3s}
\leq\frac{C}{h_s^3}\max_{j,k}B_{s,jk}(\boldsymbol\delta_s)
&\leq C_\nu\left\{
\frac{\|\boldsymbol\delta_s\|_2^2}{h_s^3}
+\eta_{2,s}\|\boldsymbol\delta_s\|_1^2\right\}.
\label{eq:hessian-G3-bound}
\end{align}
Combining \eqref{eq:hessian-perturbation-decomposition},
\eqref{G1}, \eqref{eq:hessian-G2-bound}, and
\eqref{eq:hessian-G3-bound} gives, with probability at least
$1-C_\nu p^{-\nu}$,
\begin{align}
&\|\widehat H_{s,h_s}(\check{\bbeta}_s)
-\widehat H_{s,h_s}(\bbeta^*)\|_{\max}
\leq C_\nu\left[
\|\boldsymbol\delta_s\|_2
+\eta_{1,s}\|\boldsymbol\delta_s\|_1
+\frac{\|\boldsymbol\delta_s\|_2^2}{h_s^3}
+\eta_{2,s}\|\boldsymbol\delta_s\|_1^2\right].
\label{eq:batch-hessian-perturbation}
\end{align}
A union bound over $s=1,\ldots,B$, followed by the triangle
inequality, proves the desired cumulative bound simultaneously
for all $b\leq B$ with probability at least $1-C_\nu Bp^{-\nu}$.
\end{proof}

\begin{lemma}[Restricted strong convexity of the renewable loss]
\label{lem:renewable-rsc-basic}
Suppose Assumptions~\ref{ass:sampling-design}--\ref{ass:kernel}
and the conditions of Theorem~\ref{thm:estimation-error} hold.
For a sufficiently small fixed constant $c_r>0$ and a fixed $L_0>0$, define
\begin{align}
\mathcal U_b=\left\{\boldsymbol\Delta\in\mathbb R^p:
\|\boldsymbol\Delta\|_2\leq c_rh_b,\quad
\|\boldsymbol\Delta\|_1\leq
L_0\sqrt{s_0}\|\boldsymbol\Delta\|_2\right\}.
\label{eq:local-rsc-neighborhood}
\end{align}
For any fixed $\nu>0$ and $C_1,C_2>0$, there exist constants
$C_\nu,\kappa_0>0$, independent of $b,B,N_b$, and $p$, such that,
on an event with probability at least $1-C_\nu Bp^{-\nu}$,
the following implication holds for every $b=1,\ldots,B$:
if
\begin{equation}
\|\check{\bbeta}_s-\bbeta^*\|_2\leq C_2\sqrt{s_0}\lambda_s,
\qquad
\|\check{\bbeta}_s-\bbeta^*\|_1\leq C_1s_0\lambda_s,
\qquad 1\leq s<b,
\label{eq:rsc-induction-rates}
\end{equation}
then
\begin{equation}
\left\langle
\nabla\widetilde L_b(\bbeta^*+\boldsymbol\Delta)
-\nabla\widetilde L_b(\bbeta^*),\boldsymbol\Delta
\right\rangle\geq\kappa_0\|\boldsymbol\Delta\|_2^2,
\qquad \boldsymbol\Delta\in\mathcal U_b.
\label{eq:local-renewable-rsc-basic}
\end{equation}
For $b=1$, the premise in \eqref{eq:rsc-induction-rates} is vacuous.
\end{lemma}

\begin{proof}
Set $N_0=0$, and interpret empty sums as zero. By the definition
of the renewable loss, for any $\boldsymbol\Delta\in\mathcal U_b$,
\begin{align}
&\left\langle\nabla\widetilde L_b(\bbeta^*+\boldsymbol\Delta)
-\nabla\widetilde L_b(\bbeta^*),\boldsymbol\Delta\right\rangle
\nonumber\\
&=\frac{1}{N_b}\boldsymbol\Delta^{\T}
\left\{\sum_{s<b}n_s\widehat H_{s,h_s}(\check{\bbeta}_s)\right\}
\boldsymbol\Delta
+\frac{n_b}{N_b}\left\langle
\widehat S_{b,h_b}(\bbeta^*+\boldsymbol\Delta)
-\widehat S_{b,h_b}(\bbeta^*),\boldsymbol\Delta\right\rangle
\nonumber\\
&=:G_{b,1}(\boldsymbol\Delta)+G_{b,2}(\boldsymbol\Delta).
\label{eq:renewable-rsc-rao-decomposition}
\end{align}
We bound the historical and current-batch terms in turn.

\paragraph{Historical curvature.}
By Assumption~\ref{ass:sampling-design}, for any $\boldsymbol a\in\mathbb R^p$,
\(
\E(\bX_{si}^{\T}\boldsymbol a)^2
=\boldsymbol a^{\T}\boldsymbol\Sigma_s\boldsymbol a
\geq\underline\kappa_X\|\boldsymbol a\|_2^2.
\)
Assumptions~\ref{ass:density}--\ref{ass:kernel} and a change of
variables yield
\[
\E[K_{h_s}(-\varepsilon_{si})\mid\bX_{si}]
=\int_{\mathbb R}K(u)f_s(-h_su\mid\bX_{si})\,du
\geq f_--L_fh_s\int_{\mathbb R}|u|K(u)\,du
\geq \frac{f_-}{2},
\]
uniformly over $s\leq B$ for sufficiently large $N_1$,
since $\max_{s\leq B}h_s=h_1=o(1)$ and
$\int_{\mathbb R}|u|K(u)\,du<\infty$.
Consequently,
\begin{align}
\boldsymbol a^{\T}H_{s,h_s}(\bbeta^*)\boldsymbol a
&=\E\left[(\bX_{si}^{\T}\boldsymbol a)^2
K_{h_s}(-\varepsilon_{si})\right]
\geq \kappa_*\|\boldsymbol a\|_2^2,
\label{eq:population-hessian-rsc}
\end{align}
where $\kappa_*=f_-\underline\kappa_X/2>0$.

Let $\omega_b=N_{b-1}/N_b$ and
\[
\boldsymbol E_{b-1}=\frac{1}{N_b}\sum_{s<b}n_s
\{\widehat H_{s,h_s}(\check{\bbeta}_s)-H_{s,h_s}(\bbeta^*)\},
\qquad \boldsymbol E_0=\boldsymbol 0.
\]
By \eqref{eq:population-hessian-rsc} and the cone constraint in
\eqref{eq:local-rsc-neighborhood},
\begin{align}
G_{b,1}(\boldsymbol\Delta)
&\geq \kappa_*\omega_b\|\boldsymbol\Delta\|_2^2
-\|\boldsymbol E_{b-1}\|_{\max}\|\boldsymbol\Delta\|_1^2
\nonumber\\
&\geq\{\kappa_*\omega_b-L_0^2s_0\|\boldsymbol E_{b-1}\|_{\max}\}
\|\boldsymbol\Delta\|_2^2.
\label{eq:historical-rsc-final-bound}
\end{align}

It remains to show that $s_0\|\boldsymbol E_{b-1}\|_{\max}=o(1)$
uniformly whenever \eqref{eq:rsc-induction-rates} holds.
For $b\geq2$, the decomposition
in \eqref{eq:inverse-hessian-decomposition} gives
\(
\boldsymbol E_{b-1}
=\omega_b(\boldsymbol A_{b-1,1}+\boldsymbol A_{b-1,2}).
\)
On the common concentration event in \eqref{eq:cumulative-hessian-at-truth}
and Lemma~\ref{lem:cumulative-hessian-plugin}, whenever
\eqref{eq:rsc-induction-rates} holds,
\[
\|\boldsymbol E_{b-1}\|_{\max}
\leq C_\nu\omega_b\mathfrak H_{b-1},
\]
where $\mathfrak H_{b-1}$ is defined in
\eqref{eq:cumulative-hessian-envelope}.
To simplify this bound, first note that
\eqref{eq:eta2-minimum-batch-reduction} and $s_0\geq1$ imply
\[
\sqrt{s_0}\lambda_s+\frac{s_0\lambda_s^2}{h_s^3}
+s_0^2\eta_{2,s}\lambda_s^2
\lesssim\frac{s_0^2\lambda_s^2}{h_s^3},
\]
where we also used $h_s^3\lesssim\sqrt{s_0}\lambda_s$.
Applying Lemma~\ref{lem:regular-allocation} to the remaining sums
in $\mathfrak H_{b-1}$ gives
\begin{align}
s_0\|\boldsymbol E_{b-1}\|_{\max}
&\leq C_\nu s_0\omega_b\mathfrak H_{b-1}
\nonumber\\
&\lesssim C_\nu s_0\omega_b\left[
\frac{\lambda_{b-1}}{h_{b-1}^{1/2}}
+\frac{\lambda_{b-1}^2}{h_{b-1}}
+s_0\lambda_{b-1}\max_{s<b}\eta_{1,s}
+\frac{s_0^2\lambda_{b-1}^2}{h_{b-1}^3}
\right].
\label{eq:historical-hessian-error-preliminary}
\end{align}
Since $h_{b-1}^{5/2}\lesssim\sqrt{s_0}\lambda_{b-1}$
(for $\gamma\in[3/4,1)$), $h_{b-1}\leq1$, and
$\omega_b\lambda_{b-1}\leq\lambda_b$, the first two terms satisfy
\begin{align}
s_0\omega_b\frac{\lambda_{b-1}}{h_{b-1}^{1/2}}
&\lesssim\frac{s_0^2\lambda_b\lambda_{b-1}}{h_{b-1}^3},
\label{eq:historical-hessian-linear-fluctuation}\\
s_0\omega_b\frac{\lambda_{b-1}^2}{h_{b-1}}
&\lesssim\frac{s_0^2\lambda_b\lambda_{b-1}}{h_{b-1}^3}.
\label{eq:historical-hessian-quadratic-fluctuation}
\end{align}
Moreover,
\[
\max_{s<b}\eta_{1,s}\lesssim
\left(\frac{\log p}{n_{\min}h_{b-1}^3}\right)^{1/2}
+\frac{\log p\{\log(n_{\max}\vee p)\}^{1/2}}
{n_{\min}h_{b-1}^2},
\]
because $n_{\min}\leq n_s\leq n_{\max}$ and $h_s\geq h_{b-1}$
for $s<b$. Substituting these bounds into
\eqref{eq:historical-hessian-error-preliminary} yields
\begin{align}
s_0\|\boldsymbol E_{b-1}\|_{\max}
&\leq C_\nu s_0^2\lambda_b\left\{
\left(\frac{\log p}{n_{\min}h_{b-1}^3}\right)^{1/2}
+\frac{\log p\{\log(n_{\max}\vee p)\}^{1/2}}
{n_{\min}h_{b-1}^2}
+\frac{s_0\lambda_{b-1}}{h_{b-1}^3}
\right\}
=o(1),
\label{E_b-1}
\end{align}
uniformly over $2\leq b\leq B$ for which
\eqref{eq:rsc-induction-rates} holds, by
\eqref{eq:estimation-initial-scaling}.
For $b=1$, the historical error is zero.

\paragraph{Current-batch curvature.}
For any $\boldsymbol\Delta\in\mathcal U_b$,
the uniform eigenvalue bounds in
Assumption~\ref{ass:sampling-design} imply
\[
\|\boldsymbol\Delta\|_{\boldsymbol\Sigma_b}
\leq\overline\kappa_X^{1/2}c_rh_b,\qquad
\|\boldsymbol\Delta\|_1
\leq L_0\underline\kappa_X^{-1/2}\sqrt{s_0}
\|\boldsymbol\Delta\|_{\boldsymbol\Sigma_b}.
\]
Thus, taking $c_r$ sufficiently small, we apply the
deviation bound in the proof of
\citet[Proposition~2]{tan2022HDquantreg} with
$t=(\nu+1)\log(2p)$ to obtain
\begin{align*}
&\left\langle
\widehat S_{b,h_b}(\bbeta^*+\boldsymbol\Delta)
-\widehat S_{b,h_b}(\bbeta^*),\boldsymbol\Delta
\right\rangle\geq
\left[\kappa_c-C_\nu\left\{
\left(\frac{s_0\log p}{n_bh_b}\right)^{1/2}
+\frac{s_0\log p}{n_bh_b}
\right\}\right]\|\boldsymbol\Delta\|_2^2,
\end{align*}
uniformly over $\boldsymbol\Delta\in\mathcal U_b$
with probability at least $1-(2p)^{-(\nu+1)}$,
where $\kappa_c>0$ is a constant.
Consequently,
\begin{align}
G_{b,2}(\boldsymbol\Delta)
\geq\left\{\kappa_c\frac{n_b}{N_b}-\rho_b\right\}
\|\boldsymbol\Delta\|_2^2,
\label{eq:current-batch-local-curvature}
\end{align}
where
\begin{align*}
\rho_b
&=C_\nu\frac{n_b}{N_b}
\left\{
\left(\frac{s_0\log p}{n_bh_b}\right)^{1/2}
+\frac{s_0\log p}{n_bh_b}
\right\}\leq C_\nu\left\{
\left(\frac{s_0\log p}{N_bh_b}\right)^{1/2}
+\frac{s_0\log p}{N_bh_b}
\right\}.
\end{align*}
Under the prescribed bandwidth,
\[
\frac{s_0\log p}{N_bh_b}
\asymp
\left(\frac{s_0\log p}{N_b}\right)^{1-\gamma/3}
\leq
\left(\frac{s_0\log p}{N_1}\right)^{1-\gamma/3}
=o(1).
\]
Hence,
\begin{equation}
\max_{1\leq b\leq B}\rho_b=o(1).
\label{eq:current-batch-curvature-negligible}
\end{equation}
\paragraph{Combining the bounds.}
Let $\bar\kappa=\min(\kappa_*,\kappa_c)>0$.
Since $\omega_b+n_b/N_b=1$,
\eqref{eq:historical-rsc-final-bound} and
\eqref{eq:current-batch-local-curvature} imply
\begin{align}
G_{b,1}(\boldsymbol\Delta)+G_{b,2}(\boldsymbol\Delta)
&\geq\left\{\bar\kappa
-L_0^2s_0\|\boldsymbol E_{b-1}\|_{\max}
-\rho_b\right\}\|\boldsymbol\Delta\|_2^2
\geq\frac{\bar\kappa}{2}\|\boldsymbol\Delta\|_2^2,
\label{eq:combined-renewable-rsc}
\end{align}
where the last inequality follows from \eqref{E_b-1} and
\eqref{eq:current-batch-curvature-negligible} for sufficiently
large $N_1$ (and $\boldsymbol E_0=\boldsymbol0$).
A union bound over the uniform Hessian concentration events and
the $B$ current-batch events shows that the preceding implication
holds simultaneously for all $b\leq B$ and
$\boldsymbol\Delta\in\mathcal U_b$ with probability at least
$1-C_\nu Bp^{-\nu}$. Taking $\kappa_0=\bar\kappa/2$
completes the proof.
\end{proof}

\begin{lemma}[Cumulative allocation sums]
\label{lem:regular-allocation}
Suppose \(p\geq2\), \(s_0\geq1\), \(n_s>0\),  \(N_s=\sum_{r=1}^sn_r\),
\(h_s=c_h(s_0\log p/N_s)^{\gamma/3}\), and
\(\lambda_s=c_\lambda(\log p/N_s)^{1/2}\), where
\(\gamma\in[3/4,1)\) and  \(c_h,c_\lambda>0\) are  fixed. Then, uniformly over \(b\leq B\),
 \begin{align}
&\frac{1}{N_b}\sum_{s=1}^bn_sh_s^2\lesssim h_b^2,
\qquad
\frac{1}{N_b}\sum_{s=1}^bn_s\lambda_s\lesssim\lambda_b,
\qquad
\frac{1}{N_b}\sum_{s=1}^bn_sh_s\lesssim h_b,
\nonumber\\
&\frac{1}{N_b}\sum_{s=1}^b\frac{n_s\lambda_s}{h_s}
\lesssim\frac{\lambda_b}{h_b},
\qquad
\frac{1}{N_b}\sum_{s=1}^bn_sh_s\lambda_s
\lesssim h_b\lambda_b,
\label{first}\\
&\frac{1}{N_b}\sum_{s<b}n_sh_s\lambda_s
\lesssim\frac{N_{b-1}}{N_b}h_{b-1}\lambda_{b-1}
=\lambda_bh_{b-1}\left(\frac{N_{b-1}}{N_b}\right)^{1/2},
\quad b\geq2,
\label{second}\\
&\frac{1}{N_b}\sum_{s=1}^bn_s\lambda_s^2
\lesssim\lambda_b^2\{1+\log(N_b/N_1)\},
\label{third}\\
&\frac{1}{N_b}\sum_{s=1}^b\frac{n_s\lambda_s^2}{h_s^3}
\lesssim\frac{\lambda_b^2}{h_b^3},
\qquad
\frac{1}{N_b}\sum_{s=1}^b\frac{n_s\lambda_s^3}{h_s^3}
\lesssim\frac{\lambda_b^3}{h_b^3}.
\label{eq:cumulative-kernel-power-bounds}
\end{align}
 \end{lemma}

\begin{proof}
Set $N_0=0$. For $0<a<1$, the monotonicity of $x^{-a}$ gives
\[
\sum_{s=1}^b n_sN_s^{-a}
\leq\int_0^{N_b}x^{-a}\,dx
=\frac{N_b^{1-a}}{1-a}.
\]
Hence,
\begin{equation}
\frac{1}{N_b}\sum_{s=1}^bn_sN_s^{-a}
\leq\frac{N_b^{-a}}{1-a},\qquad
\frac{1}{N_b}\sum_{s<b}n_sN_s^{-a}
\leq\frac{N_{b-1}^{1-a}}{(1-a)N_b},\quad b\geq2.
\label{eq:cumulative-power-bounds}
\end{equation}
For $a=1$, separating the first summand yields
\begin{equation}
\sum_{s=1}^b\frac{n_s}{N_s}
\leq 1+\int_{N_1}^{N_b}\frac{dx}{x}
=1+\log(N_b/N_1).
\label{eq:cumulative-harmonic-bound}
\end{equation}
Substituting the definitions of $h_s$ and $\lambda_s$ into
\eqref{eq:cumulative-power-bounds} proves \eqref{first},
\eqref{second}, and \eqref{eq:cumulative-kernel-power-bounds},
since their corresponding powers of $N_s^{-1}$ are
$2\gamma/3$, $1/2$, $\gamma/3$, $1/2-\gamma/3$,
$1/2+\gamma/3$, $1-\gamma$, and $3/2-\gamma$, all in $(0,1)$.
The equality in \eqref{second} uses
$\lambda_b=\lambda_{b-1}(N_{b-1}/N_b)^{1/2}$.
Finally, \eqref{eq:cumulative-harmonic-bound} gives \eqref{third}.
\end{proof}

\section{Additional simulations}
\label{app:additional-simulations}

\subsection{Sensitivity to the Minimum Batch Size}
\label{app:minimum-batch-sensitivity}

To examine the effect of batch size on renewable estimation,
we consider Model~1 with Gaussian errors at \(\tau=0.5\),
total sample size \(N=1200\), and dimension \(p=200\).
The data are divided into equal-sized batches with
\(n_{\min}\in\{10,16,20,25,40,50,80,100,120,300\}\),
so that the number of batches is \(B=N/n_{\min}\).

Table~\ref{tab:minimum-batch-sensitivity}
shows that GE-SQR consistently achieves lower estimation
errors than QC-SQR, with the difference becoming more
pronounced as the batches become smaller.
Even at \(n_{\min}=10\) and \(B=120\), GE-SQR achieves
a mean \(\ell_2\)-error of \(0.429\) and a TE of \(2.63\%\),
while retaining all five active variables.
In contrast, the corresponding \(\ell_2\)-error and TE
of QC-SQR increase to \(2.180\) and \(77.49\%\),
respectively, and only \(0.99\) active variables are
selected on average.
GE-SQR also requires less computation time across all
batch configurations, although it selects more inactive
variables than QC-SQR.
These results further demonstrate the stability of GE-SQR
in estimation accuracy under severe batch fragmentation.

\begin{table}[!htbp]
\centering
\caption{Sensitivity to the minimum batch size under Model~1 with Gaussian errors at $\tau=0.5$, based on 100 replications. The total sample size and dimension are fixed at $N=1200$ and $p=200$. Reported are MSE, $\ell_2$-error, test error (TE), computation time in seconds, and the average numbers of selected active and inactive variables.}
\label{tab:minimum-batch-sensitivity}

\setlength{\tabcolsep}{15pt}
\renewcommand{\arraystretch}{1.00}
\begin{tabular}{cccccccc}
\toprule
\multicolumn{8}{c}{\textbf{GE-SQR}} \\
\cmidrule(lr){1-8}
$n_{\min}$ & $B$ & MSE & $\ell_2$-error & TE (\%) & Time (s) & Signal & Noise \\
\midrule
10 & 120 & 0.23 & 0.429 & 2.63 & 34.2 & 5.00 & 51.21 \\
16 & 75 & 0.28 & 0.491 & 3.08 & 39.4 & 5.00 & 66.48 \\
20 & 60 & 0.25 & 0.483 & 2.84 & 37.8 & 5.00 & 70.32 \\
25 & 48 & 0.27 & 0.499 & 2.97 & 43.2 & 5.00 & 75.83 \\
40 & 30 & 0.18 & 0.417 & 2.06 & 46.4 & 5.00 & 68.47 \\
50 & 24 & 0.17 & 0.402 & 1.88 & 48.8 & 5.00 & 69.32 \\
80 & 15 & 0.11 & 0.322 & 1.23 & 52.8 & 5.00 & 49.52 \\
100 & 12 & 0.10 & 0.320 & 1.20 & 52.3 & 5.00 & 51.13 \\
120 & 10 & 0.09 & 0.304 & 1.09 & 52.2 & 5.00 & 47.00 \\
300 & 4 & 0.07 & 0.260 & 0.81 & 22.7 & 5.00 & 34.52 \\
\midrule
\multicolumn{8}{c}{\textbf{QC-SQR}} \\
\cmidrule(lr){1-8}
$n_{\min}$ & $B$ & MSE & $\ell_2$-error & TE (\%) & Time (s) & Signal & Noise \\
\midrule
10 & 120 & 10.49 & 2.180 & 77.49 & 106.7 & 0.99 & 0.19 \\
16 & 75 & 4.27 & 1.493 & 38.44 & 98.7 & 4.60 & 1.70 \\
20 & 60 & 2.52 & 1.165 & 24.60 & 87.6 & 5.00 & 3.35 \\
25 & 48 & 1.64 & 0.951 & 16.91 & 86.2 & 5.00 & 5.83 \\
40 & 30 & 0.77 & 0.659 & 8.36 & 77.4 & 5.00 & 12.87 \\
50 & 24 & 0.55 & 0.564 & 6.12 & 74.8 & 5.00 & 20.32 \\
80 & 15 & 0.32 & 0.436 & 3.57 & 73.3 & 5.00 & 31.77 \\
100 & 12 & 0.26 & 0.406 & 2.97 & 70.2 & 5.00 & 35.86 \\
120 & 10 & 0.24 & 0.389 & 2.68 & 67.0 & 5.00 & 36.92 \\
300 & 4 & 0.13 & 0.302 & 1.49 & 29.1 & 5.00 & 23.07 \\
\bottomrule
\end{tabular}
\end{table}

\subsection{Sensitivity to the Tuning Multipliers}
\label{app:tuning-sensitivity}

\begin{figure}[H]
    \centering
    \includegraphics[width=0.99\linewidth]{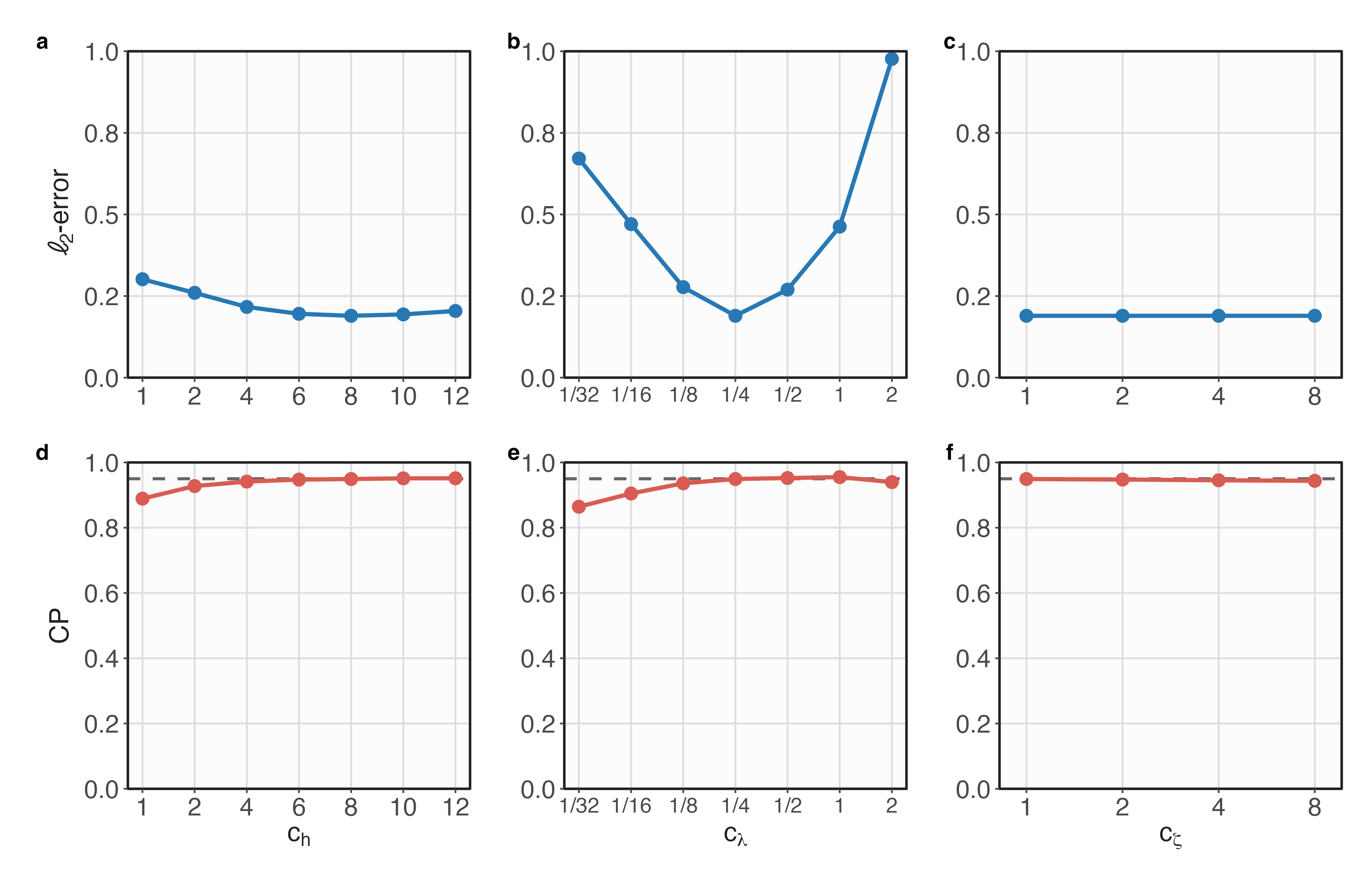}
    \caption{Sensitivity of GE-SQR to the tuning-parameter
    multipliers under Model~1 with Gaussian errors at
    \(\tau=0.5\). The top row reports the mean terminal
    \(\ell_2\)-error and the bottom row reports empirical
    coverage probability (CP); columns vary \(c_h\),
    \(c_\lambda\), and \(c_\zeta\), respectively.
    The horizontal dashed line in the CP panels marks
    the nominal \(95\%\) coverage level.
    Each setting summarizes 100 Monte Carlo replications.}
    \label{fig:tuning-multiplier-sensitivity}
\end{figure}

To assess the sensitivity of GE-SQR to the tuning multipliers,
we vary the multipliers in the bandwidth, regularization,
and inference tuning parameters over
\[
\begin{aligned}
\mathcal C_h
&=\{1,2,4,6,8,10,12\},\\
\mathcal C_\lambda
&=\{1/32,1/16,1/8,1/4,1/2,1,2\},\\
\mathcal C_\zeta
&=\{1,2,4,8\},
\end{aligned}
\]
respectively.

Figure~\ref{fig:tuning-multiplier-sensitivity}
shows that the mean \(\ell_2\)-error decreases as \(c_h\)
increases from \(1\) to \(8\) and remains relatively
stable thereafter.
Meanwhile, CP increases from approximately \(0.89\)
to the nominal level of \(0.95\).
The estimation error is more sensitive to the choice
of \(c_\lambda\), exhibiting a U-shaped pattern with
the minimum attained at \(c_\lambda=1/4\).
Both excessively small and large regularization
multipliers lead to larger estimation errors.
Coverage is close to the nominal level for
\(c_\lambda\in\{1/4,1/2,1\}\).
Varying \(c_\zeta\) from \(1\) to \(8\) leaves the mean
\(\ell_2\)-error unchanged, while CP decreases only
slightly and remains close to the nominal level.
At the reference combination \(c_h=8\),
\(c_\lambda=1/4\), and \(c_\zeta=1\), the mean
\(\ell_2\)-error is approximately \(0.19\) and CP
is close to \(0.95\).

\section{Additional application results}
\label{app:application-heatmaps}

\begin{figure}[p]
  \centering
  \includegraphics[width=0.98\linewidth]{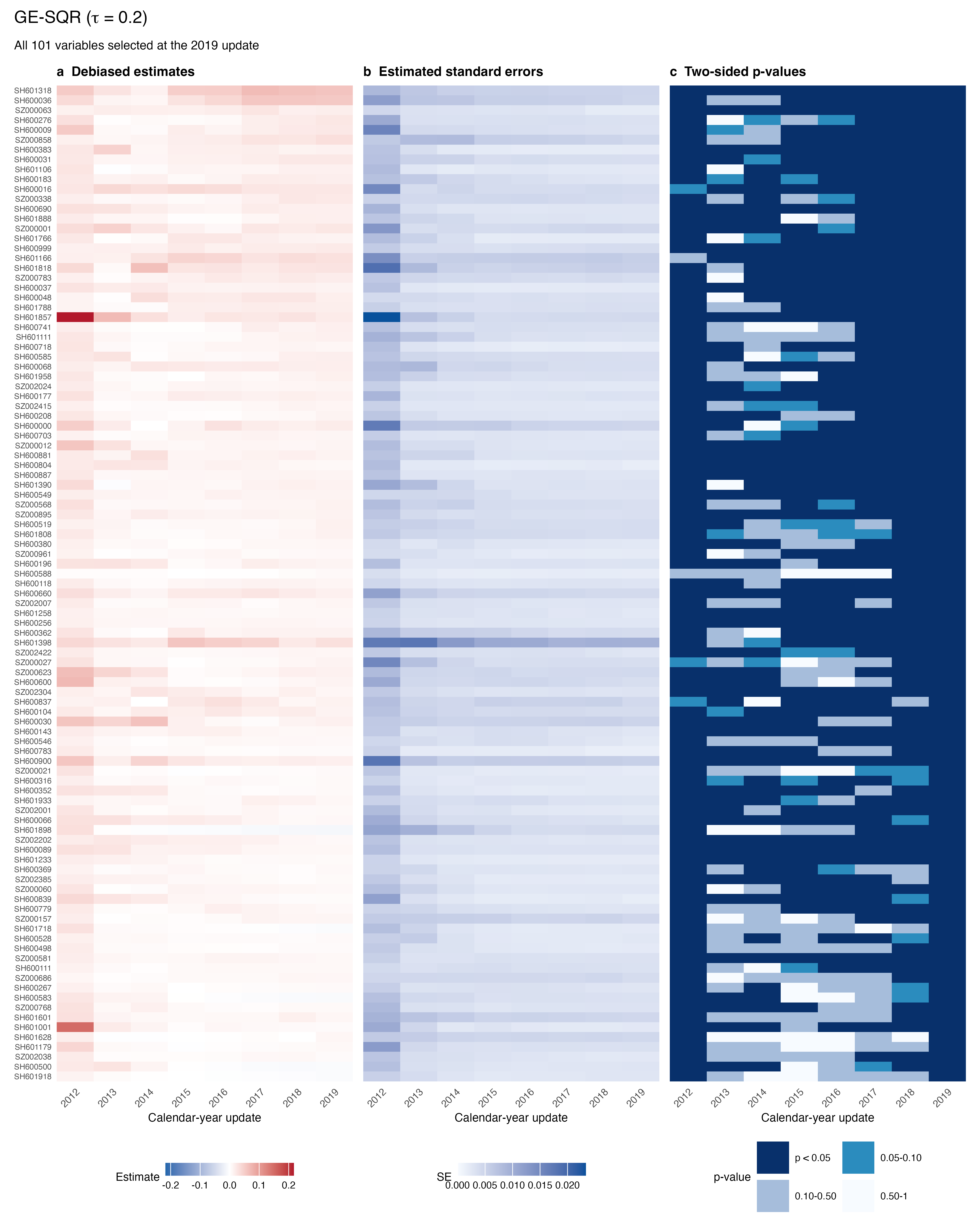}
    \caption{{Batchwise GE-SQR inference at $\tau=0.2$ for all 101 variables selected at the 2019 update. The panels display the debiased estimates, estimated standard errors, and two-sided $p$-values over 2012--2019.}}
  \label{fig:appendix-ge-sqr-02-all}
\end{figure}

\begin{figure}[p]
  \centering
  \includegraphics[width=0.98\linewidth]{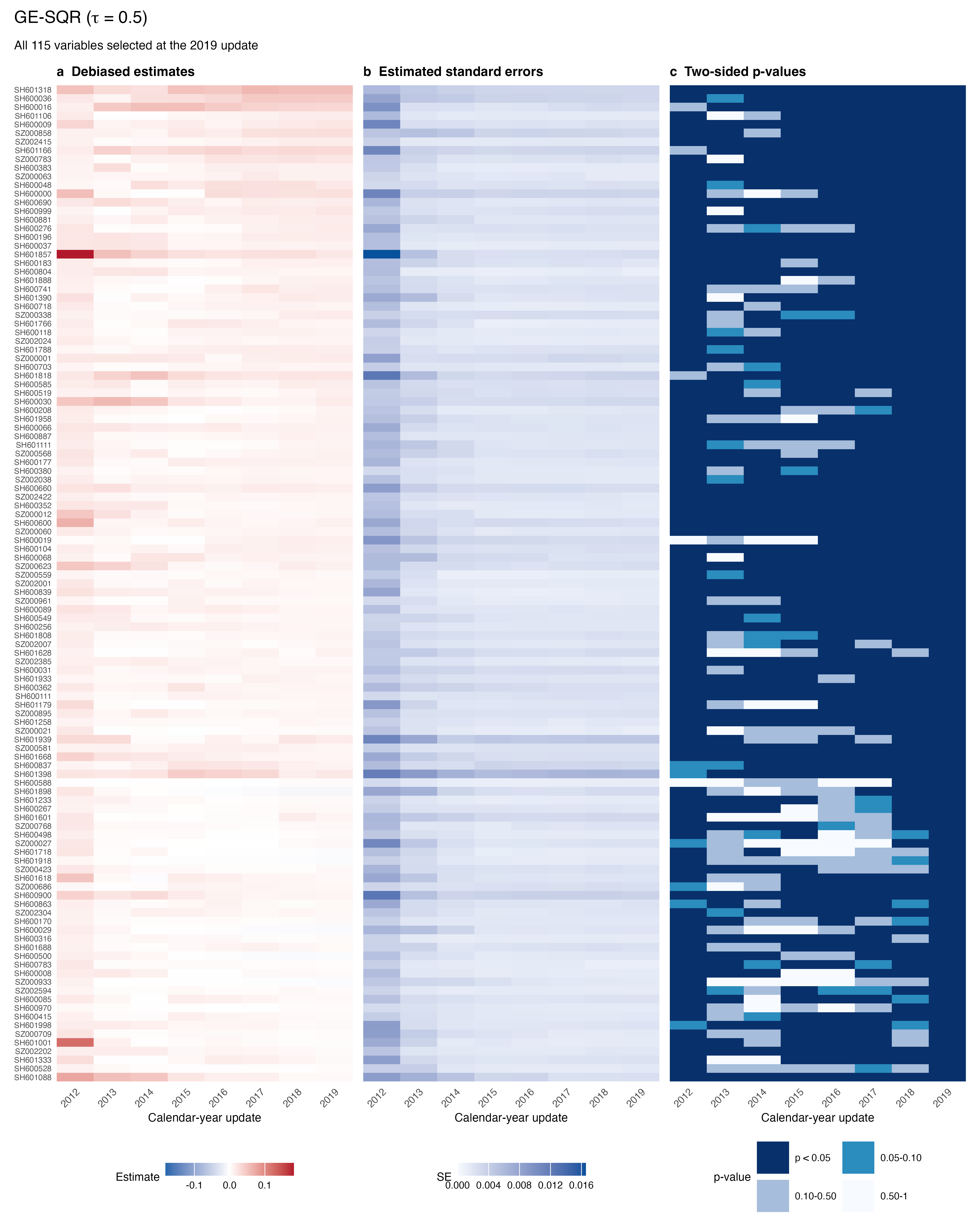}
    \caption{{Batchwise GE-SQR inference at $\tau=0.5$ for all 115 variables selected at the 2019 update. The panels display the debiased estimates, estimated standard errors, and two-sided $p$-values over 2012--2019.}}
  \label{fig:appendix-ge-sqr-05-all}
\end{figure}

\begin{figure}[p]
  \centering
  \includegraphics[width=0.98\linewidth]{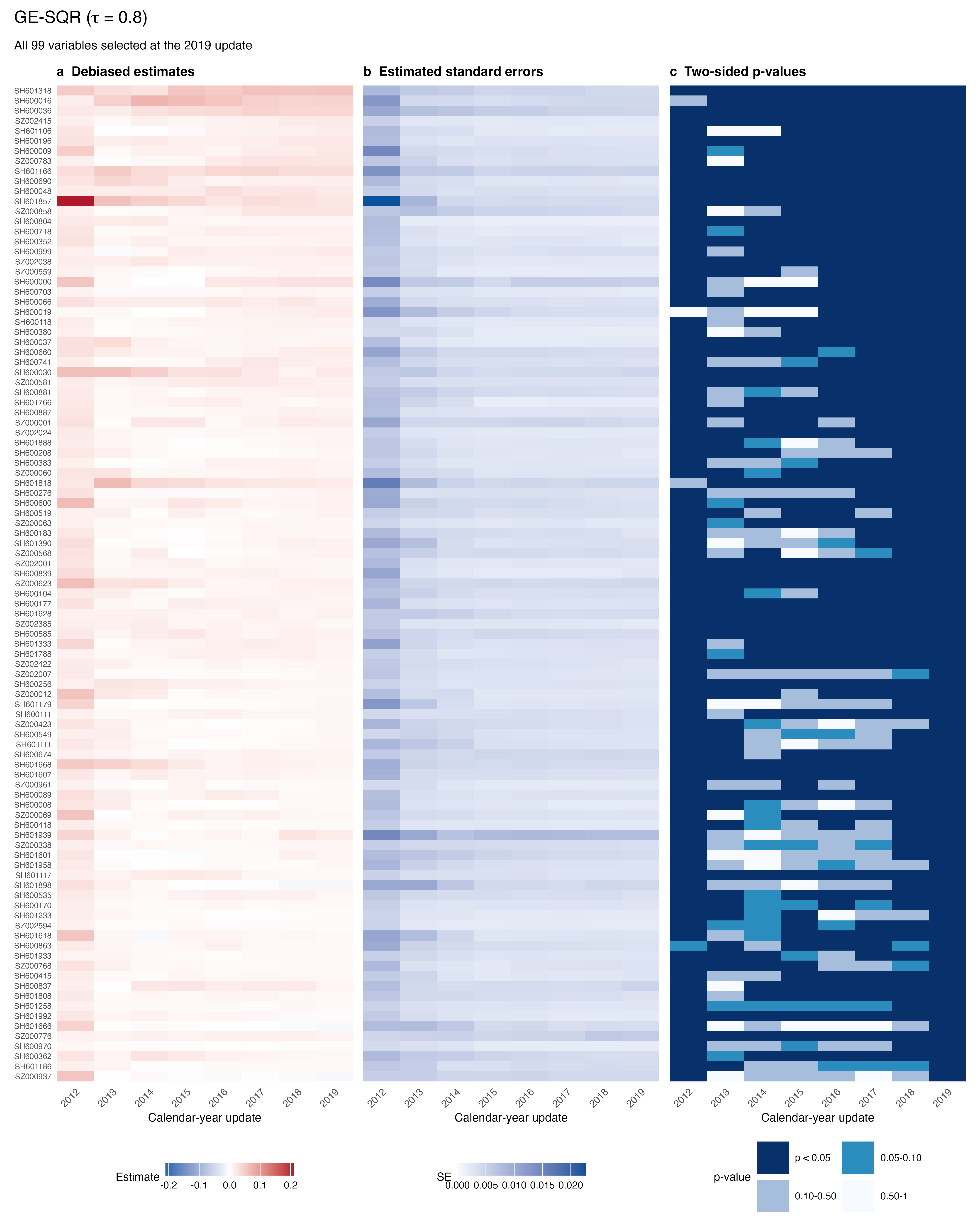}
    \caption{{Batchwise GE-SQR inference at $\tau=0.8$ for all 99 variables selected at the 2019 update. The panels display the debiased estimates, estimated standard errors, and two-sided $p$-values over 2012--2019.}}
  \label{fig:appendix-ge-sqr-08-all}
\end{figure}

{Figures~\ref{fig:appendix-ge-sqr-02-all}--\ref{fig:appendix-ge-sqr-08-all} report the complete batchwise inference paths for all variables significant at the 2019 update under GE-SQR at \(\tau=0.2\), \(0.5\), and \(0.8\), respectively. Each figure displays the debiased estimates, estimated standard errors, and two-sided \(p\)-values over the 2012--2019 updating sequence. Across the three quantile levels, the standard errors generally decline as additional batches are incorporated, while the coefficient estimates and \(p\)-values become progressively more stable.}

\end{appendices}

\bibliographystyle{apalike}
\bibliography{QtReg}

@article{koenker1978regression,
  author = {Koenker, Roger and Bassett, Jr., Gilbert},
  title={Regression Quantiles},
  journal={Econometrica},
  volume={46},
  number={1},
  pages={33--50},
  year={1978}
}

@article{belloni2011l1,
  author  = {Belloni, Alexandre and Chernozhukov, Victor},
  title   = {{$\ell_1$}-Penalized Quantile Regression in High-Dimensional Sparse Models},
  journal = {The Annals of Statistics},
  volume  = {39},
  number  = {1},
  pages   = {82--130},
  year    = {2011},
  doi     = {10.1214/10-AOS827}
}

@article{ning2017general,
  author  = {Ning, Yang and Liu, Han},
  title   = {A General Theory of Hypothesis Tests and Confidence Regions for Sparse High Dimensional Models},
  journal = {The Annals of Statistics},
  volume  = {45},
  number  = {1},
  pages   = {158--195},
  year    = {2017},
  doi     = {10.1214/16-AOS1448}
}

@article{sun2023onlinesqr,
  author  = {Sun, Xiaofei and Wang, Hongwei and Cai, Chao and
             Yao, Mei and Wang, Kangning},
  title   = {Online Renewable Smooth Quantile Regression},
  journal = {Computational Statistics \& Data Analysis},
  volume  = {185},
  pages   = {107781},
  year    = {2023},
  doi     = {10.1016/j.csda.2023.107781}
}

@inproceedings{wang2024distributedqr,
  title     = {Distributed High-Dimensional Quantile
               Regression: Estimation Efficiency
               and Support Recovery},
  author    = {Wang, Caixing and Shen, Ziliang},
  booktitle = {Proceedings of the 41st International
               Conference on Machine Learning},
  series    = {Proceedings of Machine Learning Research},
  volume    = {235},
  pages     = {51415--51441},
  year      = {2024},
  publisher = {PMLR}
}

@article{kuchibhotla2022moving,
  author  = {Kuchibhotla, Arun Kumar and Chakrabortty, Abhishek},
  title = {Moving beyond sub-{G}aussianity in
         high-dimensional statistics: Applications
         in covariance estimation and linear regression},
  journal = {Information and Inference: A Journal of the IMA},
  year    = {2022},
  volume  = {11},
  number  = {4},
  pages   = {1389--1456},
  doi     = {10.1093/imaiai/iaac012}
}

@article{he2023conquer,
  author  = {He, Xuming and Pan, Xiaoou and Tan, Kean Ming and Zhou, Wen-Xin},
  title   = {Smoothed Quantile Regression with Large-Scale Inference},
  journal = {Journal of Econometrics},
  year    = {2023},
  volume  = {232},
  number  = {2},
  pages   = {367--388},
  doi     = {10.1016/j.jeconom.2021.07.010}
}

@article{chen2024highdimqrtest,
  author  = {Chen, Zhao and Cheng, Vivian Xinyi and Liu, Xu},
  title   = {Hypothesis Testing on High Dimensional Quantile Regression},
  journal = {Journal of Econometrics},
  year    = {2024},
  volume  = {238},
  number  = {1},
  pages   = {105525},
  doi     = {10.1016/j.jeconom.2023.105525}
}

@article{qiao2024transferqr,
  author  = {Qiao, Sheng and He, Yong and Zhou, Wen-Xin},
  title   = {Transfer Learning for High-Dimensional Quantile Regression with Statistical Guarantee},
  journal = {Transactions on Machine Learning Research},
  year    = {2024}
}

@article{zhang2025transferqr,
  author  = {Zhang, Yijiao and Zhu, Zhongyi},
  title   = {Transfer Learning for High-Dimensional Quantile Regression via Convolution Smoothing},
  journal = {Statistica Sinica},
  year    = {2025},
  volume  = {35},
  number  = {2},
  pages   = {939--958}
}

@article{chen2024heterogeneousqr,
  author  = {Chen, Xuerong and Yuan, Senlin},
  title   = {Renewable Quantile Regression with Heterogeneous Streaming Datasets},
  journal = {Journal of Computational and Graphical Statistics},
  year    = {2024},
  volume  = {33},
  number  = {4},
  pages   = {1185--1201},
  doi     = {10.1080/10618600.2024.2309343}
}

@article{yang2026distributedqr,
  author  = {Yang, Songshan and Gu, Yifan and Yang, Hanfang and He, Xuming},
  title   = {Communication-Efficient and Distributed-Oracle Estimation for High-Dimensional Quantile Regression},
  journal = {The Annals of Statistics},
  year    = {2026},
  volume  = {54},
  number  = {1},
  pages   = {442--465},
  doi     = {10.1214/25-AOS2573}
}

@article{wang2012ultrahighqr,
  author  = {Wang, Lan and Wu, Yichao and Li, Runze},
  title   = {Quantile Regression for Analyzing Heterogeneity in Ultra-High Dimension},
  journal = {Journal of the American Statistical Association},
  year    = {2012},
  volume  = {107},
  number  = {497},
  pages   = {214--222},
  doi     = {10.1080/01621459.2012.656014}
}

@article{belloni2019postselectionqr,
  author  = {Belloni, Alexandre and Chernozhukov, Victor and Kato, Kengo},
  title   = {Valid Post-Selection Inference in High-Dimensional Approximately Sparse Quantile Regression Models},
  journal = {Journal of the American Statistical Association},
  year    = {2019},
  volume  = {114},
  number  = {526},
  pages   = {749--758},
  doi     = {10.1080/01621459.2018.1442339}
}

@article{volgushev2019distributedqr,
  author  = {Volgushev, Stanislav and Chao, Shih-Kang and Cheng, Guang},
  title   = {Distributed Inference for Quantile Regression Processes},
  journal = {The Annals of Statistics},
  year    = {2019},
  volume  = {47},
  number  = {3},
  pages   = {1634--1662},
  doi     = {10.1214/18-AOS1730}
}

@article{zhao2020debiaseddistributedqr,
  author  = {Zhao, Weihua and Zhang, Fode and Lian, Heng},
  title   = {Debiasing and Distributed Estimation for High-Dimensional Quantile Regression},
  journal = {IEEE Transactions on Neural Networks and Learning Systems},
  year    = {2020},
  volume  = {31},
  number  = {7},
  pages   = {2569--2577},
  doi     = {10.1109/TNNLS.2019.2933467}
}

@article{jiang2022renewable,
  author  = {Jiang, Rong and Yu, Keming},
  title   = {Renewable Quantile Regression for Streaming Data Sets},
  journal = {Neurocomputing},
  volume  = {508},
  pages   = {208--224},
  year    = {2022},
  doi     = {10.1016/j.neucom.2022.08.019}
}

@article{yan2023debiasedsqr,
  author  = {Yan, Yibo and Wang, Xiaozhou and Zhang, Riquan},
  title   = {Confidence Intervals and Hypothesis Testing for High-Dimensional Quantile Regression: Convolution Smoothing and Debiasing},
  journal = {Journal of Machine Learning Research},
  volume  = {24},
  number  = {245},
  pages   = {1--49},
  year    = {2023}
}

@article{lin2011aggregated,
  author={Lin, Nan and Xi, Ruibin}, title={Aggregated Estimating Equation Estimation},
  journal={Statistics and Its Interface}, volume={4}, number={1}, pages={73--83}, year={2011},
  doi={10.4310/SII.2011.v4.n1.a8}}

@article{robbins1951stochastic,
  author={Robbins, Herbert and Monro, Sutton}, title={A Stochastic Approximation Method},
  journal={The Annals of Mathematical Statistics}, volume={22}, number={3}, pages={400--407}, year={1951},
  doi={10.1214/aoms/1177729586}}

@article{toulis2017asymptotics,
  author={Toulis, Panos and Airoldi, Edoardo M.},
  title={Asymptotic and Finite-Sample Properties of Estimators Based on Stochastic Gradients},
  journal={The Annals of Statistics}, volume={45}, number={4}, pages={1694--1727}, year={2017},
  doi={10.1214/16-AOS1506}}

@article{ma2023online,
  author={Ma, Xiaoyu and Lin, Lu and Gai, Yujie},
  title={A General Framework of Online Updating Variable Selection for Generalized Linear Models with Streaming Datasets},
  journal={Journal of Statistical Computation and Simulation}, volume={93}, number={3}, pages={325--340}, year={2023},
  doi={10.1080/00949655.2022.2107207}}

@article{wang2022renewableqr,
  author={Wang, Kangning and Wang, Hongwei and Li, Shaomin},
  title={Renewable Quantile Regression for Streaming Datasets},
  journal={Knowledge-Based Systems}, volume={235}, pages={107675}, year={2022},
  doi={10.1016/j.knosys.2021.107675}}

@article{han2024debiasedsgd,
  author={Han, Ruijian and Luo, Lan and Lin, Yuanyuan and Huang, Jian},
  title={Online Inference with Debiased Stochastic Gradient Descent},
  journal={Biometrika}, volume={111}, number={1}, pages={93--108}, year={2024},
  doi={10.1093/biomet/asad046}}

@article{peng2024onlinedebiasedqr,
  author={Peng, Yanjin and Wang, Lei},
  title={Two-Stage Online Debiased Lasso Estimation and Inference for High-Dimensional Quantile Regression with Streaming Data},
  journal={Journal of Systems Science and Complexity}, volume={37}, number={3}, pages={1251--1270}, year={2024},
  doi={10.1007/s11424-023-3014-y}}

@article{chen2019memoryqr,
  author={Chen, Xi and Liu, Weidong and Zhang, Yichen}, title={Quantile Regression Under Memory Constraint},
  journal={The Annals of Statistics}, volume={47}, number={6}, pages={3244--3273}, year={2019},
  doi={10.1214/18-AOS1777}}

@article{rao2025density,
  author  = {Rao, Haochen and Guo, Xu and
             Lian, Heng and Qi, Haobo},
  title   = {Estimation and Inference for
             Density-Convoluted Support Vector Machine
             with Streaming Data},
  journal = {Statistica Sinica},
  year    = {2025},
  note    = {To appear},
  doi     = {10.5705/ss.202025.0083}
}

@article{schifano2016online,
  author={Schifano, Elizabeth D. and Wu, Jing and Wang, Chun and Yan, Jun and Chen, Ming-Hui},
  title={Online Updating of Statistical Inference in the Big Data Setting},
  journal={Technometrics},
  volume={58},
  number={3},
  pages={393--403},
  year={2016}
}

@article{luo2020renewable,
  author={Luo, Lan and Song, Peter X.-K.},
  title={Renewable Estimation and Incremental Inference in Generalized Linear Models with Streaming Data Sets},
  journal={Journal of the Royal Statistical Society: Series B},
  volume={82},
  number={1},
  pages={69--97},
  year={2020}
}

@article{luo2023streamingglm,
  author={Luo, Lan and Han, Ruijian and Lin, Yuanyuan and Huang, Jian},
  title={Online Inference in High-Dimensional Generalized Linear Models with Streaming Data},
  journal={Electronic Journal of Statistics},
  volume={17},
  number={2},
  doi={10.1214/23-EJS2182},
  pages={3443--3471},
  year={2023}
}

@article{fernandes2021smoothing,
  author={Fernandes, Marcelo and Guerre, Emmanuel and Horta, Eduardo},
  title={Smoothing Quantile Regressions},
  journal={Journal of Business \& Economic Statistics},
  volume={39},
  number={1},
  pages={338--357},
  year={2021}
}

@article{tan2022HDquantreg,
  author={Tan, Kean Ming and Wang, Lan and Zhou, Wen-Xin},
  title={High-Dimensional Quantile Regression: Convolution Smoothing and Concave Regularization},
  journal={Journal of the Royal Statistical Society: Series B},
  volume={84},
  number={1},
  pages={205--233},
  year={2022}
}

@article{song2024weightedqr,
  author  = {Song, Yanan and Han, Haohui and Fu, Liya and Wang, Ting},
  title   = {Penalized weighted smoothed quantile regression
             for high-dimensional longitudinal data},
  journal = {Statistics in Medicine},
  year    = {2024},
  volume  = {43},
  number  = {10},
  pages   = {2007--2042},
  doi     = {10.1002/sim.10056}
}

@article{Koenker2001,
Author = {Koenker, Roger and Hallock, Kevin F.},
Title = {Quantile Regression},
Journal = {Journal of Economic Perspectives},
Volume = {15},
Number = {4},
Year = {2001},
Month = {December},
Pages = {143–156},
DOI = {10.1257/jep.15.4.143},
URL = {https://www.aeaweb.org/articles?id=10.1257/jep.15.4.143}}

@article{xie2025streamingqr,
  author={Xie, Jinhan and Yan, Xiaodong and Jiang, Bei and Kong, Linglong},
  title={Statistical Inference for Smoothed Quantile Regression with Streaming Data},
  journal={Journal of Econometrics},
  volume={249},
  pages={105924},
  year={2025},
  doi={10.1016/j.jeconom.2024.105924}
}

@article{gao2026gradient,
  author={Gao, Junzhuo and Peng, Ling and Guo, Xu and Lian, Heng},
  title={Renewable Lasso without Batch-Number Constraints: A Gradient-Enhanced Approach},
  journal={arXiv preprint arXiv:2606.11738},
  year={2026},
  doi={10.48550/arXiv.2606.11738},
  url={https://arxiv.org/abs/2606.11738}
}

@article{cai2011clime,
  author={Cai, T. Tony and Liu, Weidong and Luo, Xi},
  title={A Constrained $\ell_1$ Minimization Approach to Sparse Precision Matrix Estimation},
  journal={Journal of the American Statistical Association},
  volume={106},
  number={494},
  pages={594--607},
  year={2011}
}

@article{vandegeer2014asymptotically,
  author = {van de Geer, Sara and
          B{\"u}hlmann, Peter and
          Ritov, Ya'acov and
          Dezeure, Ruben},
  title={On Asymptotically Optimal Confidence Regions and Tests for High-Dimensional Models},
  journal={The Annals of Statistics},
  volume={42},
  number={3},
  pages={1166--1202},
  year={2014}
}
\end{document}